\pdfoutput=1
\documentclass[aps, pra, twocolumn, superscriptaddress, amsmath, amssymb]{revtex4-2}

\usepackage{graphicx}
\usepackage{soul}
\usepackage[dvipsnames]{xcolor}
\usepackage[colorlinks, breaklinks, linkcolor=Red,  citecolor=Red, urlcolor=Red]{hyperref}

\usepackage{comment}

\definecolor{memblue}{HTML}{5f759a}
\definecolor{couplergold}{HTML}{e09b23}
\definecolor{couplerdark}{HTML}{c4881e}
\definecolor{bathred}{HTML}{a72b2b}
\usepackage{array}
\usepackage{colortbl}%
\newcommand{\rowrule}{\arrayrulecolor{black!25}\hline\arrayrulecolor{black}}
\newcommand{\tcell}[3][b]{\parbox[#1]{#2}{\raggedright\rule{0pt}{\arraystretch\ht\strutbox}\ignorespaces#3\unskip\nobreak\rule[-\arraystretch\dp\strutbox]{0pt}{\arraystretch\dp\strutbox}}}
\usepackage[compat=1.1.0]{tikz-feynman}
\usepackage{circuitikz}
\definecolor{pumpgate}{HTML}{2e8b57}
\definecolor{pumpjump}{HTML}{7b4fa0}

\newcommand{\bathamp}{0.45mm}%
\newcommand{\bathlambda}{1.7mm}%
\newcommand{\bathshaft}{1.3mm}%
\pgfdeclaredecoration{bath wave}{wave}{
  \state{wave}[width=0.06mm, next state=wave]{
    \pgfmathsetmacro\bwW{max(\pgfdecoratedpathlength-\bathshaft, 0.5*\bathlambda)}%
    \pgfmathsetmacro\bwL{2*\bwW/max(round(2*\bwW/\bathlambda), 1)}%
    \pgfmathsetmacro\bwd{\pgfdecoratedcompleteddistance}%
    \pgfmathsetmacro\bwenv{(\bwd >= \bwW) ? 0 :
      ((\bwd < \bwW - 0.5*\bwL) ? 1 : cos(180*(\bwd - \bwW + 0.5*\bwL)/\bwL)^2)}%
    \pgfmathsetmacro\bwy{\bathamp*sin(360*(\bwd/\bwL))*\bwenv}%
    \pgfpathlineto{\pgfqpoint{0pt}{\bwy pt}}%
  }
  \state{final}{\pgfpathlineto{\pgfpointdecoratedpathlast}}
}
\tikzfeynmanset{
  arrow size=1.1pt,
  every fermion={/tikz/color=memblue},
  every dot={/tikz/draw=couplerdark, /tikz/fill=couplergold},
  bath/.style={
    /tikz/draw=none,
    /tikz/color=bathred,
    /tikz/decoration={name=none},
    /tikz/postaction={
      /tikz/draw,
      /tikz/decoration={complete sines, amplitude=0.75mm, segment length=1.7mm},
      /tikz/decorate=true,
    },
  },
  charged bath/.style={
    /tikz/draw=none,
    /tikz/color=bathred,
    /tikz/decoration={name=none},
    /tikz/postaction={
      /tikz/draw,
      /tikz/line join=round,
      /tikz/decoration={bath wave},
      /tikz/decorate=true,
    },
    /tikz/postaction={
      /tikz/decoration={markings, mark=at position 1 with {
        \draw[solid, line cap=round, line join=round]
          (-1.1mm, 0.7mm) -- (0,0) -- (-1.1mm,-0.7mm);}},
      /tikz/decorate=true,
    },
  },
  pump/.style={
    /tikz/draw=none,
    /tikz/decoration={name=none},
    /tikz/postaction={/tikz/draw=black!60, /tikz/line width=0.9pt, /tikz/dash pattern=on 1.8pt off 1.2pt},
  },
}
\tikzset{
  diag/.style={scale=0.75, line width=0.6pt,
    baseline={([yshift=-.5ex]current bounding box.center)},
    execute at end picture={\path ([yshift=-3pt]current bounding box.south) ([yshift=3pt]current bounding box.north);}},
  lbl/.style={font=\scriptsize},
  leg/.style={minimum width=1.25em, minimum height=1.35em, inner sep=0pt},
  elem/.style={circle, draw=bathred, fill=bathred!20, minimum size=2.6mm, inner sep=0pt},
}

\newcommand{\diagOnePhoton}{%
\begin{tikzpicture}[diag]
\begin{feynman}
  \vertex[leg] (a) at (-1.0,0) {$\hat a$};
  \vertex[dot, label={[lbl]below:$g_1$}] (v) at (0,0) {};
  \vertex (b) at (1.1,0);
  \diagram*{ (a) -- [fermion] (v)
               -- [charged bath, edge label={\scriptsize$\omega_a$}] (b) };
\end{feynman}
\end{tikzpicture}}

\newcommand{\diagTwoPhoton}{%
\begin{tikzpicture}[diag]
\begin{feynman}
  \vertex[leg] (a1) at (-0.95, 0.55) {$\hat a$};
  \vertex[leg] (a2) at (-0.95,-0.55) {$\hat a$};
  \vertex[dot, label={[lbl]below:$g_2$}] (v) at (0,0) {};
  \vertex (b) at (1.15,0);
  \diagram*{ (a1) -- [fermion] (v), (a2) -- [fermion] (v),
             (v) -- [charged bath, edge label={\scriptsize$2\omega_a$}] (b) };
\end{feynman}
\end{tikzpicture}}

\newcommand{\diagDephasing}{%
\begin{tikzpicture}[diag]
\begin{feynman}
  \vertex[leg] (a) at (-0.95, 0.6) {$\hat a$};
  \vertex[dot, label={[lbl]below left:$2g_2$}] (v) at (0,0) {};
  \vertex[leg] (c) at (0.95, 0.6) {$\hat a^\dagger$};
  \vertex (b) at (0,-0.9);
  \diagram*{ (a) -- [fermion] (v), (v) -- [fermion] (c),
             (v) -- [bath, edge label={\scriptsize$\omega\to0$}] (b) };
\end{feynman}
\end{tikzpicture}}

\newcommand{\diagKerr}{%
\begin{tikzpicture}[diag]
\begin{feynman}
  \vertex[leg] (a1) at (-1.45, 0.55) {$\hat a$};
  \vertex[leg] (a2) at (-1.45,-0.55) {$\hat a$};
  \vertex[dot] (v1) at (-0.45,0) {};
  \vertex[dot] (v2) at ( 0.45,0) {};
  \vertex[leg] (b1) at (1.45, 0.55) {$\hat a^\dagger$};
  \vertex[leg] (b2) at (1.45,-0.55) {$\hat a^\dagger$};
  \diagram*{ (a1) -- [fermion] (v1), (a2) -- [fermion] (v1),
             (v1) -- [charged bath, edge label={\scriptsize$2\omega_a$}] (v2),
             (v2) -- [fermion] (b1), (v2) -- [fermion] (b2) };
\end{feynman}
\end{tikzpicture}}

\newcommand{\diagLongitudinal}{%
\begin{tikzpicture}[diag]
\begin{feynman}
  \vertex[leg] (a1) at (-0.95, 0.95) {$\hat a$};
  \vertex[dot] (v1) at (0, 0.4) {};
  \vertex[leg] (b1) at (0.95, 0.95) {$\hat a^\dagger$};
  \vertex[leg] (a2) at (-0.95,-0.95) {$\hat a$};
  \vertex[dot] (v2) at (0,-0.4) {};
  \vertex[leg] (b2) at (0.95,-0.95) {$\hat a^\dagger$};
  \diagram*{ (a1) -- [fermion] (v1), (v1) -- [fermion] (b1),
             (a2) -- [fermion] (v2), (v2) -- [fermion] (b2),
             (v1) -- [bath, edge label={\scriptsize$\omega\to0$}] (v2) };
\end{feynman}
\end{tikzpicture}}

\newcommand{\diagJointLoss}{%
\begin{tikzpicture}[diag]
\begin{feynman}
  \vertex[leg] (ac) at (-0.95, 0.55) {$\hat a_c$};
  \vertex[leg] (at) at (-0.95,-0.55) {$\hat a_t$};
  \vertex[dot, label={[lbl]below:$g_{ct}$}] (v) at (0,0) {};
  \vertex (b) at (1.6,0);
  \diagram*{ (ac) -- [fermion] (v), (at) -- [fermion] (v),
             (v) -- [charged bath, edge label={\scriptsize$\omega_{a,c}+\omega_{a,t}$}] (b) };
\end{feynman}
\end{tikzpicture}}

\newcommand{\diagTransfer}{%
\begin{tikzpicture}[diag]
\begin{feynman}
  \vertex[leg] (ac) at (-0.95, 0.6) {$\hat a_c$};
  \vertex[dot, label={[lbl]below left:$g_{ct}$}] (v) at (0,0) {};
  \vertex[leg] (at) at (0.95, 0.6) {$\hat a_t^\dagger$};
  \vertex (b) at (0,-0.9);
  \diagram*{ (ac) -- [fermion] (v), (v) -- [fermion] (at),
             (v) -- [charged bath, edge label={\scriptsize$\omega_{a,c}-\omega_{a,t}$}] (b) };
\end{feynman}
\end{tikzpicture}}

\newcommand{\diagNetworkGate}{%
\begin{tikzpicture}[diag]
\begin{feynman}
  \vertex[leg] (ac) at (-0.95, 1.1) {$\hat a_c$};
  \vertex[dot, label={[lbl]above right:$g_1^{(c)}$}] (vc) at (0, 0.55) {};
  \vertex[leg] (at1) at (-0.95,-1.1) {$\hat a_t$};
  \vertex[crossed dot] (vt) at (0,-0.55) {};
  \vertex[leg] (at2) at (0.95,-1.1) {$\hat a_t^\dagger$};
  \vertex (p) at (0,-1.75) {\scriptsize$\omega_{a,c}$};
  \diagram*{ (ac) -- [fermion] (vc),
             (vc) -- [charged bath, edge label={\scriptsize$\omega_{a,c}$}] (vt),
             (at1) -- [fermion] (vt), (vt) -- [fermion] (at2),
             (vt) -- [pump] (p) };
\end{feynman}
\end{tikzpicture}}

\newcommand{\diagEffectiveVertex}{%
\begin{tikzpicture}[diag]
\begin{feynman}
  \vertex[leg] (ac) at (-0.95, 1.1) {$\hat a_c$};
  \vertex[dot, label={[lbl]above right:$g_1^{(c)}$}] (vc) at (0, 0.55) {};
  \vertex[leg] (at) at (-0.95,-1.1) {$\hat a_t$};
  \vertex[dot] (vt) at (0,-0.55) {};
  \vertex (b) at (1.05,-1.1);
  \diagram*{ (ac) -- [fermion] (vc),
             (vc) -- [charged bath, edge label={\scriptsize$\omega_{a,c}$}] (vt),
             (at) -- [fermion] (vt),
             (vt) -- [charged bath, edge label={\scriptsize$\omega_{a,c}+\omega_{a,t}$}] (b) };
\end{feynman}
\end{tikzpicture}}

\renewcommand{\Im}{\mathop{\mathrm{Im}}\nolimits}
\renewcommand{\Re}{\mathop{\mathrm{Re}}\nolimits}
\newcommand{\Tr}{\mathop{\mathrm{Tr}}\nolimits}
\newcommand{\dd}{\mathrm{d}}
\newcommand{\ee}{e}
\newcommand{\ii}{i}
\newcommand{\D}{\mathcal{D}}
\newcommand{\RQ}{R_Q}
\newcommand{\phizpf}{\varphi_{a}}
\newcommand{\phib}{\hat{\varphi}_B}
\newcommand{\Zt}{Z}%
\newcommand{\Lt}{L_{\rm t}}%
\newcommand{\centcosb}{\mathop{\widetilde{\cos} }\phib}
\newcommand{\diagCouplerGate}{%
\begin{tikzpicture}[diag]
\begin{feynman}
  \vertex[leg] (ac) at (-0.95, 0.75) {$\hat a_c$};
  \vertex[crossed dot, label={[lbl]above right:$g_{ct}$}] (v) at (0,0) {};
  \vertex[leg] (at1) at (-0.95,-0.6) {$\hat a_t$};
  \vertex[leg] (at2) at (0.95,-0.6) {$\hat a_t^\dagger$};
  \vertex (p) at (0,-1.2) {\scriptsize$\omega_{a,c}$};
  \diagram*{ (ac) -- [fermion] (v),
             (at1) -- [fermion] (v) -- [fermion] (at2),
             (v) -- [pump] (p) };
\end{feynman}
\end{tikzpicture}}

\newcommand{\diagNetworkJump}{%
\begin{tikzpicture}[diag]
\begin{feynman}
  \vertex[leg] (ac) at (-1.0, 0.6) {$\hat a_c$};
  \vertex[crossed dot] (vc) at (0, 0.6) {};
  \vertex (p) at (0, 1.45) {\scriptsize$2\omega_{a,t}-\omega_{a,c}$};
  \vertex[leg] (at1) at (-1.0,-0.2) {$\hat a_t$};
  \vertex[leg] (at2) at (-1.0,-1.0) {$\hat a_t$};
  \vertex[dot] (vt) at (0,-0.6) {};
  \vertex[elem] (e) at (1.35,0) {};
  \diagram*{ (ac) -- [fermion] (vc), (vc) -- [pump] (p),
             (at1) -- [fermion] (vt), (at2) -- [fermion] (vt),
             (vc) -- [charged bath, edge label={\scriptsize$2\omega_{a,t}$}] (e),
             (vt) -- [charged bath, edge label'={\scriptsize$2\omega_{a,t}$}] (e) };
\end{feynman}
\end{tikzpicture}}

\newcommand{\diagGateLoss}{%
\begin{tikzpicture}[diag]
\begin{feynman}
  \vertex[leg] (ac) at (-1.0, 0.6) {$\hat a_c$};
  \vertex[dot] (vc) at (0, 0.6) {};
  \vertex[leg] (at1) at (-0.95,-1.15) {$\hat a_t$};
  \vertex[crossed dot] (vt) at (0,-0.6) {};
  \vertex[leg] (at2) at (0.95,-1.15) {$\hat a_t^\dagger$};
  \vertex (p) at (0,-1.55) {\scriptsize$\omega_{a,c}$};
  \vertex[elem] (e) at (1.35,0) {};
  \diagram*{ (ac) -- [fermion] (vc),
             (at1) -- [fermion] (vt) -- [fermion] (at2),
             (vt) -- [pump] (p),
             (vc) -- [charged bath, edge label={\scriptsize$\omega_{a,c}$}] (e),
             (vt) -- [charged bath, edge label'={\scriptsize$\omega_{a,c}$}] (e) };
\end{feynman}
\end{tikzpicture}}

\newcommand{\diagTargetSideband}{%
\begin{tikzpicture}[diag]
\begin{feynman}
  \vertex[leg] (at) at (-1.0,0) {$\hat a_t$};
  \vertex[crossed dot] (v) at (0,0) {};
  \vertex (b) at (3.4,0);
  \vertex (p) at (0,-1.15) {\scriptsize$2\omega_{a,t}-\omega_{a,c}$};
  \diagram*{ (at) -- [fermion] (v)
               -- [charged bath, edge label={\scriptsize$\omega_{a,t}\pm(2\omega_{a,t}-\omega_{a,c})$}] (b),
             (v) -- [pump] (p) };
\end{feynman}
\end{tikzpicture}}

\newcommand{\diagControlSideband}{%
\begin{tikzpicture}[diag]
\begin{feynman}
  \vertex[leg] (ac) at (-1.0,0) {$\hat a_c$};
  \vertex[crossed dot] (v) at (0,0) {};
  \vertex (b) at (1.7,0);
  \vertex (p) at (0,-1.15) {\scriptsize$2\omega_{a,t}-\omega_{a,c}$};
  \diagram*{ (ac) -- [fermion] (v)
               -- [charged bath, edge label={\scriptsize$2\Delta_{ct}$}] (b),
             (v) -- [pump] (p) };
\end{feynman}
\end{tikzpicture}}

\newcommand{\diagEffectiveTransfer}{%
\begin{tikzpicture}[diag]
\begin{feynman}
  \vertex[leg] (ac) at (-0.95, 1.1) {$\hat a_c$};
  \vertex[dot, label={[lbl]above right:$g_1^{(c)}$}] (vc) at (0, 0.55) {};
  \vertex[dot] (vt) at (0,-0.55) {};
  \vertex[leg] (at) at (1.0,-0.55) {$\hat a_t^\dagger$};
  \vertex (b) at (0,-1.65);
  \diagram*{ (ac) -- [fermion] (vc),
             (vc) -- [charged bath, edge label={\scriptsize$\omega_{a,c}$}] (vt),
             (vt) -- [fermion] (at),
             (vt) -- [charged bath, edge label'={\scriptsize$\omega_{a,c}-\omega_{a,t}$}] (b) };
\end{feynman}
\end{tikzpicture}}

\begin{document}
\title{Dissipative cat qubits without buffer modes}

\author{Samuel Cailleaux}
\affiliation{Laboratoire de Physique de l'Ecole Normale Sup\'erieure, Mines Paris-PSL, Inria, ENS-PSL, Universit\'e PSL, CNRS, Sorbonne Universit\'e, Paris, France}
\author{Philippe Campagne-Ibarcq}
\affiliation{Laboratoire de Physique de l'Ecole Normale Sup\'erieure, Mines Paris-PSL, Inria, ENS-PSL, Universit\'e PSL, CNRS, Sorbonne Universit\'e, Paris, France}
\date{\today}

\begin{abstract}
Engineered dissipation autonomously protects quantum information, most prominently in dissipative cat qubits, where a lossy buffer mode turns a nonlinear interaction into two-photon dissipation. In realistic circuits, the same interaction, together with the filters and parasitic modes around the buffer, also opens undesired dissipation channels and induces Lamb shifts that a single-mode description does not capture. We introduce a general framework for such circuits, which allows their design to be optimized beyond the single-buffer picture. In our approach, the mode that carries the quantum information, the memory, couples directly, through a Josephson coupler, to a structured linear environment, and we express its one- and two-photon loss rates, dephasing, and Lamb shifts in terms of the impedance $\Zt(\omega)$ of the environment. The usual buffer formulas are recovered as the single-pole limit of our model, in which the adiabatic-elimination condition becomes a Markov condition on the correlation time of the environment. The ratio of the spurious one-photon loss rate to the two-photon loss rate is set by the out-of-band rejection of the environment, which the single pole of a buffer ties to its correlation time. With the same correlation time and phase fluctuations as a buffer, a band-pass filter of several coupled resonators raises the two-photon rate by a factor of order two and rejects spurious transitions by orders of magnitude. We then extend the treatment to several memories coupled to a common multiport environment, whose impedance matrix sets both the parametric interactions on which entangling gates rely and the dissipative channels that accompany them. Our formulation reduces the design of cat-qubit architectures to the well-established problem of microwave network synthesis, and lifts constraints inherent to single-buffer circuits.
\end{abstract}

\maketitle

\section{Introduction}\label{sec:intro}

Engineered dissipation turns the coupling of a quantum system to its environment, usually the source of decoherence, into a resource for state preparation and quantum error correction~\cite{poyatosQuantumReservoirEngineering1996, harringtonEngineeredDissipationQuantum2022}. In dissipative error correction, engineered interactions channel the entropy generated by errors into a cold reservoir, so that the correction runs continuously, without the measurement and classical feedback of conventional schemes. Superconducting circuits are well suited to this autonomous approach: since $\hbar\omega\gg k_BT$ at microwave frequencies and millikelvin temperatures, a matched transmission line acts as a reservoir at nearly zero temperature, and Josephson junctions supply the strong, nearly dissipationless nonlinearities needed to engineer the desired interactions, tunable by flux or microwave pumps. Engineered dissipation has been used to stabilize entanglement between two qubits~\cite{shankarAutonomouslyStabilizedEntanglement2013}, to correct logical qubits built from a few transmons~\cite{kapitVerySmallLogical2016, liAutonomousErrorCorrection2024} and to protect bosonic codes, in which the large Hilbert space of an oscillator provides the redundancy needed for error correction, such as cat, binomial and Gottesman--Kitaev--Preskill codes~\cite{mirrahimiDynamicallyProtectedCatqubits2014, leghtasConfiningStateLight2015, michaelNewClassQuantum2016, gertlerProtectingBosonicQubit2021, gottesmanEncodingQubitOscillator2001, sellemDissipativeProtectionGKP2025}.

The generic recipe to engineer dissipation is to combine a multiphoton transition, activated by a driven nonlinearity, with the emission of single photons into a cold bath. This dissipation is usually mediated by an auxiliary lossy mode $\hat b$, the buffer, of linewidth $\kappa_b$. To engineer a Lindblad dissipator $\D[\hat L]$ acting on a target mode, with $\hat L$ an operator of that mode, the nonlinearity is used to activate the interaction $\hbar g(\hat L\hat b^\dagger+\hat L^\dagger\hat b)$, which is static in the rotating frame of both modes. When $\kappa_b$ is large compared with $g$ times the typical matrix elements of $\hat L$, adiabatic elimination of the fast-relaxing buffer leaves the target mode with the dissipator $(4g^2/\kappa_b)\D[\hat L]$~\cite{mirrahimiMathematicalMethodsModeling2021, robinConvergenceBipartiteOpen2024}. The same nonlinearity, however, can also couple the target mode to the buffer through spurious terms, which the rotating-wave approximation neglects because they are not resonant. Since these terms do not rotate infinitely fast, they nevertheless open undesired dissipation channels. Through the virtual exchange of excitations with the buffer, they also induce frequency shifts, which may depend on the photon number. We refer to these shifts, which survive far off resonance, as Lamb shifts.

For concreteness, we now focus on the dissipative stabilization of cat qubits. Their logical states are the coherent states $\lvert\pm\alpha\rangle$ of a microwave mode, hereafter the memory, and the two-photon dissipator $\kappa_2\D[\hat a^2-\alpha^2]$ confines the memory to the two-dimensional manifold they span~\cite{mirrahimiDynamicallyProtectedCatqubits2014}. It is usually obtained from the pair-exchange interaction $\hbar g_2^{\rm buf}[(\hat a^2-\alpha^2)\hat b^\dagger+{\rm h.c.}]$, that is, from the interaction above with $\hat L=\hat a^2-\alpha^2$, so that $\kappa_2=4(g_2^{\rm buf})^2/\kappa_b$. Kerr-cat qubits, which are confined by a Hamiltonian instead~\cite{puriEngineeringQuantumStates2017, grimmStabilizationOperationKerrcat2020}, are not considered here, although frequency-selective dissipation also benefits them~\cite{puttermanStabilizingBosonicQubit2022}. Bit flips are then suppressed exponentially in $|\alpha|^2$, while phase flips grow only linearly~\cite{lescanneExponentialSuppressionBitflips2020, berdouOneHundredSecond2023, regladeQuantumControlCat2024}, so that these qubits are strongly biased and a repetition code suffices to correct them~\cite{guillaudRepetitionCatQubits2019, chamberlandBuildingFaulttolerantQuantum2022, puttermanHardwareefficientQuantumError2025, hannHybridCatTransmonArchitecture2025}. The pair exchange is activated by a pump at $|2\omega_a-\omega_b|$~\cite{leghtasConfiningStateLight2015, touzardCoherentOscillationsQuantum2018, lescanneExponentialSuppressionBitflips2020}, by directly placing the buffer at $\omega_b=2\omega_a$ in autoparametric designs~\cite{marquetAutoparametricResonanceExtending2024}, or by a dc-voltage-biased junction~\cite{aissaouiCatQubitStabilization2026, paradinaEngineeringMultiphotonDissipation2026}. Focusing for simplicity on the autoparametric setting, a first undesired dissipation channel originates from a spurious static single-photon exchange interaction $\hbar g_1^{\rm buf}(\hat a\hat b^\dagger+\hat a^\dagger\hat b)$, which rotates at $\omega_b-\omega_a$ in the frame of the modes and yields the one-photon loss $\kappa_1\D[\hat a]$, with $\kappa_1\simeq (g_1^{\rm buf})^2\kappa_b/(\omega_b-\omega_a)^2$, and thus phase flips at the rate $\kappa_1|\alpha|^2$. As detailed below, flux-pumped devices are plagued by a similar channel. In principle, this single-photon exchange can be suppressed by a careful design of the coupler. As argued below, however, its cancellation is not robust, and we keep it in our analysis as the prototype of an undesired interaction detrimental to cat qubits. Pumped couplings and higher-order multiphoton interactions open further channels, which we do not consider explicitly, although our analysis of the one- and two-photon channels extends to them directly. In multi-qubit processors, finally, the shared environment adds crosstalk and correlated errors to this list.

Rather than relying on the cancellation of the single-photon interaction alone, experiments usually suppress $\kappa_1$ with a Purcell filter in series with the buffer~\cite{reedFastResetSuppressing2010, jeffreyFastAccurateState2014, chamberlandBuildingFaulttolerantQuantum2022, regladeQuantumControlCat2024, puttermanPreservingPhaseCoherence2025}. The filter is usually left out of the quantum model, although it can invalidate the Markovian description of the buffer loss, and imperfect microwave engineering adds spurious modes that act as further buffers. This calls for a model that treats the buffer, the filter and the environment together. More broadly, it invites one to regard the whole linear environment of the memory as a response to be tailored with the toolbox of network synthesis, as is done for impedance-engineered parametric amplifiers~\cite{royBroadbandParametricAmplification2015, naamanSynthesisParametricallyCoupled2022}.
\begin{figure}[t]
\centering
\includegraphics[width=0.45\textwidth]{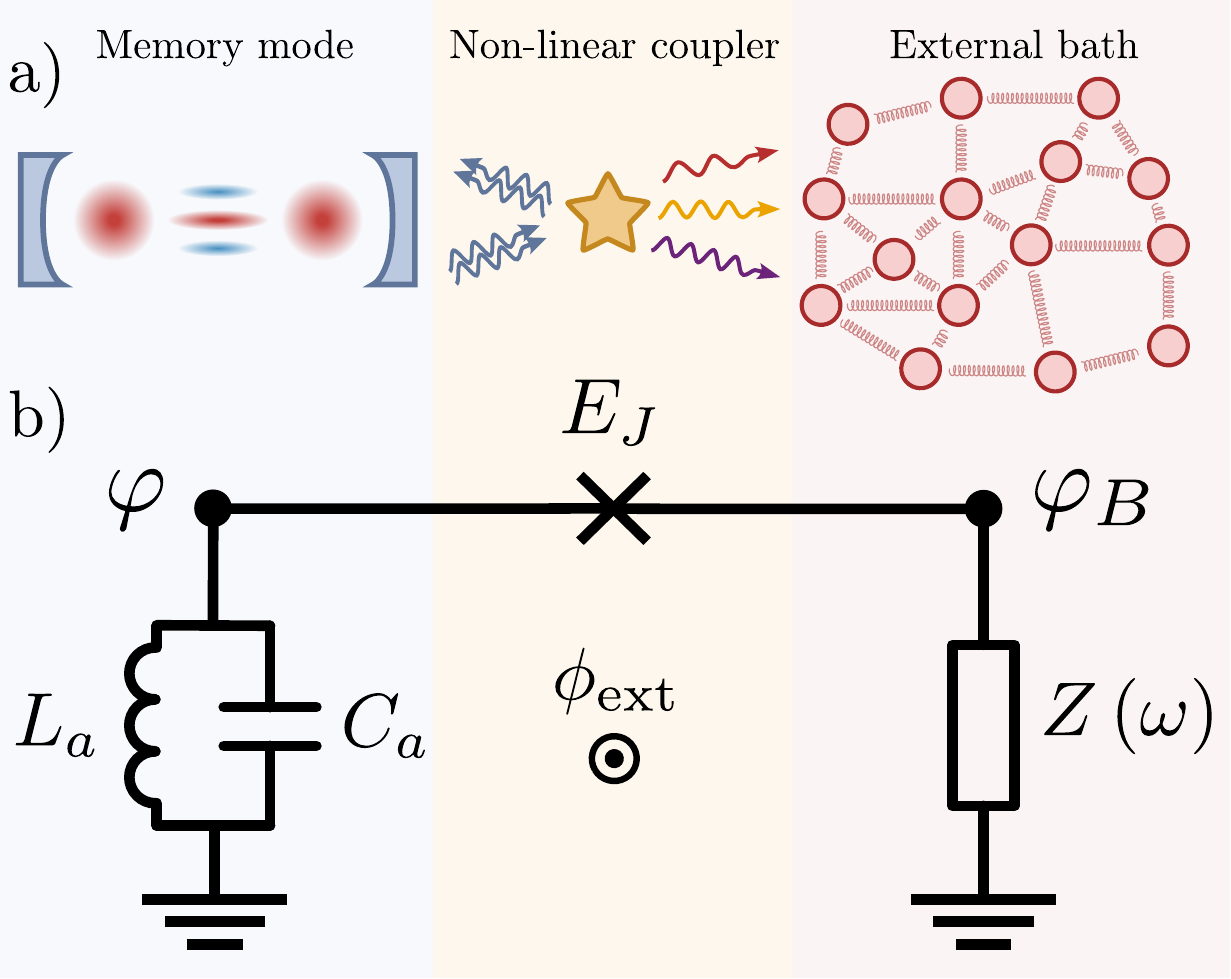}
\caption{a) General principle of dissipative cat-state stabilization. A harmonic memory mode is nonlinearly coupled to an external dissipative bath, allowing memory photons to be exchanged with the bath through multi-photon processes. b) Buffer-free architecture considered here. A harmonic $L_aC_a$ memory mode is connected through a Josephson junction to a linear dissipative environment described by an impedance $\Zt(\omega)$ that is inductive at zero frequency, Eq.~\eqref{eq:zt-def}. This low-frequency inductive response allows us to apply an external dc magnetic flux bias $\phi_{\rm ext}$ which enables three-wave mixing between the memory and the bath. Shaping the spectrum of $\Zt(\omega)$ then selects which of these processes are active: the environment is made lossy at the frequency of the photons emitted when memory photon pairs are converted, and reflective elsewhere.
}
\label{fig:single-circuit}
\end{figure}

In this work, we show that a dedicated buffer mode is only one particular realization of the generic dissipative environment that dissipation engineering requires. We consider a generic model in which the memory couples through a flux-biased Josephson coupler to a linear environment characterized by its impedance $\Zt(\omega)$ seen from the coupler port (Fig.~\ref{fig:single-circuit})~\cite{voolIntroductionQuantumElectromagnetic2017a, parra-rodriguezQuantumFluctuationsElectrical2022a}. The coupler enables a collection of multiphoton processes, with selection rules set by the flux bias. Each process yields a dissipator and a corresponding Lamb shift, whose rates are set by $\Re\Zt$ and $\Im\Zt$ at a process-dependent frequency, with no bath mode singled out. For a static flux bias this frequency is $n\omega_a$, with $n$ the order of the process ($n=1$ for single-photon exchange, $n=2$ for pair exchange), and a flux pump at $\omega_p$ shifts it at will. As mentioned above, fine-tuning the dc bias may in principle cancel the single-photon exchange, and thereby $\kappa_1$ (Sec.~\ref{sec:weak}), but this cancellation is not robust, as magnetic fluxes drift. A complementary, more robust approach consists in shaping the environment into a band-pass filter, with a high resistance at the frequency of the pair-exchange process and a strong rejection at that of single-photon exchange. While a buffer appears as the single-pole limit of such an environment, giving $\Zt(\omega)$ a richer structure evades a trade-off inherent to single-buffer circuits. Indeed, eliminating the environment from the dynamics requires its correlation time to be short compared with the characteristic times of the multiphoton processes. In the single-pole case this time is set by the buffer linewidth, which also sets the out-of-band rejection and thereby the ratio $\kappa_2/\kappa_1$. In the multi-pole case, the correlation time and the rejection are no longer tied to each other, which allows for larger ratios $\kappa_2/\kappa_1$ at fixed correlation time~\cite{puttermanStabilizingBosonicQubit2022}. Purcell filters already exploit this freedom, and our formalism treats the buffer, the filter and the rest of the environment on the same footing. The formalism carries over to higher-order channels and, in principle, to other dissipatively stabilized systems, and opens their design to the systematic tools of network synthesis.

The paper is organized as follows. Section~\ref{sec:single} sets up the model and derives the master equation of a single memory. For the sake of pedagogy, the coupler is first taken static. Section~\ref{sec:weak} then gives the rates and Lamb shifts in the limit of weak phase fluctuations of the environment (low impedance), and shows that the coupler also ties the photon number to the low-frequency noise of the inductive shunt that the flux bias requires, which makes autoparametric operation sensitive to slow fluctuations of the loop phase at first order. Section~\ref{sec:pump} extends these results to a flux-pumped coupler, the configuration of most experiments, and shows that the pump moves the two-photon transition, and this dephasing channel, to frequencies of choice. Section~\ref{sec:buffer-limit} recovers the buffer-based formulas as the single-pole limit, the adiabaticity condition becoming the requirement that $\Zt(\omega)$ vary slowly on the scale of the rates it induces, illustrates the central result above on a Butterworth band-pass filter, and shows that the induced Kerr nonlinearity can be canceled by a slight detuning. Section~\ref{sec:largeZ} treats the high-impedance regime, in which the rates follow from nonlinear bath correlators that relate the buffer-free cat qubit to the $P(E)$ theory of dynamical Coulomb blockade~\cite{devoretEffectElectromagneticEnvironment1990, ingoldChargeTunnelingRates1992c}. Section~\ref{sec:multi} extends the treatment to several memories and to the CNOT gate that entangles them. The gate is first activated through a coupler shared by the two memories, for which the single-memory results directly give the spurious processes that accompany it, and then through a shared environment, whose impedance matrix sets both the interaction that carries the gate and the correlated errors that come with it, at idle and during the gate. Section~\ref{sec:discussion} delimits the validity of the approximations on which the treatment rests, and Sec.~\ref{sec:outlook} discusses design trade-offs and open questions. The appendices treat the junction capacitance, the Markov criterion, and the polaron transform of the longitudinal channel, and test the main results against simulations in which the environment is kept as explicit modes. A last appendix gathers the details of the multi-memory treatment: the derivations for the gate through a shared coupler, the cross terms between degenerate memories, and the gate mediated by the environment.

\section{Single memory mode coupled to a bath}\label{sec:single}
\subsection{Model}\label{sec:model}
We consider the circuit depicted in Fig.~\ref{fig:single-circuit}, in which a single harmonic mode (the memory) is nonlinearly coupled to a general linear electromagnetic environment. The memory Hamiltonian is $\hat H_0=\hbar\omega_a\hat a^\dagger \hat a$ and its phase coordinate reads
\begin{equation}
    \hat\varphi=\phizpf(\hat a+\hat a^\dagger),
    \label{eq:phi-memory}
\end{equation}
where $\phizpf$ is the zero-point phase fluctuation of the memory. The environment is modeled as a linear circuit of impedance $\Zt(\omega)$, represented by the phase operator $\phib$ across that impedance. The contribution of the coupler to the circuit Hamiltonian is
\begin{equation}
    \hat H_{\rm int}= -E_J\cos(\hat\varphi-\phib+\phi_{\rm ext}),
    \label{eq:ats-hamiltonian}
\end{equation}
with $E_J$ the Josephson energy and $\phi_{\rm ext}$ the reduced external flux, that is, the applied flux in units of $\hbar/2e$. This flux is static until Sec.~\ref{sec:pump}, where a flux pump is added. Threading a flux requires a superconducting loop closed through the environment, so that the impedance seen from the coupler port is itself inductive at zero frequency,
\begin{equation}
    \Zt(\omega)\simeq-\ii\omega\Lt \qquad (\omega\to0),
    \label{eq:zt-def}
\end{equation}
where $\Lt$ is the inductance it presents at zero frequency. The environment is in thermal equilibrium at temperature $T$, and $\langle\cdot\rangle_B$ denotes the average over this state. Since the environment is linear, $\phib$ is a Gaussian variable, fully characterized by its stationary correlation function~\cite{voolIntroductionQuantumElectromagnetic2017a, parra-rodriguezQuantumFluctuationsElectrical2022a}
\begin{multline}
    \langle \phib(t+\tau)\phib(t)\rangle_B
    =2\int_0^\infty \frac{\dd\omega}{\omega}
    \frac{\Re\Zt(\omega)}{\RQ}\\
    \times\left[\left(n_{\rm th}(\omega)+1\right)\ee^{-\ii\omega\tau}
    +n_{\rm th}(\omega)\,\ee^{\ii\omega\tau}\right],
    \label{eq:bath-correlator-finiteT}
\end{multline}
where $\RQ=h/(2e)^2$ is the superconducting resistance quantum and $n_{\rm th}(\omega)=[\ee^{\hbar\omega/k_BT}-1]^{-1}$ is the mean thermal photon number of the bath at frequency $\omega$. The inductive behavior of $\Zt(\omega)$ at zero frequency plays a double role: besides providing the loop for the flux bias, it short-circuits the dissipative environment seen by the coupler at low frequency, where $\Re\Zt(\omega)$ vanishes at least as $\omega^2$, which renders the infrared part of Eq.~\eqref{eq:bath-correlator-finiteT} convergent. For the sake of simplicity we neglect the intrinsic capacitance of the junction for now and return to it in Appendix~\ref{app:junction_capacitance}, where we show that it renormalizes the impedance seen by the coupler and adds a linear charge coupling to the dissipative bath.

In order to generate terms that exchange two memory photons for one bath photon, we operate the circuit at $\phi_{\rm ext}=\pi/2$, for which $\cos(\hat\varphi-\phib+\pi/2)=-\sin(\hat\varphi-\phib)$ and Eq.~\eqref{eq:ats-hamiltonian} becomes $\hat H_{\rm int}=E_J\sin(\hat\varphi-\phib)$. The applied flux that realizes this point differs from $\pi/2$ by two small static shifts, the offset $\Delta\varphi$ introduced below and the screening of the loop by the static current of the junction, of order $E_J\Lt/(\hbar/2e)^2$ (Sec.~\ref{sec:weak}). The coupler is then odd in $\hat\varphi-\phib$: its expansion contains the three-wave-mixing term $\hat\varphi^2\phib$, which is absent from the even coupler obtained at $\phi_{\rm ext}=0$, and no direct bilinear term $\hat\varphi\phib$, which only reappears through the offset $\Delta\varphi$ introduced below. Since $\sin(\hat\varphi-\phib)$ has a nonvanishing bath average, which acts on the memory alone, we subtract it from the interaction and absorb it into the memory Hamiltonian in order to center the interaction. For Gaussian bath fluctuations,
\begin{gather}
    \langle\sin(\hat\varphi-\phib)\rangle_B=
    \ee^{-\langle\phib^2\rangle_B/2}\sin\hat\varphi,\label{eq:debye-waller-factor}\\[4pt]
    \langle\phib^2\rangle_B=2\int_0^\infty\frac{\dd\omega}{\omega}
    \frac{\Re\Zt(\omega)}{\RQ}\left(2n_{\rm th}(\omega) + 1\right),
    \label{eq:phib-variance}
\end{gather}
where the exponential prefactor is the Debye--Waller factor associated with the bath fluctuations~\cite{ingoldChargeTunnelingRates1992c, legerObservationQuantumManybody2019a}. It renormalizes the Josephson energy seen by the memory, and a similar factor suppresses the rates in the high-impedance regime of Sec.~\ref{sec:largeZ}, where it becomes important. Absorbing this mean value into the memory Hamiltonian, the centered interaction reads, keeping the symbol $\hat H_{\rm int}$ for the interaction at each stage of its expansion below, the context fixing which form is meant,
\begin{equation}
    \hat H_{\rm int}=E_J
    \left[\sin(\hat\varphi-\phib)-\langle\sin(\hat\varphi-\phib)\rangle_B\right],
    \label{eq:hint-centered}
\end{equation}
while the memory Hamiltonian becomes
\begin{equation}
    \hat H_0 = \hbar\omega_a \hat a^\dagger \hat a + E_J \ee^{-\langle\phib^2\rangle_B/2} \sin \hat\varphi .
    \label{eq:H0-shifted}
\end{equation}
In the limit of small $\phizpf$ we may set $\sin\hat\varphi\simeq\hat\varphi$, which holds as long as the phase excursion of the memory remains small, $\phizpf|\alpha|\ll1$ (Sec.~\ref{sec:disc-expansion}). To leading order in $\phizpf$, the only effect of the mean-field term in Eq.~\eqref{eq:H0-shifted} is then to displace the equilibrium position of the oscillator, $\hat\varphi\to\hat\varphi+\Delta\varphi$, by
\begin{equation}
    \Delta \varphi= -\frac{2E_J \phizpf^2 \ee^{-\langle\phib^2\rangle_B/2}}{\hbar\omega_a},
    \label{eq:displacement}
\end{equation}
which yields, in this displaced frame,
\begin{equation}
    \hat H_{\rm int} = E_J  \left[\sin(\hat\varphi-\phib+\Delta\varphi)-\langle\sin(\hat\varphi-\phib+\Delta\varphi)\rangle_B\right].
    \label{eq:hint-displaced}
\end{equation}
The residual linear coupling to $\phib$ induced by $\Delta\varphi$ [see Eq.~\eqref{eq:pert-hint} below] can be canceled to leading order by biasing the loop slightly away from $\pi/2$, at $\phi_{\rm ext}=\pi/2-\Delta\varphi$. We nevertheless keep $\Delta\varphi$ finite in what follows, in order to display explicitly how a residual linear coupling to $\phib$ generates one-photon loss.

We now derive an effective dynamics for the memory by eliminating the bath. The analysis below assumes that $\Zt(\omega)$ varies slowly on the scale of the rates induced by the coupling, so that the Born--Markov and secular approximations can be applied locally at each transition frequency~\cite{breuerTheoryOpenQuantum2002, gardinerQuantumNoiseHandbook2004}. The validity of the Markov approximation is studied in Appendix~\ref{app:markov}. Restricting ourselves to one- and two-photon processes, the evolution of the memory density matrix takes the Lindblad form
\begin{align}
    \dot{\hat\rho}=-\frac{\ii}{\hbar}[\hat H_0+\hat H_{\rm LS},\hat\rho]
    &+\kappa_1\D[\hat a]\hat\rho +\kappa_1^\uparrow  \D[\hat a^\dagger]\hat\rho \nonumber\\
    &+\kappa_2\D[\hat a^2]\hat\rho +\kappa_2^\uparrow   \D[\hat a^{\dagger2}]\hat\rho \nonumber\\
    &+\kappa_\varphi  \D[\hat a^\dagger \hat a]\hat\rho ,
    \label{eq:master-no-pump}
\end{align}
where $\hat H_0=\hbar\omega_a\hat a^\dagger\hat a$ now denotes the memory Hamiltonian after the displacement, $\D[\hat L]\hat\rho=\hat L\hat\rho\hat L^\dagger-\frac{1}{2}\{\hat L^\dagger\hat L,\hat\rho\}$, $\kappa_1$ and $\kappa_2$ are the one- and two-photon loss rates, $\kappa_{1}^\uparrow$ and $\kappa_2^\uparrow$ the corresponding gain rates, $\kappa_\varphi$ the dephasing rate, and $\hat H_{\rm LS}$ the Lamb-shift Hamiltonian that collects the coherent corrections to the dynamics,
\begin{equation}
    \hat H_{\rm LS}=\hbar\delta_1 \hat a^\dagger \hat a+\hbar\delta_2 \hat a^{\dagger 2} \hat a^2 + \hbar\delta_0 \hat a^\dagger \hat a \hat a^\dagger \hat a,
    \label{eq:H-LS}
\end{equation}
where the last operator is deliberately not normal-ordered, so as to make the contribution of the zero-frequency (longitudinal) channel apparent. Each term of Eq.~\eqref{eq:H-LS} is the coherent companion of the dissipator of the same order in Eq.~\eqref{eq:master-no-pump}: $\delta_1$ of $\kappa_1$, $\delta_2$ of $\kappa_2$, and $\delta_0$ of $\kappa_\varphi$. The intrinsic loss of the memory, which is not described by Eq.~\eqref{eq:ats-hamiltonian}, adds to $\kappa_1$ and is left implicit. We now express these quantities in terms of $\Zt(\omega)$.

\subsection{Low-impedance limit}\label{sec:weak}
We first consider the weak-fluctuation limit, in which, besides the memory ($\phizpf\ll 1$, as above), the environment is also low-impedance, $\langle\phib^2\rangle_B\ll1$. Expanding Eq.~\eqref{eq:hint-displaced} to second order in $\hat\varphi$ and to first order in $\phib$ and in $\Delta\varphi$ gives
\begin{equation}
    \hat H_{\rm int}\simeq \frac{E_J}{2}\hat\varphi^2\phib+\Delta\varphi E_J\, \hat\varphi\,\phib,
    \label{eq:pert-hint}
\end{equation}
where terms involving only the memory disappear since we centered the interaction. We also discard a term $-E_J\phib$ that acts on the bath alone. Indeed, since the bath is linear, it leaves the bath fluctuations unchanged and only displaces the equilibrium phase across the environment, by $E_J\Lt/(\hbar/2e)^2=\Lt/L_J$, with $L_J=(\hbar/2e)^2/E_J$ the Josephson inductance and $\Lt$ the static susceptibility of the environment to a current bias [Eq.~\eqref{eq:zt-def}]. Expressing $\hat H_{\rm int}$ in this displaced frame of the bath cancels the linear drive, at the cost of an added contribution $-\Lt/L_J$ to the offset $\Delta\varphi$. This offset remains small for $\Lt\ll L_J$, and it could be absorbed by adjusting $\phi_{\rm ext}$, but we keep it finite for the reason given in Sec.~\ref{sec:model}. The constant part of $(\hat a+\hat a^\dagger)^2=\hat a^{\dagger2}+\hat a^2+2\hat a^\dagger\hat a+1$ in Eq.~\eqref{eq:pert-hint} adds the bath-only term $E_J\phizpf^2\phib/2$. Here again, this term only displaces the bath, and it is absorbed by displacing the frame and renormalizing $\Delta\varphi$, so that it is dropped below. In the interaction picture, Eq.~\eqref{eq:pert-hint} becomes
\begin{multline}
    \hat H_{\rm int}(t)=\hbar g_2\left(\hat a^{\dagger2}\ee^{2\ii\omega_at}
    +\hat a^2\ee^{-2\ii\omega_at}+2\hat a^\dagger \hat a\right)\phib(t)\\
    +\hbar g_1\left(\hat a^\dagger\ee^{\ii\omega_at}+\hat a\ee^{-\ii\omega_at}\right)\phib(t),
    \label{eq:interaction-picture-g1g2}
\end{multline}
with the one- and two-photon coupling constants
\begin{equation}
    g_1=\frac{\Delta\varphi E_J\phizpf}{\hbar},
    \qquad
    g_2=\frac{E_J\phizpf^2}{2\hbar}.
    \label{eq:g1g2}
\end{equation}
It exhibits three channels: a two-photon channel oscillating at $2\omega_a$, a one-photon channel at $\omega_a$, and a static, longitudinal channel proportional to $\hat a^\dagger \hat a$. The couplings $g_1$ and $g_2$ multiply the dimensionless phase $\phib$ of the environment, not the operator of a mode: the two-photon coupling of buffer-based designs is $g_2\varphi_b$, with $\varphi_b$ the zero-point phase of the buffer (Sec.~\ref{sec:buffer-limit}). The one-photon coupling $g_1$ collects every linear coupling of the memory to the bath. Besides the offset $\Delta\varphi$, it receives a contribution from the junction capacitance, whose amplitude adds coherently to that of the inductive coupling (Appendix~\ref{app:junction_capacitance}). The flux bias provides a knob to cancel the total static one-photon coupling in situ, capacitive part included. This cancellation, however, holds only at a single bias point and to leading order, so that it must be maintained against flux drifts, and it does not remove the one-photon channel that persists at high impedance even at $\Delta\varphi=0$ (Sec.~\ref{sec:largeZ}). In what follows we therefore keep $g_1$ finite, without reference to its exact origin, as the prototype of a spurious one-photon coupling. Within the Born--Markov and secular approximations, each of the oscillating system operators of Eq.~\eqref{eq:interaction-picture-g1g2} is associated with the one-sided transform of the bath correlation function, evaluated at its oscillation frequency~\cite{cattaneoLocalVsGlobal2019},
\begin{equation}
    Q(\omega)=\int_0^\infty \dd\tau\, \langle\phib(\tau)\phib(0)\rangle_B\ee^{\ii\omega\tau},
    \label{eq:q-def}
\end{equation}
whose real and imaginary parts yield, respectively, the dissipative rates and the Hamiltonian corrections of Eq.~\eqref{eq:master-no-pump}. Inserting Eq.~\eqref{eq:bath-correlator-finiteT} into Eq.~\eqref{eq:q-def}, the real part of $Q$ is fixed locally by the resistive response of the environment,
\begin{equation}
    \Re Q(\omega)=\frac{2\pi}{\omega}\frac{\Re\Zt(\omega)}{\RQ}\left[n_{\rm th}(\omega)+1\right].
    \label{eq:ReQ}
\end{equation}
Since $\Zt(-\omega)=\Zt(\omega)^*$, $\Re\Zt$ is even and, with $n_{\rm th}(-\omega)+1=-n_{\rm th}(\omega)$, Eq.~\eqref{eq:ReQ} also holds at negative frequencies, where it describes absorption from the bath. The imaginary part is a principal-value integral over the whole spectrum, but the symmetric combination that controls the Kerr shift and the direct part of the frequency shift collapses, through the Kramers--Kronig relation, to the reactive response at the single frequency $\omega$,
\begin{equation}
    \Im Q(\omega)+\Im Q(-\omega)=\frac{2\pi}{\omega}\frac{\Im\Zt(\omega)}{\RQ}.
    \label{eq:ImQ}
\end{equation}
The dissipative and coherent effects of each process in Eq.~\eqref{eq:interaction-picture-g1g2} can therefore be read from the same impedance, evaluated at the transition frequency of the process: $\Re\Zt$ fixes its dissipation rate, while $\Im\Zt$ fixes the magnitude of the corresponding Lamb shift.

\emph{One- and two-photon losses.} Evaluating the real part of $Q(\omega)$, the one- and two-photon loss rates read $\kappa_1=2g_1^2\,\Re Q(\omega_a)$ and $\kappa_2=2g_2^2\,\Re Q(2\omega_a)$, that is,
\begin{align}
    \kappa_1&=\frac{4\pi g_1^2}{\omega_a}\frac{\Re\Zt(\omega_a)}{\RQ}\left[n_{\rm th}(\omega_a) + 1\right],\label{eq:kappa1}\\
    \kappa_2&=\frac{2\pi g_2^2}{\omega_a}\frac{\Re\Zt(2\omega_a)}{\RQ}\left[n_{\rm th}(2\omega_a) + 1\right].\label{eq:kappa2-nopump}
\end{align}
Equations~\eqref{eq:kappa1} and~\eqref{eq:kappa2-nopump} already contain the central design statement of this work: the two channels are governed by the same impedance response evaluated at two different frequencies, so that, at low temperature, $k_BT\ll\hbar\omega_a$, the figure of merit
\begin{equation}
    \frac{\kappa_1}{\kappa_2}\simeq 2\left(\frac{g_1}{g_2}\right)^2
    \frac{\Re\Zt(\omega_a)}{\Re\Zt(2\omega_a)}
    \label{eq:figure-of-merit}
\end{equation}
factorizes into a circuit contribution, $(g_1/g_2)^2$, and a purely spectral contribution, fixed by the out-of-band rejection of the environment. Since the cancellation of $g_1$ by the flux bias is not robust, the spectral factor, set by the environment independently of the bias, is the robust handle on $\kappa_1$. The photon gain rates obey the detailed balance conditions
\begin{equation}
    \kappa_1^\uparrow = \ee^{-\hbar\omega_a/k_B T} \kappa_1,
    \qquad
    \kappa_2^\uparrow = \ee^{-2\hbar\omega_a/k_B T} \kappa_2,
    \label{eq:detailed-balance}
\end{equation}
as follows automatically from $\kappa_1^\uparrow=2g_1^2\Re Q(-\omega_a)$ and $\kappa_2^\uparrow=2g_2^2\Re Q(-2\omega_a)$.

\emph{Cat stabilization.} A two-photon drive can be engineered in the usual way~\cite{leghtasConfiningStateLight2015, lescanneExponentialSuppressionBitflips2020} by applying a drive at $2\omega_a$ to the environment, which displaces $\phib \to \phib + \epsilon_d \ee^{2\ii\omega_a t} + \epsilon_d^* \ee^{-2\ii\omega_a t}$ and yields, after a rotating-wave approximation, the two-photon drive $\epsilon_2 \hat a^2 + \epsilon_2^* \hat a^{\dagger 2}$ with
\begin{equation}
    \epsilon_2 = \hbar g_2 \epsilon_d.
    \label{eq:eps2}
\end{equation}
Together with Eq.~\eqref{eq:kappa2-nopump} this realizes the dissipator $\kappa_2\D[\hat a^2-\alpha^2]$ with $\alpha^2=-2\ii\epsilon_2^*/\hbar\kappa_2$, stabilizing the cat states $\lvert\pm\alpha\rangle$.

\emph{Dephasing.} The $\hat a^\dagger \hat a$ term of Eq.~\eqref{eq:interaction-picture-g1g2} probes the zero-frequency limit of the environmental spectrum and produces the dephasing term $\kappa_\varphi\D[\hat a^\dagger \hat a]$ of the master equation. Since this channel couples $2\hat a^\dagger\hat a$ to $\phib$ at zero frequency, $\kappa_\varphi=4g_2^2\left[\Re Q(0^+)+\Re Q(0^-)\right]$, that is, using Eq.~\eqref{eq:ReQ},
\begin{equation}
    \kappa_\varphi = \frac{8\pi g_2^2}{\RQ} \lim_{\omega\to0}\frac{\Re\Zt(\omega)}{\omega} \coth\left(\frac{\hbar\omega}{2k_B T}\right).
    \label{eq:kappaphi-nopump}
\end{equation}
This Markovian rate is valid only when the low-frequency correlation time of the environment is short compared with the dephasing time $1/\kappa_\varphi$. Therefore, two time scales must both be short compared with $1/\kappa_\varphi$: the thermal correlation time $\hbar/k_BT$ and the correlation time of the low-frequency current noise, $\Lt/R$ for the model of Eq.~\eqref{eq:kappaphi-RL} below (Sec.~\ref{sec:disc-markov}). At lower temperature or stronger dephasing, the longitudinal channel becomes non-Markovian. It is then treated non-perturbatively, without a Markov approximation, by the polaron transform of Appendix~\ref{app:polaron}, which yields a time-dependent dephasing rate whose long-time limit reproduces Eq.~\eqref{eq:kappaphi-nopump}. Since the limit $\omega\to0$ always lies in the thermal regime $\hbar\omega\ll k_BT$ at finite temperature, where $\coth(\hbar\omega/2k_BT)\simeq 2k_BT/\hbar\omega$, Eq.~\eqref{eq:kappaphi-nopump} can be rewritten exactly, and more transparently, as
\begin{equation}
    \kappa_\varphi = \frac{16\pi g_2^2 k_BT}{\hbar \RQ} \lim_{\omega\to0}\frac{\Re\Zt(\omega)}{\omega^2},
    \label{eq:kappaphi-classical}
\end{equation}
which makes explicit that this channel is driven by the classical low-frequency current noise of the environment. Indeed, approximating the environment near zero frequency as a resistance $R$ in parallel with its dc inductance $\Lt$, one finds $\Re\Zt(\omega)\simeq\omega^2\Lt^2/R$, hence
\begin{equation}
    \kappa_\varphi \simeq \frac{16\pi g_2^2 k_BT}{\hbar \RQ}\frac{\Lt^2}{R},
    \label{eq:kappaphi-RL}
\end{equation}
which can be interpreted as the Johnson--Nyquist current noise, filtered by the dc inductance, converted by the longitudinal coupling into dephasing of the memory. In autoparametric operation, where the two-photon exchange is resonant without a pump~\cite{marquetAutoparametricResonanceExtending2024}, this Markovian dephasing can be reduced through the dc inductance and the low-frequency loss of the environment. It vanishes when no resistive path connects the coupler port to ground at zero frequency, for instance when the dissipative load is reached through a capacitor: $\Re\Zt$ then falls off faster than $\omega^2$, the time-dependent rate $\kappa_\varphi(t)$ of Appendix~\ref{app:polaron} decays to zero, and only a transient dephasing remains. The loop that the flux bias requires, however, always retains mutual inductances with its surroundings, the bias line in the first place, whose low-frequency current noise dephases the memory in the same way. Slow fluctuations of the flux bias, moreover, enter Eq.~\eqref{eq:ats-hamiltonian} exactly as $\phib$ does, so that the static coupler converts them into frequency noise of the memory at first order.

\emph{Kerr and frequency shifts.} Returning to Eq.~\eqref{eq:interaction-picture-g1g2}, the coefficients of the Lamb-shift Hamiltonian $\hat H_{\rm LS}$ of Eq.~\eqref{eq:H-LS} are obtained by evaluating the imaginary part of $Q(\omega)$ at $\omega \in \{0, \pm \omega_a, \pm 2\omega_a\}$ and using the Kramers--Kronig relation that links $\Re \Zt$ and $\Im \Zt$. For the Kerr term,
\begin{align}
    \delta_2 &= g_2^2\left[\Im Q(2\omega_a)+\Im Q(-2\omega_a)\right]\nonumber \\
    &= g_2^2\,
    \frac{\pi}{\omega_a}\frac{\Im\Zt(2\omega_a)}{\RQ}.
    \label{eq:delta2}
\end{align}
The frequency shift of the memory is given by
\begin{align}
    \delta_1&= g_1^2\left[\Im Q(\omega_a)+\Im Q(-\omega_a)\right] + \delta_K\nonumber\\
    &=g_1^2\,
    \frac{2\pi}{\omega_a}\frac{\Im\Zt(\omega_a)}{\RQ}
    + \delta_K ,
    \label{eq:delta1}
\end{align}
where the first term is the direct contribution of the $\hat\varphi\phib$ coupling and the second, $\delta_K=4g_2^2\Im Q(-2\omega_a)$, collects the counter-rotating contribution of the two-photon channel, the factor $4$ arising from $\hat a^2\hat a^{\dagger2}=\hat a^{\dagger2}\hat a^2+4\hat a^\dagger\hat a+2$. Since it involves $\Im Q(-2\omega_a)$ alone rather than the symmetric combination of Eq.~\eqref{eq:ImQ}, it remains a principal-value integral over the spectrum,
\begin{equation}
    \delta_K = -8 g_2^2\,\mathcal{P}\!\int_0^{+\infty} \frac{\dd \omega}{\omega }\frac{\Re\Zt(\omega)}{\RQ}\left[\frac{n_{\rm th}(\omega) + 1}{2\omega_a + \omega} + \frac{n_{\rm th}(\omega)}{2\omega_a - \omega}\right],
    \label{eq:deltaK}
\end{equation}
with $\mathcal{P}$ representing the Cauchy principal value. Exact diagonalization of the memory coupled to a few lossless modes confirms these expressions (Appendix~\ref{app:numerics-lamb}).

\emph{Longitudinal shift.} Finally, the zero-frequency term of Eq.~\eqref{eq:interaction-picture-g1g2} produces the last term of Eq.~\eqref{eq:H-LS}, a contribution $\hbar\delta_0\hat n^2$ to the Kerr nonlinearity induced by the longitudinal coupling, which we refer to as the longitudinal shift. In contrast with the dephasing rate, the Born--Markov value of this shift, set by $\Im Q(0)$, remains finite even at $T=0$. Because the channel is longitudinal (it commutes with $\hat a^\dagger \hat a$), the polaron transform of Appendix~\ref{app:polaron} yields it to all orders in $g_2$, as the reorganization energy of the bath,
\begin{equation}
    \delta_0=-8g_2^2\int_0^\infty\frac{\dd\omega}{\omega^2}\frac{\Re\Zt(\omega)}{\RQ}.
    \label{eq:polaron-integral}
\end{equation}
The integral in Eq.~\eqref{eq:polaron-integral} is not independent of the reactive response: the Kramers--Kronig relation reads
\begin{equation}
    \lim_{\omega\to0}\frac{\Im\Zt(\omega)}{\omega}=-\frac{2}{\pi}\int_0^\infty\frac{\dd\omega}{\omega^2}\Re\Zt(\omega)=-\Lt ,
    \label{eq:sum-rule}
\end{equation}
where $\Lt$ is the dc inductance of the environment introduced in Eq.~\eqref{eq:zt-def}. Combining Eq.~\eqref{eq:sum-rule} with Eq.~\eqref{eq:polaron-integral},
\begin{equation}
    \delta_0=-\frac{4\pi g_2^2 \Lt}{\RQ},
    \label{eq:polaron-kerr}
\end{equation}
so that the longitudinal shift is negative and is determined by a single dc quantity, independently of any detail of the spectral shape of the environment. We will return in Sec.~\ref{sec:outlook} to the constraint that the sum rule~\eqref{eq:sum-rule} imposes on the achievable ratio $\kappa_2/|\delta_0|$.

\subsection{Flux pump}\label{sec:pump}
It is also possible to activate the two-photon exchange parametrically. A clean way of doing so is to replace the junction of Fig.~\ref{fig:single-circuit} by a SQUID, turning it into a flux tunable junction. Applying a flux pump to this SQUID yields an interaction Hamiltonian which, at $\phi_{\rm ext}=\pi/2$, is exactly that of the asymmetrically threaded SQUID (ATS)~\cite{lescanneExponentialSuppressionBitflips2020}, 
\begin{equation}
    \hat H_{\rm int}= -E_J\cos\left[\phi_{\rm pump}(t)\right]\cos(\hat\varphi-\phib+\phi_{\rm ext}),
\end{equation}
with the pump tone
\begin{equation}
    \phi_{\rm pump}(t)=\frac{\pi}{2}+\epsilon_p\ee^{\ii\omega_pt}+\epsilon_p^*\ee^{-\ii\omega_pt},
    \qquad |\epsilon_p|\ll1.
    \label{eq:pump-flux}
\end{equation}
At this bias point, $\cos\phi_{\rm pump}(t)\simeq-(\epsilon_p\ee^{\ii\omega_pt}+{\rm c.c.})$, so the static part of the coupler energy is suppressed and each term of Eq.~\eqref{eq:interaction-picture-g1g2} is shifted to the sidebands $\pm\omega_p$, so that $Q$ must now be evaluated at $\pm\omega_p$ for the longitudinal channel, at $\pm2\omega_a\pm\omega_p$ for the two-photon channel, and at $\pm\omega_a\pm\omega_p$ for the one-photon channel. The coupler is therefore off in the absence of the pump, and the frequency at which the environment must be lossy is no longer fixed by the memory frequency: the pump frequency $\omega_p$ can be chosen to place the two-photon transition inside the lossy band of $\Zt$ while keeping $\omega_a$ outside it. The one-photon channel, whose static coupling $g_1\propto\Delta\varphi$ vanishes together with the static coupler energy at this bias point, is discussed at the end of this subsection. Using Eq.~\eqref{eq:ReQ}, the two-photon rate becomes
\begin{equation}
    \kappa_2^{(p)}=2|\epsilon_p|^2g_2^2
    \left[\Re Q(2\omega_a+\omega_p)+\Re Q(2\omega_a-\omega_p)\right],
    \label{eq:kappa2-pump}
\end{equation}
that is, explicitly,
\begin{equation}
    \kappa_2^{(p)}=4\pi|\epsilon_p|^2 g_2^2\sum_{s=\pm}
    \frac{\Re\Zt(\omega_s)}{\RQ\,\omega_s}\left[n_{\rm th}(\omega_s)+1\right],
    \label{eq:kappa2-pump-explicit}
\end{equation}
with $\omega_\pm=2\omega_a\pm\omega_p$ and $g_2$ given by Eq.~\eqref{eq:g1g2}. Only the sideband that falls inside the lossy band of the environment contributes appreciably. Its two-photon coupling is then $|\epsilon_p|g_2$, half of what a static coupler energy equal to the peak amplitude $2|\epsilon_p|$ of the modulation would give, and its rate is thus four times smaller. If $\omega_p>2\omega_a$, then $\omega_-<0$: Eq.~\eqref{eq:kappa2-pump-explicit} correctly gives no lower-sideband loss at zero temperature, but this sideband then produces two-photon gain, at the rate $2|\epsilon_p|^2g_2^2\Re Q(|\omega_-|)$. Similarly, the dephasing process is shifted to the pump frequency rather than dc, so that its rate becomes
\begin{equation}
    \kappa_\varphi^{(p)}=\frac{16\pi|\epsilon_p|^2 g_2^2}{\omega_p}\frac{\Re\Zt(\omega_p)}{\RQ}\coth\left(\frac{\hbar\omega_p}{2k_B T}\right).
    \label{eq:kappaphi}
\end{equation}
The longitudinal channel is thereby moved away from the thermally enhanced part of the spectrum and into the microwave domain, where $\omega_p\gg k_BT/\hbar$ can be chosen and where the environment can be designed to be reflective. Without a pump, by contrast, the longitudinal channel necessarily samples the environment at zero frequency, where its noise is set by the dc inductive path that the flux bias requires, Eq.~\eqref{eq:kappaphi-RL}. Moving the longitudinal channel to $\omega_p$ also turns it into a possible readout resource. Since the bath field at the pump frequency is displaced by an amount proportional to $\hat a^\dagger \hat a$, homodyne detection of this field realizes a quantum non-demolition measurement of the memory photon number without a dedicated readout mode, in close analogy with the buffer-based readout demonstrated in Refs.~\cite{touzardGatedConditionalDisplacement2019,regladeQuantumControlCat2024}.

The Lamb shifts follow in the same way from Eq.~\eqref{eq:ImQ}. Each sideband of the two-photon channel contributes its own reactive response, and the longitudinal channel is now probed at $\pm\omega_p$ rather than at dc,
\begin{align}
    \delta_2^{(p)}&=2\pi|\epsilon_p|^2g_2^2\sum_{s=\pm}\frac{\Im\Zt(\omega_s)}{\RQ\,\omega_s},
    \label{eq:delta2-pump}\\
    \delta_0^{(p)}&=\frac{8\pi|\epsilon_p|^2g_2^2}{\omega_p}\frac{\Im\Zt(\omega_p)}{\RQ}.
    \label{eq:delta0-pump}
\end{align}
The longitudinal shift is then no longer fixed by the dc inductance through the sum rule~\eqref{eq:sum-rule}, but set by the reactance at the pump frequency, whose sign depends on where $\omega_p$ falls relative to the poles of the environment. The pump also turns the bath-only term $-E_J\phib$ of Sec.~\ref{sec:weak} into a drive of the environment at $\omega_p$, which can no longer be absorbed into the static flux bias. Through the longitudinal coupling, the resulting classical bath field adds to the frequency shift of the memory a term $\delta_1^{(p)}=-(2/\phizpf^2)\,\delta_0^{(p)}$, the pumped counterpart of $\delta_1$: the field driven at $\omega_p$ by $E_J\epsilon_p$ beats with the pump-modulated longitudinal coupling, which amounts to replacing one factor $\hbar g_2$ in $\delta_0^{(p)}$ by $E_J=2\hbar g_2/\phizpf^2$. This ac-Stark term dominates the frequency shift of the memory, the other contributions being smaller by a factor of order $\phizpf^2$, and it is absorbed into $\omega_a$: in the matching conditions of Sec.~\ref{sec:buffer-limit}, $\omega_a$ denotes the pump-dressed memory frequency.

Turning finally to one-photon loss, it has a different origin in the pumped configuration from the static case considered above. Because the static coupler energy vanishes at $\phi_{\rm pump}=\pi/2$, neither the displacement $\Delta\varphi$ of Eq.~\eqref{eq:displacement} nor the associated linear coupling $g_1$ of Eq.~\eqref{eq:g1g2} is present to first order in the pump. A residual linear coupling to the bath, $\tilde g_1$, is nevertheless restored by imperfections. Its static part, due for instance to a static offset of the flux in the SQUID, samples the environment at $\omega_a$ as in Sec.~\ref{sec:weak}. The pump also modulates this coupling, in two ways. A residual offset $\Delta\varphi$ of the loop gives a part modulated at $\omega_p$, which samples the environment at the sidebands $\omega_a\pm\omega_p$. The pump-driven bath field above gives a part of second order in the pump amplitude $\epsilon_p$, modulated at $2\omega_p$, which samples it at $\omega_a\pm2\omega_p$. Each sampled frequency $\omega_\ast$ contributes a rate of the form $2(\tilde g_1)^2\Re Q(\omega_\ast)$, with the corresponding part of the coupling. The design requirement is therefore unchanged: $\Re\Zt$ should be small near the memory frequency and its pump sidebands. It is the static part of this residual coupling that enters the pumped column of Table~\ref{tab:rates-shifts}.

\subsection{Connection with buffer-based designs}\label{sec:buffer-limit}
\begin{figure}[t]
    \centering
    \includegraphics[width=\columnwidth]{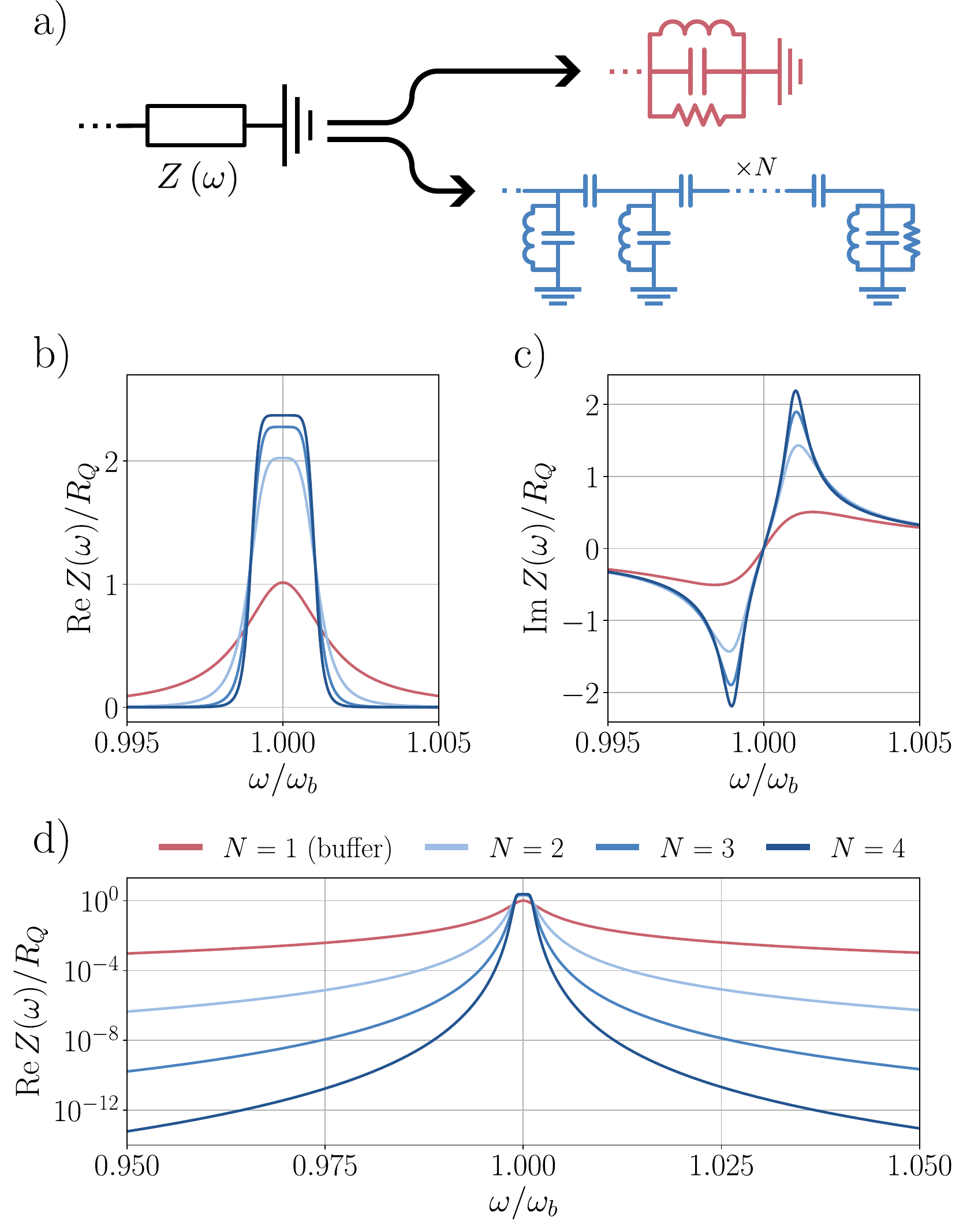}
    \caption{Single buffer versus Butterworth filter, at equal correlation time and equal phase fluctuations. a) The impedance seen from the coupler port is taken either as a single damped mode resonating at $\omega_b$ (red), the buffer, or as a band-pass filter of $N$ coupled resonators tuned to $\omega_b$ and loaded by a resistor on the last one only (blue), with the maximally flat response of Eq.~\eqref{eq:butterworth}. Both carry the same total phase fluctuations $\langle\phib^2\rangle_B$ and have the same correlation time at $\omega_b$, which fixes the bandwidth $W$ of the filter for each $N$, Eq.~\eqref{eq:band-width}. b) Real part of the impedance, which sets the dissipation rates through Eq.~\eqref{eq:ReQ}. The filter raises the in-band response by $N^2\sin^2(\pi/2N)$, Eq.~\eqref{eq:butterworth-gain}. c) Imaginary part, which fixes the Lamb shifts. d) Real part on a logarithmic scale over a wider range. The out-of-band response of the filter falls as $(\omega-\omega_b)^{-2N}$, Eq.~\eqref{eq:butterworth-rejection}. Parameters: $\varphi_b=0.1$ and $\kappa_b=\pi\times10^{-3}\,\omega_b$ for the buffer, and $N=2$, $3$, $4$ for the filter, so that $W\simeq0.71\,\kappa_b$, $0.67\,\kappa_b$ and $0.65\,\kappa_b$, respectively.}
    \label{fig:buffer_comparison}
\end{figure}
\begin{table*}[t]
\renewcommand{\arraystretch}{1.2}
\caption{\label{tab:rates-shifts}%
Dissipation rates and Lamb shifts of the memory, for a general environment and for a single buffer mode of frequency $\omega_b$, linewidth $\kappa_b\ll\omega_a,\omega_p$ and zero-point phase $\varphi_b$, matched to the two-photon transition without or with pump. The matching holds up to a shift of order $\kappa_b^2/\omega_b$ that places the transition at the zero of $\Im\Zt$ (Sec.~\ref{sec:buffer-limit}). The Process column depicts each channel for the unpumped coupler, with time running from left to right: a memory photon (blue) enters a coupler vertex (gold) when it is annihilated and leaves it when it is created, and bath excitations (red) are labeled by the frequency at which they sample $\Zt$, with an arrow along the energy flow. Lines at $\omega\to0$ exchange no energy and are undirected. The couplings are those of Eq.~\eqref{eq:g1g2}, except in the pumped one-photon entry, which keeps the static part of the residual coupling $\tilde g_1$ of Sec.~\ref{sec:pump} and therefore samples the buffer at $\omega_a$, a distance $\omega_a+\omega_p$ below its resonance $\omega_b=2\omega_a+\omega_p$, and $\Lt$ is the dc inductance of the coupler port, Eq.~\eqref{eq:sum-rule}. The usual two-photon coupling to the buffer is $g_2\varphi_b$. The bath is at low temperature at every sampled frequency, so that thermal factors appear only in the unpumped dephasing, which samples the zero-frequency noise. With pump, the general expressions are Eqs.~\eqref{eq:kappa2-pump-explicit}--\eqref{eq:delta0-pump}, in which the longitudinal channel is probed at $\omega_p$ rather than at dc, and the residual one-photon loss is discussed in Sec.~\ref{sec:pump}. The frequency shift $\delta_1$, Eq.~\eqref{eq:delta1}, only renormalizes $\omega_a$ and is not listed.}
\begin{ruledtabular}
\small
\begin{tabular}{lclll}
Quantity & Process & General $\Zt(\omega)$ & Buffer & Buffer, pumped \\
 & & (no pump) & (no pump, $\omega_b=2\omega_a$) & $(\omega_b=2\omega_a+\omega_p)$ \\
\hline
One-photon loss $\kappa_1$ & \diagOnePhoton &
$\displaystyle \frac{4\pi g_1^2}{\omega_a}\frac{\Re\Zt(\omega_a)}{\RQ}$ &
$\displaystyle \frac{8 g_1^2\varphi_{b}^2\,\kappa_b}{9 \omega_a^2}$ &
$\displaystyle  (\tilde g_1)^2\varphi_{b}^2\,\kappa_b \left[\frac{1}{(\omega_a + \omega_p)^2}
  -\frac{1}{(3\omega_a + \omega_p)^2}\right]$ \\[4pt]
Two-photon loss $\kappa_2$ & \diagTwoPhoton &
$\displaystyle \frac{2\pi g_2^2}{\omega_a}\frac{\Re\Zt(2\omega_a)}{\RQ}$ &
$\displaystyle \frac{4g_2^2\varphi_{b}^2}{\kappa_b}$ &
$\displaystyle \frac{4|\epsilon_p|^2 g_2^2\varphi_{b}^2}{\kappa_b}$ \\[4pt]
Dephasing $\kappa_\varphi$ & \diagDephasing &
$\displaystyle \frac{16\pi g_2^2 k_BT}{\hbar\RQ} \lim_{\omega\to0}\frac{\Re\Zt(\omega)}{\omega^2}$ &
$\displaystyle 2 \varphi_b^2 \frac{g_2^2}{\omega_a^2} \frac{k_BT}{\hbar \omega_a} \kappa_b$ &
$\displaystyle |\epsilon_p|^2 g_2^2\varphi_{b}^2\,\kappa_b\left[\frac{1}{\omega_a^2}
  -\frac{1}{(\omega_a + \omega_p)^2}\right]$ \\[4pt]
\hline
Kerr shift $\delta_2$ & \diagKerr &
$\displaystyle \frac{\pi g_2^2}{\omega_a}\frac{\Im\Zt(2\omega_a)}{\RQ}$ &
$0$ & $\displaystyle -\frac{|\epsilon_p|^2 g_2^2\varphi_{b}^2}{2} \left(\frac{1}{2\omega_a} + \frac{1}{\omega_p}\right)$ \\[4pt]
Longitudinal shift $\delta_0$ & \diagLongitudinal &
$\displaystyle -\frac{4\pi g_2^2\,\Lt}{\RQ}$ &
$\displaystyle -\frac{2g_2^2\varphi_{b}^2}{\omega_a}$ &
$\displaystyle -4|\epsilon_p|^2 g_2^2\varphi_{b}^2 \left(\frac{1}{2\omega_a} + \frac{1}{2\omega_a + 2\omega_p}\right)$  \\
\end{tabular}
\end{ruledtabular}
\end{table*}
The impedance formulation contains the usual buffer-based design as a special case. We first show how the standard buffer result is recovered when the impedance is dominated by a single underdamped oscillator, and then how distributing the same dissipation over several coupled poles improves on it.

Let $b$ be a lossy buffer mode of frequency $\omega_b$, damping rate $\kappa_b$, and zero-point phase fluctuation $\varphi_{b}$, whose classical equation of motion in the absence of a drive is
\begin{equation}
    \dot { b}=-\ii\omega_b  b-\frac{\kappa_b}{2} b.
\end{equation}
Driving this mode with a fictitious current source $I(t)$ at the coupler port, which couples to its phase, and computing the linear response of that phase, we obtain the single-pole impedance
\begin{equation}
    \Zt(\omega) = -\ii\omega \varphi_{b}^2 \frac{\RQ}{2\pi} \left(\frac{1}{\omega_b +\omega+\ii\kappa_b/2 } + \frac{1}{ \omega_b  - \omega - \ii\kappa_b/2 }\right).
    \label{eq:single-mode-Z}
\end{equation}
In the high-quality-factor limit, $\kappa_b\ll\omega_b$, this gives on resonance
\begin{equation}
    \Re\Zt(\omega_b)\simeq \RQ \varphi_{b}^2\frac{\omega_b}{\pi\kappa_b},
    \label{eq:single-mode-impedance}
\end{equation}
while far off resonance it falls off as the inverse square of the detuning. In the pumped configuration of Sec.~\ref{sec:pump}, which is the one used in most buffer-based experiments, one sideband is placed on resonance, $2\omega_a+s\omega_p=\omega_b$ with $s=\pm1$. In the regime $\omega_p<2\omega_a$ considered here, the other sideband, detuned from the buffer by $2\omega_p$, contributes only at relative order $(\kappa_b/\omega_p)^2$. Table~\ref{tab:rates-shifts} and Eq.~\eqref{eq:kerr-free} are written for $s=+1$. Inserting Eq.~\eqref{eq:single-mode-impedance} into Eq.~\eqref{eq:kappa2-pump-explicit} at low temperature, $n_{\rm th}(\omega_b)\simeq0$, we obtain
\begin{equation}
    \kappa_2^{(p)}\simeq \frac{4|\epsilon_p|^2g_2^2\varphi_{b}^2}{\kappa_b},
    \label{eq:usual-buffer-rate}
\end{equation}
which, upon defining $g_2^{\rm buf} = |\epsilon_p|g_2\varphi_{b}$, is the standard formula $\kappa_2 = 4(g_2^{\rm buf})^2/\kappa_b$ obtained by adiabatic elimination of a buffer mode~\cite{lescanneExponentialSuppressionBitflips2020,regladeQuantumControlCat2024}. What remains of the usual adiabaticity condition is the Markov requirement of Appendix~\ref{app:markov}, namely that the impedance vary slowly on the scale of the rates it generates. For a single buffer mode and when stabilizing a cat of amplitude $\alpha$, this reduces to $\kappa_2|\alpha|^2\ll\kappa_b$, up to a numerical factor. Indeed, near the cat manifold, $\hat a^2-\alpha^2\simeq2\alpha\,\delta\hat a$, so that the rate of the memory dynamics is enhanced by $|\alpha|^2$ (Appendix~\ref{app:markov}). This is the standard buffer condition $|g_2^{\rm buf}\alpha|\ll\kappa_b$~\cite{chamberlandBuildingFaulttolerantQuantum2022}, which is thus precisely the Markov condition expressed in impedance language. Table~\ref{tab:rates-shifts} collects the general impedance expressions for all rates and Lamb shifts together with their single buffer-mode limits, with and without a pump.

The Lamb shifts induced by the coupling to the buffer, that is, the coefficients of $\hat H_{\rm LS}$ in Eq.~\eqref{eq:H-LS}, follow in the same way from $\Im\Zt$. Near resonance, the reactive part of Eq.~\eqref{eq:single-mode-Z} changes sign over a frequency scale set by $\kappa_b$ [Fig.~\ref{fig:buffer_comparison}(c)], so that a small detuning $\Delta\ll\kappa_b$ of the resonant transition from the zero of $\Im\Zt$, counted positive above it, induces a Kerr shift $\delta_2\simeq\kappa_2\Delta/\kappa_b$, the familiar Kerr of a detuned buffer. Because of the counter-rotating term of Eq.~\eqref{eq:single-mode-Z}, this zero lies at $\omega_b+\kappa_b^2/8\omega_b$ rather than exactly at $\omega_b$, as the expansion of Eq.~\eqref{eq:single-mode-Z} near $\omega_b$ shows. The matching conditions of Table~\ref{tab:rates-shifts} are understood in this sense: without pump they make $\delta_2$ vanish, while leaving $\kappa_2$ unchanged up to relative corrections of order $(\kappa_b/\omega_b)^2$. With a pump, the lower sideband at $2\omega_a-\omega_p$ lies below the resonance, on the inductive side, and leaves the negative Kerr quoted in the table. It is compensated, together with the longitudinal contribution $\delta_0^{(p)}$ discussed below, by detuning the resonant sideband slightly further above the resonance, the total Kerr shift $\delta_2^{(p)}+\delta_0^{(p)}$ vanishing for
\begin{equation}
    2\omega_a+\omega_p-\omega_b=\frac{\kappa_b^2}{8}\left(\frac{1}{2\omega_a+\omega_p}+\frac{1}{\omega_p}+\frac{9}{2\omega_a}+\frac{4}{\omega_a+\omega_p}\right).
    \label{eq:kerr-free}
\end{equation}
More generally, any additional contribution $\delta_{\rm off}$ to the Kerr, whatever its origin, is canceled by a detuning $\Delta=-\kappa_b\delta_{\rm off}/\kappa_2$, which remains small compared with $\kappa_b$ as long as $|\delta_{\rm off}|\ll\kappa_2$. For the off-resonant contributions considered here, of order $\kappa_2\kappa_b/\omega$, this detuning is of order $\kappa_b^2/\omega$ and changes $\kappa_2$ only at relative order $(\kappa_b/\omega)^2$. This includes the longitudinal shift $\delta_0$, which also contributes to the Kerr nonlinearity since $\hat a^\dagger\hat a\hat a^\dagger\hat a=\hat a^{\dagger2}\hat a^2+\hat a^\dagger\hat a$. For a single buffer, a Kerr small compared with $\kappa_2$ is therefore a tunable parameter, at no measurable cost in the two-photon rate.

Let us now compare the buffer with a more general multi-pole environment, designed to improve on it at fixed correlation time. The correlation time is held fixed because it sets, through the Markov condition, the largest confinement rate $\kappa_2|\alpha|^2$ that the environment can sustain, so that the comparison is made at equal achievable rate. As an example, we replace the buffer above by a band-pass filter of $N$ coupled resonators tuned to $\omega_b$, loaded by a resistor on the last one only, whose couplings are chosen so that its response is maximally flat [Butterworth, Fig.~\ref{fig:buffer_comparison}(a)], a standard design that network synthesis provides from the tabulated singly terminated prototypes~\cite{zverevHandbookFilterSynthesis1967, naamanSynthesisParametricallyCoupled2022}. Seen from the coupler port, the resistive response of such a filter is set by its squared transfer impedance to the load,
\begin{equation}
    \Re\Zt(\omega)=\frac{\Re\Zt(\omega_b)}{1+x^{2N}},
    \label{eq:butterworth}
\end{equation}
where $x=(\omega_b/W)(\omega/\omega_b-\omega_b/\omega)$, that is, $x\simeq2(\omega-\omega_b)/W$ for $|\omega-\omega_b|\ll\omega_b$, and $W$ is the bandwidth at half maximum. For $N=1$, Eq.~\eqref{eq:butterworth} is the single pole of Eq.~\eqref{eq:single-mode-Z}, with $W=\kappa_b$. Since $\Re\Zt$ is flat at $\omega_b$, the logarithmic derivative of $Q$ that defines the correlation time, $\tau_{\rm corr}(\omega)=|\partial_\omega\ln Q(\omega)|$ [Eq.~\eqref{eq:tau-mem}], is carried there by the reactive part, which follows from $\Re\Zt$ by the Kramers--Kronig relation. It is the slope of the phase of $\Zt$ at the band center, a group delay, and gives
\begin{equation}
    \tau_{\rm corr}(\omega_b)=\frac{2}{NW\sin(\pi/2N)}\,,
    \label{eq:butterworth-tau}
\end{equation}
which reduces to the value $2/\kappa_b$ of a single pole for $N=1$ and tends to the value $4/\pi W$ of a flat band as $N$ grows~\footnote{Near $\omega_b$, $\Re Q$ is even about $\omega_b$, so that $|Q'(\omega_b)/Q(\omega_b)|$ is the slope of the Kramers--Kronig transform of $\Re Q$ at the band center, normalized to $\Re Q(\omega_b)$, that is, $(2/\pi W)\int_{-\infty}^{\infty}\dd x\,x^{2N-2}/(1+x^{2N})=2/[NW\sin(\pi/2N)]$ for the line shape of Eq.~\eqref{eq:butterworth}.}. At equal correlation time, the filter is therefore narrower than the buffer,
\begin{equation}
    W=\frac{\kappa_b}{N\sin(\pi/2N)},
    \label{eq:band-width}
\end{equation}
that is $0.71\,\kappa_b$, $0.67\,\kappa_b$, and $0.65\,\kappa_b$ for $N=2$, $3$, and $4$, and $2\kappa_b/\pi\simeq0.64\,\kappa_b$ at large $N$. For a narrow band, $W\ll\omega_b$, requiring in addition the same total phase fluctuations $\langle\phib^2\rangle_B$ fixes the integral of $\Re\Zt$, and with it the dc inductance $\Lt$ of the port through the sum rule~\eqref{eq:sum-rule}. The in-band response $\Re\Zt(\omega_b)$, and hence $\kappa_2$, then rises by
\begin{equation}
    \frac{\Re\Zt(\omega_b)}{\Re\Zt^{\rm buf}(\omega_b)}=N^2\sin^2\frac{\pi}{2N},
    \label{eq:butterworth-gain}
\end{equation}
that is by $2$, $2.25$, and $2.34$ for $N=2$, $3$, and $4$, approaching $\pi^2/4\simeq2.47$ [Fig.~\ref{fig:buffer_comparison}(b)]. Two effects contribute: a Lorentzian spends much of its weight in its tails, and a flat band reaches the same correlation time with a narrower width.

Since the correlation time is held fixed, the Markov condition of Appendix~\ref{app:markov} remains $\kappa_2|\alpha|^2\ll\kappa_b$, up to a numerical factor, for transitions near the band center. The reactive response vanishes at the band center for every $N$ [Fig.~\ref{fig:buffer_comparison}(c)], so that the two-photon transition is Kerr-free there, as for the buffer. Since $\tau_{\rm corr}$ fixes the slope of $\Im Q$ relative to $\Re Q$ at $\omega_b$, a small detuning $\Delta$ induces the same Kerr shift, $\delta_2\simeq\kappa_2\Delta\,\tau_{\rm corr}/2$, as a single buffer of the same correlation time, while transitions near the band edges acquire larger Lamb shifts. Simulations that keep the buffer or the filter as explicit modes confirm the in-band rate, the Kerr shift, and the Markov condition, the effective description holding in both cases up to $\kappa_2|\alpha|^2\tau_{\rm corr}\approx0.1$ (Appendix~\ref{app:numerics}).

Far from the band, $|\omega-\omega_b|\gg W$, the response of the filter falls as the $2N$th power of the detuning,
\begin{equation}
    \Re\Zt(\omega)\simeq\Re\Zt(\omega_b)\left(\frac{W}{2|\omega-\omega_b|}\right)^{2N},
    \label{eq:butterworth-rejection}
\end{equation}
instead of the inverse square of the single buffer [Fig.~\ref{fig:buffer_comparison}(d)]. At a detuning of $10\,\kappa_b$, for instance, the spurious response of the filter is smaller than that of the buffer by factors of about $10^3$, $10^6$, and $10^9$ for $N=2$, $3$, and $4$, and the ratio $\kappa_1/\kappa_2$ of Eq.~\eqref{eq:figure-of-merit} improves by these factors times the in-band gain. At larger detunings, such as the memory frequency $\omega_a$ of an unpumped design, an octave below the band, the ideal rejection becomes so strong that, in any realistic setting, the actual response is set by parasitic paths that bypass the filter. The additional poles therefore matter most for spurious frequencies within a few tens of bandwidths of the two-photon window, such as the pump sidebands of Sec.~\ref{sec:pump} or the frequencies sampled by a CNOT gate (Sec.~\ref{sec:multi-participation}). Such a filter thus strongly suppresses spurious processes while slightly enhancing the two-photon loss rate compared with the usual buffer design.

The Purcell filters of buffer-based devices (Ref.~\cite{puttermanPreservingPhaseCoherence2025} for example) are, to some extent, non-optimal realizations of the multi-pole environments discussed above. Together with the buffer, they do form a multi-pole network but their passband is much wider than the buffer linewidth. They therefore only steepen the far tails of a response that remains Lorentzian near the two-photon window, and neither raise the in-band response nor sharpen the rejection close to the window. Their width, on the other hand, makes the buffer loss insensitive to frequency errors. A Butterworth filter, whose poles share the two-photon window itself, is a sharper and more precisely shaped version of the same filtering, at the price of tuning its resonators to within a fraction of $W$.

\subsection{High-impedance limit}\label{sec:largeZ}
In Sec.~\ref{sec:weak}, we assumed that the phase fluctuations of the environment were small, $\langle\phib^2\rangle_B\ll1$. We now turn to the opposite regime, in which the environment is high-impedance and its phase fluctuations are no longer small, $\langle\phib^2\rangle_B\gtrsim1$ (for a single buffer mode of characteristic impedance $Z_b$, $\langle\phib^2\rangle_B=\pi Z_b/\RQ$, so that $Z_b$ must be comparable to $\RQ$), while the memory remains low-impedance, $\phizpf\ll1$. The memory phase may still be expanded perturbatively, but the bath phase must be retained to all orders. For simplicity, we consider here a static coupler only, the flux-pumped case following as in Sec.~\ref{sec:pump}.

Expanding Eq.~\eqref{eq:hint-displaced} to second order in $\hat\varphi$ only, and using $\langle\sin\phib\rangle_B=0$ together with $\langle\cos\phib\rangle_B=\ee^{-\langle\phib^2\rangle_B/2}$, we obtain
\begin{multline}
    \hat H_{\rm int}\simeq E_J\left[\hat\varphi\left(\cos\phib-\ee^{-\langle\phib^2\rangle_B/2}\right)
    +\frac{\hat\varphi^2}{2}\sin\phib\right]\\
    +\Delta \varphi E_J \hat\varphi \sin\phib .
    \label{eq:largeZ-hint-general}
\end{multline}
Here we have dropped the terms that act on the bath alone, $E_J[\Delta\varphi(\cos\phib-\ee^{-\langle\phib^2\rangle_B/2})-\sin\phib]$. As in Sec.~\ref{sec:weak}, the mean force they exert displaces the equilibrium phase across the environment, which again contributes to $\Delta\varphi$. Unlike there, their remaining nonlinear part would also modify the bath fluctuations, and neglecting it is part of the Gaussian treatment of the bath used throughout, whose limits are discussed in Sec.~\ref{sec:disc-bath}. In the weak-fluctuation limit of Sec.~\ref{sec:weak}, the first term was negligible: $\cos\phib-\ee^{-\langle\phib^2\rangle_B/2}\simeq-(\phib^2-\langle\phib^2\rangle_B)/2$ is second order in $\phib$ and was dropped from Eq.~\eqref{eq:pert-hint}. In the high-impedance regime, by contrast, $\cos\phib$ retains a fluctuating part of order unity, so that the bath fluctuations drive the memory linearly, through the term proportional to $\hat\varphi$ in Eq.~\eqref{eq:largeZ-hint-general}, even at $\Delta\varphi=0$. The one-photon coupling thus has two contributions: the one of Sec.~\ref{sec:weak}, proportional to $\Delta\varphi$, with $\sin\phib$ in place of $\phib$, and a qualitatively new one, through the second-order fluctuations of $\cos\phib$, which is present even at $\Delta\varphi=0$. The two do not interfere: $\sin\phib$ is odd and $\cos\phib$ even in $\phib$, so that their cross-correlator vanishes for a Gaussian bath, and the two contributions add as rates. A finite $\Delta\varphi$ therefore adds the term $2g_1^2\Re Q_{\rm sin}(\omega_a)$ to the one-photon loss rate, with $Q_{\rm sin}$ the correlator defined below, and cannot be tuned to cancel the new contribution. We set $\Delta\varphi=0$ throughout the rest of this subsection, in order to focus on the latter. For compactness we introduce the centered operator $\centcosb=\cos\phib-\ee^{-\langle\phib^2\rangle_B/2}$, and are thus left with
\begin{equation}
    \hat H_{\rm int}\simeq E_J\left(\hat\varphi\centcosb+\frac{\hat\varphi^2}{2}\sin\phib\right),
    \label{eq:largeZ-hint}
\end{equation}
in which the roles of the linear and quadratic channels are now played by the bounded operators $\centcosb$ and $\sin\phib$ rather than by $\phib$ itself. The rates are correspondingly set by nonlinear bath correlators,
\begin{equation}
    Q_{\rm cos}(\omega)=\int_0^\infty \dd\tau\,\ee^{\ii\omega\tau}
    \langle\centcosb(\tau)\centcosb(0)\rangle_B,
    \label{eq:Qcos}
\end{equation}
\begin{equation}
    Q_{\rm sin}(\omega)=\int_0^\infty \dd\tau\,\ee^{\ii\omega\tau}
    \langle\sin\phib(\tau)\sin\phib(0)\rangle_B,
    \label{eq:Qsin}
\end{equation}
through
\begin{align}
    \kappa_1^{\rm np}&=2\left(g_1^{\rm np}\right)^2\, \Re Q_{\rm cos}(\omega_a),
    \label{eq:kappa1-np}\\
    \kappa_2^{\rm np}&=2g_2^2\, \Re Q_{\rm sin}(2\omega_a),
    \label{eq:nonpert-rates}
\end{align}
with $g_2=E_J\phizpf^2/2\hbar$ and $g_1^{\rm np}=E_J\phizpf/\hbar$. The two-photon channel is governed by the same $g_2$ as in the weak-fluctuation limit, whereas the one-photon coupling, denoted $g_1^{\rm np}$ to avoid confusion with previous sections, no longer involves $\Delta\varphi$. It is larger than $g_1$ by a factor $1/|\Delta\varphi|$, but multiplies a bath operator whose fluctuations are small unless $\langle\phib^2\rangle_B\gtrsim1$. The dephasing rate and the Lamb shifts follow in the same way, from $Q_{\rm sin}$ at zero frequency and from the imaginary parts of $Q_{\rm cos}$ and $Q_{\rm sin}$, and we do not discuss them further.

\begin{figure}[t]
    \centering
    \includegraphics[width=0.49\textwidth]{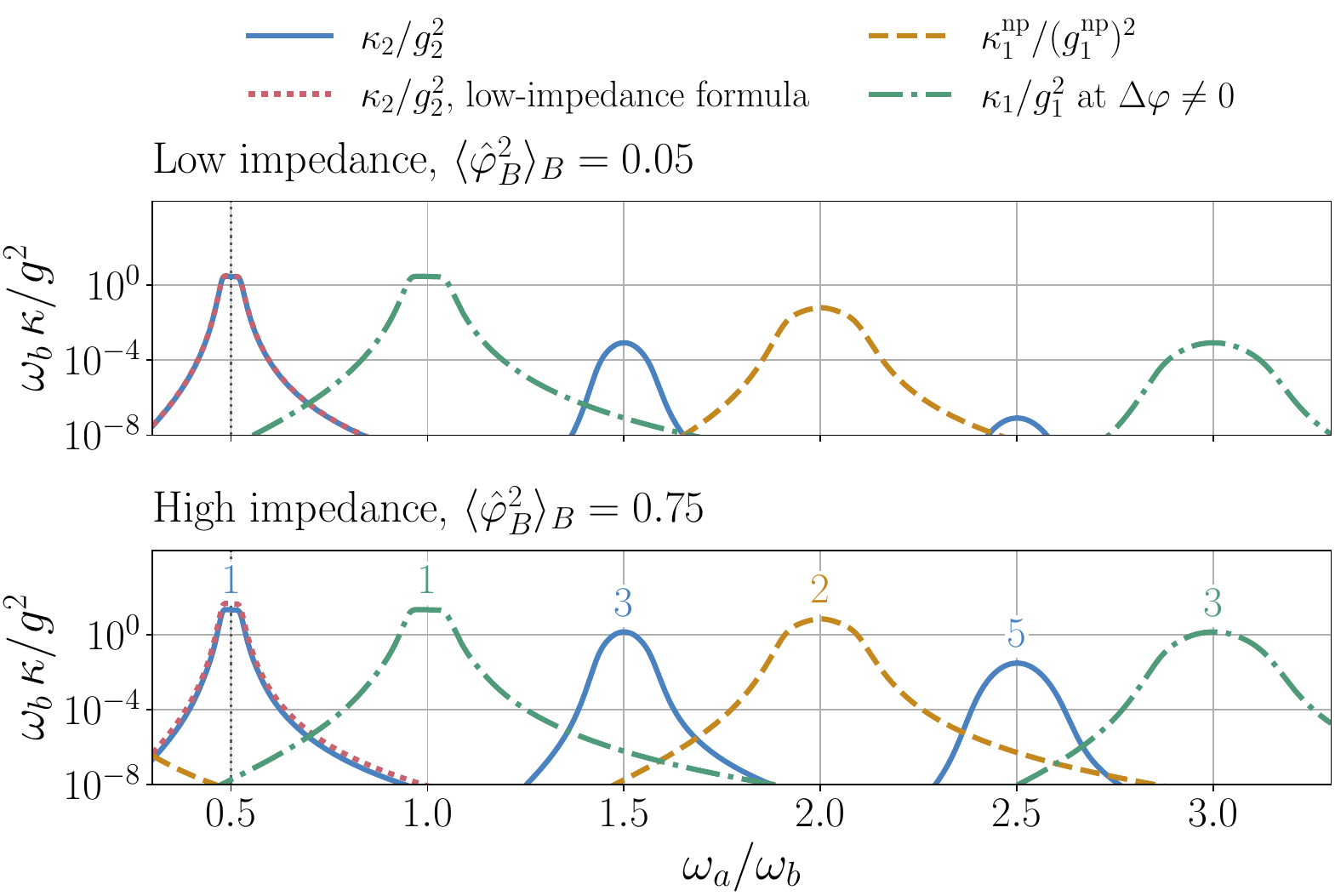}
    \caption{Loss rates of a memory at frequency $\omega_a$ coupled to a band-pass environment centered at $\omega_b$, the Butterworth filter of Eq.~\eqref{eq:butterworth} with $N=4$ poles and a bandwidth $W=0.1\,\omega_b$, at temperature $k_BT=0.2\,\hbar\omega_b$. Its phase fluctuations are given above each panel. The horizontal axis $\omega_a/\omega_b$ can be read in two ways. With the filter held fixed, each curve gives the rate that a memory placed at $\omega_a$ would experience, and the dotted line marks the operating point $\omega_a=\omega_b/2$. With the memory held fixed, it gives the rate induced by a band of the environment located at $\omega_b$, for instance a spurious mode: a band at $\omega_a$ causes one-photon loss as soon as $\Delta\varphi\neq0$, and a band at $\omega_a/2$ does so even at $\Delta\varphi=0$. Each rate is divided by the square of its own coupling constant and plotted as $\omega_b\kappa/g^2$, so that the curves show the spectral factors only, and their relative heights do not compare the rates themselves. The two-photon rate $\kappa_2$ is computed non-perturbatively from $\Re Q_{\rm sin}(2\omega_a)$, Eq.~\eqref{eq:nonpert-rates}, and from the low-impedance formula, Eq.~\eqref{eq:ReQ}. The one-photon rate $\kappa_1^{\rm np}$, present at $\Delta\varphi=0$, follows from $\Re Q_{\rm cos}(\omega_a)$, Eq.~\eqref{eq:kappa1-np}, and a finite $\Delta\varphi$ adds the term $2g_1^2\Re Q_{\rm sin}(\omega_a)$, plotted as $\kappa_1/g_1^2$. In the high-impedance panel, the labels give the number $n$ of bath photons emitted in each band, centered at $2\omega_a=n\omega_b$ for the two-photon rate and at $\omega_a=n\omega_b$ for the one-photon rates.}
    \label{fig:comparison_correlators}
\end{figure}
Because the bath is still assumed to be Gaussian, these correlators can be evaluated exactly by Wick's theorem~\cite{weissQuantumDissipativeSystems2012, ingoldChargeTunnelingRates1992c}. In terms of the bath correlator $C(\tau)=\langle\phib(\tau)\phib(0)\rangle_B$ of Eq.~\eqref{eq:bath-correlator-finiteT}, which satisfies $C(0)=\langle\phib^2\rangle_B$ and $C(-\tau)=C(\tau)^*$, Gaussianity gives
\begin{equation}
    \left\langle \ee^{\pm\ii\phib(\tau)}\ee^{\mp\ii\phib(0)}\right\rangle_B=\ee^{-\langle\phib^2\rangle_B+C(\tau)},
    \label{eq:exp-correlator-opposite}
\end{equation}
whereas the equal-sign correlators read
\begin{equation}
    \left\langle \ee^{\pm\ii\phib(\tau)}\ee^{\pm\ii\phib(0)}\right\rangle_B=\ee^{-\langle\phib^2\rangle_B-C(\tau)}.
    \label{eq:exp-correlator-equal}
\end{equation}
Here $\langle\phib^2\rangle_B$ is finite because $\Zt$ is inductive at dc, Eq.~\eqref{eq:zt-def}, and $C(\tau)$ decays to zero at long times. Hence, we have
\begin{align}
    \langle\sin\phib(\tau)\sin\phib(0)\rangle_B&=\ee^{-\langle\phib^2\rangle_B}\sinh C(\tau),
    \label{eq:sin-corr}\\
    \langle\centcosb(\tau)\centcosb(0)\rangle_B&=\ee^{-\langle\phib^2\rangle_B}\left[\cosh C(\tau)-1\right].
    \label{eq:cos-corr}
\end{align}
Both correlators carry the Debye--Waller factor $\ee^{-\langle\phib^2\rangle_B}$, which suppresses the rates~\eqref{eq:nonpert-rates} once $\langle\phib^2\rangle_B\gtrsim1$. At zero temperature, the term of order $n$ in the Taylor expansion of $\sinh C$ and $\cosh C$, proportional to $C(\tau)^n$, describes the emission of $n$ bath photons, and the parity of $\sin\phib$ and $\cos\phib$ selects their number: $Q_{\rm sin}$ retains odd $n$ and $Q_{\rm cos}$ even $n\geq2$, the constant subtracted in Eq.~\eqref{eq:cos-corr} removing the elastic contribution $n=0$. Two-photon loss thus proceeds through the emission of one, three, five, \dots\ bath photons of total energy $2\hbar\omega_a$, and, at $\Delta\varphi=0$, one-photon loss through the emission of an even number $n\geq2$ of bath photons of total energy $\hbar\omega_a$. Every photon emitted in the latter process has a frequency below $\omega_a$, so that the high-impedance counterpart of the design rule of Eq.~\eqref{eq:figure-of-merit} is that the environment should carry little dissipative weight below the memory frequency. A band-pass environment operated at $\omega_a=\omega_b/2$ satisfies this rule, since its band lies entirely above the memory frequency (Fig.~\ref{fig:comparison_correlators}). The correlators $Q_{\rm cos/sin}(\omega)$ can be evaluated numerically by fast Fourier transform, and Fig.~\ref{fig:comparison_correlators} illustrates the crossover for the Butterworth filter of Sec.~\ref{sec:buffer-limit}, held fixed while the memory frequency is scanned. At low impedance, $\sinh C\simeq C$ and the Debye--Waller factor tends to unity, so that $Q_{\rm sin}$ reduces to the weak-fluctuation result of Eqs.~\eqref{eq:ReQ} and~\eqref{eq:ImQ}, while $Q_{\rm cos}$, of order $C^2$, vanishes to this order. At high impedance, the three- and five-photon terms of the expansion become visible as bands of two-photon loss at $\omega_a=3\omega_b/2$ and $5\omega_b/2$, and the term of $Q_{\rm cos}$ with two bath photons as a band of one-photon loss at $\omega_a=2\omega_b$.

We close this section on a parallel with the theory of dissipative tunneling, in which the bath phase is described by the correlation function
\begin{equation}
    J(\tau)=\left\langle\left[\phib(\tau)-\phib(0)\right]\phib(0)\right\rangle_B=C(\tau)-\langle\phib^2\rangle_B,
    \label{eq:Jtau}
\end{equation}
so that the opposite-sign correlator of Eq.~\eqref{eq:exp-correlator-opposite} is simply $\ee^{J(\tau)}$. The Fourier transform of $\ee^{J(\tau)}$ is the probability density $P(E)$ of dynamical Coulomb blockade~\cite{ingoldChargeTunnelingRates1992c, devoretEffectElectromagneticEnvironment1990, altimirasDynamicalCoulombBlockade2014}, the probability density for a tunneling Cooper pair to emit an energy $E$ into its environment. Unlike the resistive environments usually considered in that context, for which $J(\tau)$ diverges logarithmically at long times, the inductive shunt keeps $J(\infty)=-\langle\phib^2\rangle_B$ finite here, so that $P(E)$ contains an elastic peak of weight $\ee^{-\langle\phib^2\rangle_B}$ at $E=0$, precisely the contribution removed by centering $\cos\phib$. Since $\ee^{J}=\ee^{-\langle\phib^2\rangle_B}\ee^{C}$ is the sum of all $n$-photon contributions, Eqs.~\eqref{eq:sin-corr} and~\eqref{eq:cos-corr} show that $\kappa_2^{\rm np}$ is set by the odd-photon part of $P(2\hbar\omega_a)$, and $\kappa_1^{\rm np}$ by the even-photon part of $P(\hbar\omega_a)$. In this regime the buffer-free cat is therefore a close relative of the dc-biased junctions of Josephson photonics, in which each Cooper pair that tunnels inelastically emits photons into a microwave resonator~\cite{hofheinzBrightSideCoulomb2011a, westigEmissionNonclassicalRadiation2017}, several at a time when the resonator is high-impedance~\cite{menardEmissionPhotonMultiplets2022}: the same $P(E)$ that governs these emission processes here sets the balance between the one- and two-photon channels. At high impedance, the frequency selectivity that $\Re\Zt$ provides in the weak-fluctuation picture could thus be supplied instead by the shape of $P(E)$, which suggests selecting the two-photon channel by the impedance level rather than by filtering, in the spirit of the multi-photon and photon-number-selective dissipation engineered with dc-biased tunnel junctions~\cite{souquetFockstateStabilizationEmission2016a, aielloQuantumBathEngineering2022, paradinaEngineeringMultiphotonDissipation2026}, a direction we leave for future work.

\section{Multiple memories: CNOT gate and shared environment}\label{sec:multi}
A processor contains several memories, and its gates require them to interact. This section carries two messages. The first is that of Sec.~\ref{sec:single}, extended to gates: an entangling gate activates spurious processes of its own, each of which samples the environment at a definite frequency and is suppressed by filtering it. After setting the stage (Sec.~\ref{sec:multi-cnot}), we establish it on the CNOT gate obtained from a coupler shared by two memories (Sec.~\ref{sec:multi-participation}). The second is that a shared environment itself correlates the memories at idle, and that a pump can turn these correlations into the gate, without any shared coupler (Sec.~\ref{sec:multi-env}).

\subsection{Cat-qubit processor and CNOT gate}\label{sec:multi-cnot}
Consider $M$ memory modes $\hat a_i$ of frequencies $\omega_{a,i}$, each connected through its own coupler to a port of the environment, of phase $\hat\varphi_{B,i}$. The impedances seen from these ports form a matrix $\mathbf Z(\omega)$. In this subsection and the next, each memory has its own environment, so that this matrix is diagonal: its element $[\mathbf Z]_{ii}$ is the impedance seen from the coupler of memory $i$, and plays for this memory the role of $\Zt$ in Sec.~\ref{sec:single}. The expansion of Sec.~\ref{sec:weak} then applies port by port, with the couplings $g_2^{(i)}=E_J^{(i)}\varphi_{a,i}^2/2\hbar$ and $g_1^{(i)}=\Delta\varphi_iE_J^{(i)}\varphi_{a,i}/\hbar$, where $E_J^{(i)}$, $\varphi_{a,i}$ and $\Delta\varphi_i$ are the parameters of memory $i$ and of its coupler, and we write $\hat n_i=\hat a_i^\dagger\hat a_i$. The off-diagonal elements of $\mathbf Z$, which appear when the memories share an environment and which correlate them, are introduced in Sec.~\ref{sec:multi-env}. Until then, two memories interact only if one of them participates in the coupler of the other, as happens when a static linear coupling hybridizes them. Such a participation is introduced on purpose in Sec.~\ref{sec:multi-participation} to engineer a gate.

Entangling gates require interactions between the memories. We focus on the CNOT gate, the bias-preserving entangling gate on which repetition and LDPC-cat codes rely~\cite{guillaudRepetitionCatQubits2019, chamberlandBuildingFaulttolerantQuantum2022, ruizLDPCcatCodesLowoverhead2025}. For a control memory $\hat a_c$ and a target memory $\hat a_t$ stabilized at the same real amplitude $\alpha$, the stabilization of the target is rotated, over a duration $T_{\rm g}$, conditionally on the state of the control~\cite{guillaudRepetitionCatQubits2019},
\begin{equation}
    \hat L_{\rm CNOT}(t)=\hat a_t^2-\frac{\alpha}{2}\left(\hat a_c+\alpha\right)+\frac{\alpha}{2}\left(\hat a_c-\alpha\right)\ee^{2\ii\pi t/T_{\rm g}},
    \label{eq:cnot-jump}
\end{equation}
together with the feedforward Hamiltonian
\begin{equation}
    \hat H_{\rm CNOT}=\frac{\pi\hbar}{4\alpha T_{\rm g}}\left(\hat a_c+\hat a_c^\dagger-2\alpha\right)\left(\hat n_t-\alpha^2\right).
    \label{eq:cnot-hamiltonian}
\end{equation}
Both are written in the rotating frame of the memories, and the stabilization of the control is held fixed during the gate. With the control in $\lvert+\alpha\rangle$, $\hat L_{\rm CNOT}$ reduces to $\hat a_t^2-\alpha^2$ and $\hat H_{\rm CNOT}$ vanishes on the cat manifold, while with the control in $\lvert-\alpha\rangle$ the target is rotated by $\pi$ in phase space. Apart from local drives and detunings, the gate requires two non-local terms.

The first is the modified stabilizer of the target, $\hat L_{\rm CNOT}=\hat a_t^2+\beta(t)\hat a_c+\gamma(t)$, in which $\beta(t)=\alpha(\ee^{2\ii\pi t/T_{\rm g}}-1)/2$ and $\gamma(t)$ are c-numbers. The former is set by a parametric drive, as detailed below, while the latter results from a linear drive of the environment that mediates the dissipator, as in Sec.~\ref{sec:weak}. The amplitude and phase of both vary slowly on the time scale of the stabilization, the gate being adiabatic, with $T_{\rm g}$ long compared with the confinement time $1/\kappa_2|\alpha|^2$.

$\hat L_{\rm CNOT}$ combines a two-photon interaction of the target with its environment and a one-photon interaction of the control with the same environment, and the terms $\hat a_t^2$ and $\beta\hat a_c$, which rotate at $2\omega_{a,t}$ and $\omega_{a,c}$, must emit in the same frequency band. This could be achieved by setting $\omega_{a,c}=2\omega_{a,t}$. We instead leave the two-photon window of the target at $2\omega_{a,t}$, and modulate the interaction of the control with the environment at $2\omega_{a,t}-\omega_{a,c}$, with a pump tone whose complex amplitude follows $\beta(t)$ and which we call the jump pump. The second non-local term is the three-body Hamiltonian $(\pi\hbar/4\alpha T_{\rm g})(\hat a_c+\hat a_c^\dagger)\hat n_t$. For this term to be static in the rotating frame of the memories, the coupling between the control and the target must be modulated at $\omega_{a,c}$, which requires a second pump tone, which we call the gate pump. Both modulated couplings, between the control and the environment shared with the target for $\hat L_{\rm CNOT}$, and between the control and the target for $\hat H_{\rm CNOT}$, can be obtained either by having both memories participate in the same coupler (Sec.~\ref{sec:multi-participation}) or by having them share a common environment (Sec.~\ref{sec:multi-gate}). Tables~\ref{tab:multi-processes} and~\ref{tab:multi-processes-env} list the processes of each route with their amplitudes or rates.

The last column of these tables gives the effect of each process on the encoded qubits, which follows from the projection of its operator onto the code space. With $\hat P=\bigotimes_i\hat P_i$, where $\hat P_i$ projects onto $\operatorname{span}\{\lvert+\alpha_i\rangle,\lvert-\alpha_i\rangle\}$, and up to exponentially small corrections,
\begin{equation}
    \begin{gathered}
    \hat P\hat a_i\hat P
    \simeq
    \alpha_i \hat Z_i\hat P,
    \qquad
    \hat P\hat a_i^2\hat P
    =
    \alpha_i^2\hat P,
    \\
    \hat P\hat a_i^\dagger\hat a_i\hat P
    \simeq
    |\alpha_i|^2\hat P,
    \end{gathered}
    \label{eq:cat-projection}
\end{equation}
where $\hat Z_i$ is the logical Pauli operator that distinguishes $\lvert+\alpha_i\rangle$ from $\lvert-\alpha_i\rangle$. A jump operator $\hat a_i^2-\alpha_i^2$ thus annihilates the code space, and $\hat n_i$ reduces to a c-number: terms that are diagonal in the photon numbers, such as number dephasing, cause no phase flip at idle, only leakage out of the code space (Sec.~\ref{sec:multi-idle}). An operator linear in a single $\hat a_i$ produces a phase flip $\hat Z_i$, the error that the repetition code corrects. A product of operators of two memories, such as $\hat a_i\hat a_j$ or $\hat a_i^\dagger\hat a_j$, produces instead the correlated phase flip $\hat Z_i\hat Z_j$, a weight-two error. Such an error is more harmful to a repetition code than a single phase flip, since one event flips two qubits at once. Its rate, $\kappa|\alpha_i|^2|\alpha_j|^2$ for a dissipator $\kappa\D[\hat a_i\hat a_j]$, also grows as the square of the photon number, whereas the phase-flip rate $\kappa_1|\alpha_i|^2$ of a single memory is linear in it. We therefore single out the weight-two channels among the spurious processes identified below.

\subsection{CNOT gate through a shared coupler}\label{sec:multi-participation}
\begin{figure}[t]
\centering
\includegraphics[width=0.45\textwidth]{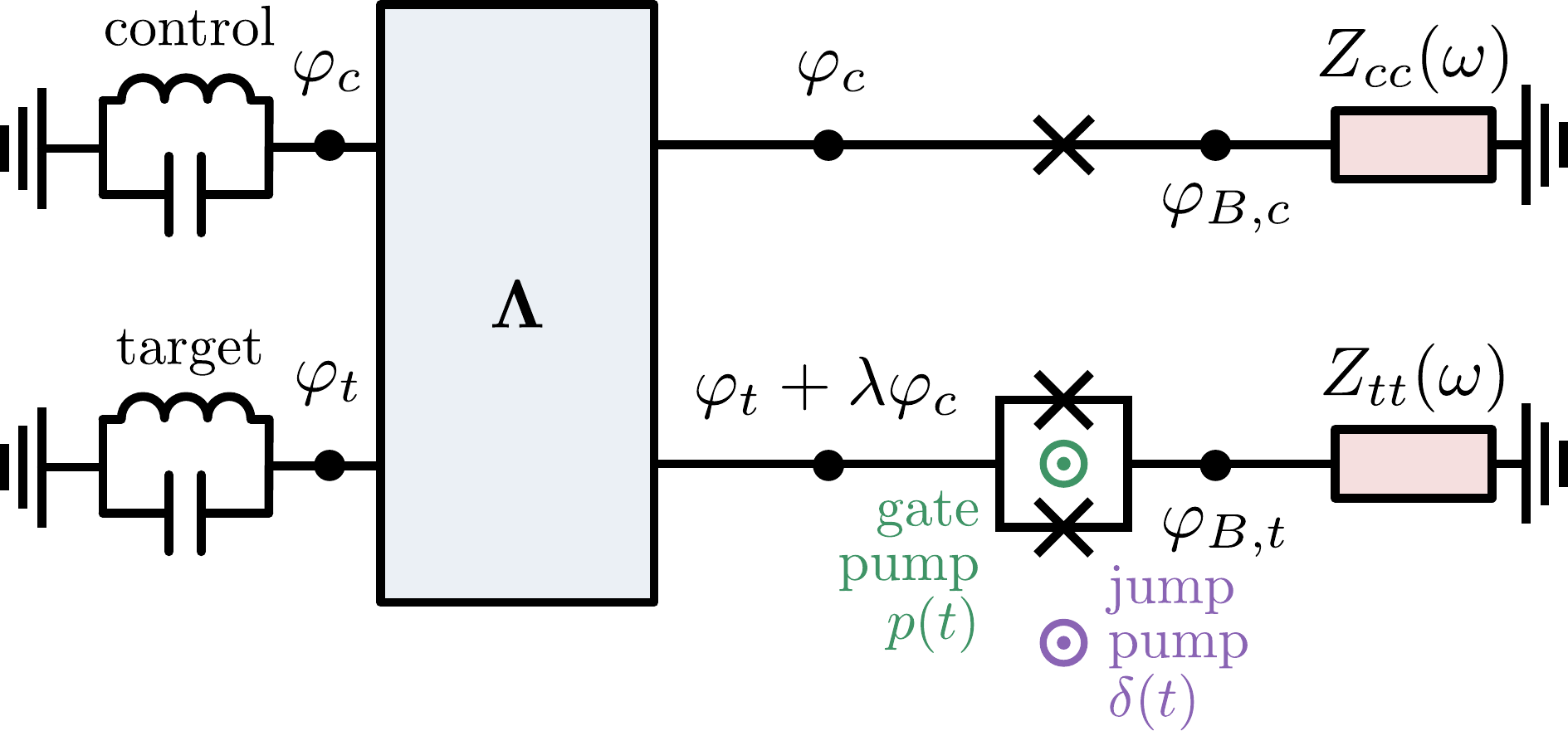}
\caption{Shared coupler of Sec.~\ref{sec:multi-participation}. The two memories reach their couplers through a participation block $\Lambda$, so that the phase across the coupler of the target is $\hat\varphi_t+\lambda\hat\varphi_c$. This coupler is a SQUID driven by two pump tones, Eq.~\eqref{eq:shared-coupler-H}. The gate pump $p(t)$ (green) threads the loop of the SQUID and modulates its Josephson energy. The jump pump $\delta(t)$ (purple) modulates the phase offset across the coupler, and is drawn as a flux through the loop that the coupler closes with the environment. The colors are those of Fig.~\ref{fig:frequency-plan}. Each coupler is connected to its own environment, of impedance $Z_{cc}(\omega)=[\mathbf Z(\omega)]_{cc}$ for the control and $Z_{tt}(\omega)=[\mathbf Z(\omega)]_{tt}$ for the target, so that the impedance matrix is diagonal. Such a participation arises, for instance, when a static linear coupling hybridizes the memories. In general $\Lambda$ is a full matrix, and the target also participates in the coupler of the control, which adds the mirror-image processes on the port of the control. We keep only the participation $\lambda$ of the control in the coupler of the target.}
\label{fig:shared-coupler}
\end{figure}
\begin{figure}[t]
\centering
\includegraphics[width=\columnwidth]{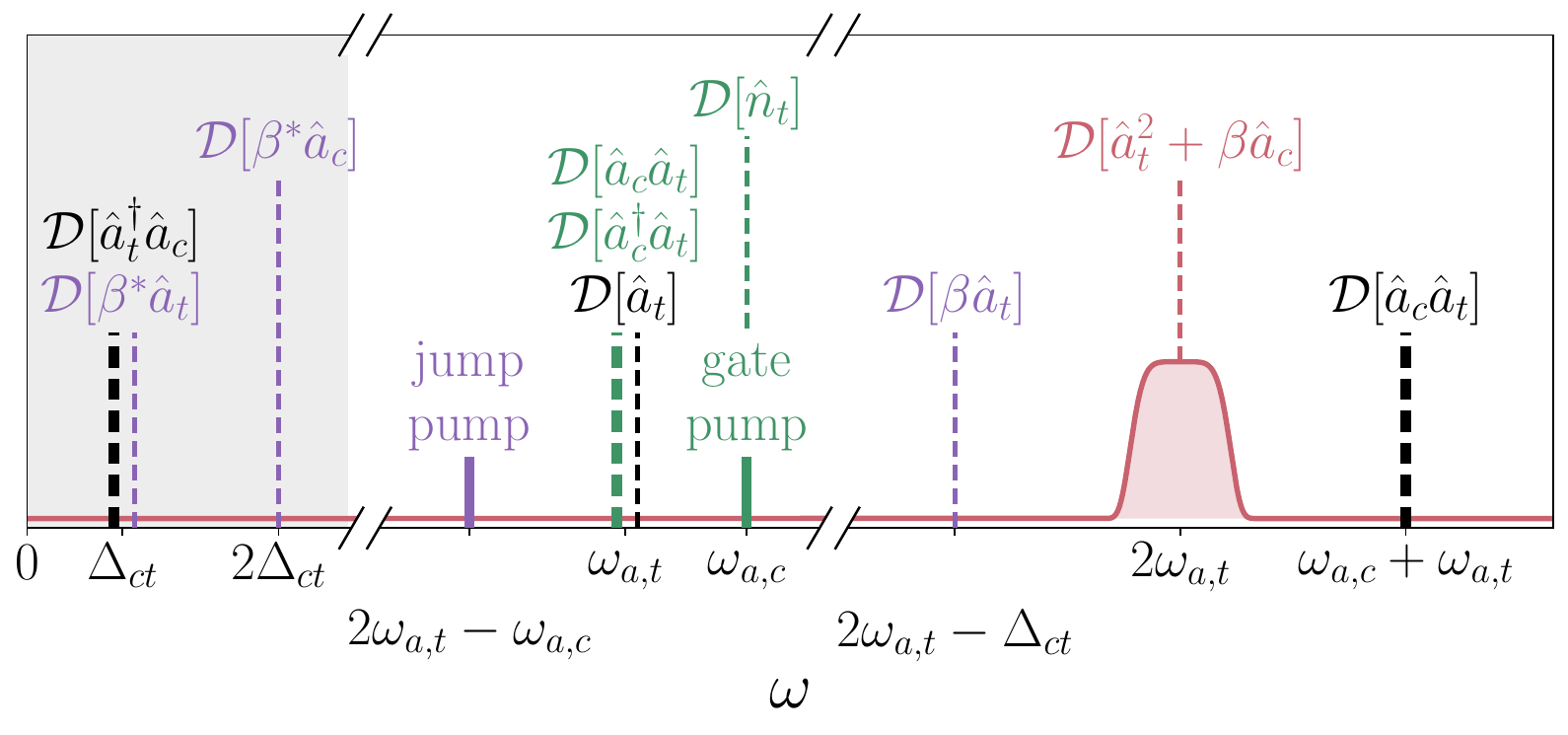}
\caption{Main frequencies at which a CNOT gate through a shared coupler samples the port of the target (schematic, broken axis, not to scale), with $\omega_{a,c}>\omega_{a,t}$ and $\Delta_{ct}=\omega_{a,c}-\omega_{a,t}$, the control being stabilized through its own port. The resistive response $\Re[\mathbf Z(\omega)]_{tt}$ (red) must be large only in the two-photon window $2\omega_{a,t}$, which carries the stabilization and the jump operator $\hat L_{\rm CNOT}$, and small at the frequencies marked by dashed lines, each labeled by its dissipator. The color of each line gives the source of the process in Eq.~\eqref{eq:shared-coupler-expansion}: the static coupler energy (black), the gate pump at $\omega_{a,c}$ (green) and the jump pump at $2\omega_{a,t}-\omega_{a,c}$ (purple), whose tones are drawn as solid lines. The sidebands of the gate pump at $2\omega_{a,c}\pm\omega_{a,t}$ (Table~\ref{tab:multi-processes}) are not shown. Thick dashed lines mark the weight-two channels, which produce correlated phase flips, and thin dashed lines the weight-one channels. The thin black line at $\omega_{a,t}$ is the residual one-photon loss of the target (Sec.~\ref{sec:weak}). Processes of the jump pump carry its amplitude $\beta$ or $\beta^*$, and their rates follow $|\beta(t)|^2$. The gray region is thermally populated, $\hbar\omega\lesssim k_BT$, and each process there also occurs in reverse.}
\label{fig:frequency-plan}
\end{figure}
\begin{table*}[tp]
\renewcommand{\arraystretch}{1.0}%
\tikzset{diag/.append style={scale=0.75}}%
\caption{\label{tab:multi-processes}%
Processes of a CNOT gate through a shared coupler (Sec.~\ref{sec:multi-participation}), for a control $c$ and a target $t$ detuned by $\Delta_{ct}=\omega_{a,c}-\omega_{a,t}$. The rows labeled Gate are the non-local interactions that must be activated on top of those stabilizing the idle cat qubits, with $\hat L_{\rm CNOT}$ written without its c-number part $\gamma(t)$, and the other rows are the spurious processes that accompany them. The diagram of $\hat H_{\rm CNOT}$ shows the term in $\hat a_c$, its Hermitian conjugate being the reverse process. Diagrams follow Table~\ref{tab:rates-shifts}: filled dots are static vertices, crossed dots pumped vertices, and dashed lines pump tones labeled by their frequency. An open circle is a dissipative element that absorbs the photons emitted at two vertices, so that their amplitudes add. A dissipative process of coupling $g$ that samples the port of the target at the frequency $\omega_s$ of its bath line occurs at the rate $2|g|^2\Re Q_{tt}(\omega_s)$, where $\Re Q_{tt}$ is given by Eq.~\eqref{eq:ReQ} with $\Re\Zt$ replaced by $\Re[\mathbf Z]_{tt}$, and the fourth and fifth columns give $g$ and $\omega_s$. For the joint loss and the transfer, the line labeled static is the channel of the static coupler energy, whose rate for the joint loss is Eq.~\eqref{eq:sum-frequency-rate}, and the line labeled gate pump gives the frequencies to which this pump moves it. The row of the transfer also stands for the reverse process $\D[\hat a_c^\dagger\hat a_t]$, which absorbs a thermal photon at $\Delta_{ct}$ and which the gate pump moves to $\omega_{a,t}$. The couplings $\Omega$ and $g_{ct}$ are given by Eq.~\eqref{eq:cnot-rate-coupler}. The gate pump has the amplitude $\epsilon_{\rm g}$, and that of the jump pump follows $\beta$, Eq.~\eqref{eq:jump-pump}. The last column follows from the projection onto the cat manifold, Eq.~\eqref{eq:cat-projection}.}
\begin{ruledtabular}
\small
\begin{tabular}{lcllll}
\tcell{2.1cm}{Process} & Diagram & Term & \tcell{3.0cm}{Coupling $g$} & \tcell{3.0cm}{Frequency $\omega_s$} & \tcell{2.6cm}{Effect on the qubits} \\
\hline
\tcell{2.1cm}{Gate, $\hat H_{\rm CNOT}$} & \diagCouplerGate & $\hbar\hat n_t(\Omega\hat a_c+{\rm h.c.})$ & \tcell{3.0cm}{$\Omega=\epsilon_{\rm g}\varphi_{a,t}g_{ct}$} & \tcell{3.0cm}{none (no bath)} & \tcell{2.6cm}{CNOT: rotates $t$ if $c$ is in $\lvert-\alpha\rangle$} \\[0pt]
\tcell{2.1cm}{Gate, $\hat L_{\rm CNOT}$} & \diagNetworkJump & $\D[\hat a_t^2+\beta\hat a_c]$ & \tcell{3.0cm}{$g_2^{(t)}$ and $\beta g_2^{(t)}$} & \tcell{3.0cm}{$2\omega_{a,t}$} & \tcell{2.6cm}{CNOT: rotates $t$ if $c$ is in $\lvert-\alpha\rangle$} \\[0pt]
\tcell{2.1cm}{Joint loss} & \diagJointLoss & $\D[\hat a_c\hat a_t]$ & \tcell{3.0cm}{$g_{ct}$ (static)\newline $|\epsilon_{\rm g}|g_{ct}$ (gate pump)} & \tcell{3.0cm}{$\omega_{a,c}+\omega_{a,t}$\newline $\omega_{a,t}$ and $2\omega_{a,c}+\omega_{a,t}$} & \tcell{2.6cm}{correlated phase flip $\hat Z_c\hat Z_t$} \\[0pt]
\tcell{2.1cm}{Incoherent transfer} & \diagTransfer & $\D[\hat a_t^\dagger\hat a_c]$ & \tcell{3.0cm}{$g_{ct}$ (static)\newline $|\epsilon_{\rm g}|g_{ct}$ (gate pump)} & \tcell{3.0cm}{$\Delta_{ct}$\newline $2\omega_{a,c}-\omega_{a,t}$ and $\omega_{a,t}$} & \tcell{2.6cm}{correlated phase flip $\hat Z_c\hat Z_t$} \\[0pt]
\tcell{2.1cm}{Target sidebands} & \diagTargetSideband & $\D[\hat a_t]$ & \tcell{3.0cm}{$|\beta|g_2^{(t)}\varphi_{a,t}/\lambda\varphi_{a,c}$} & \tcell{3.0cm}{$\Delta_{ct}$ and $2\omega_{a,t}-\Delta_{ct}$} & \tcell{2.6cm}{phase flip $\hat Z_t$ of the target} \\[0pt]
\tcell{2.1cm}{Control sideband} & \diagControlSideband & $\D[\hat a_c]$ & \tcell{3.0cm}{$|\beta|g_2^{(t)}$} & \tcell{3.0cm}{$2\Delta_{ct}$} & \tcell{2.6cm}{phase flip $\hat Z_c$ of the control} \\
\end{tabular}
\end{ruledtabular}
\end{table*}
Suppose that the control participates, with a fraction $\lambda$, in the coupler of the target, so that the phase across that junction becomes $\hat\varphi_t+\lambda\hat\varphi_c$ (Fig.~\ref{fig:shared-coupler}). This is the configuration of Refs.~\cite{guillaudRepetitionCatQubits2019, chamberlandBuildingFaulttolerantQuantum2022}, which we revisit with our formalism in order to derive the spurious dissipators that accompany the gate. The two couplers are connected to independent environments, $[\mathbf Z]_{tc}=0$, and the target participates in its own coupler only. Every rate below is then set, as in Sec.~\ref{sec:single}, by the resistive response $\Re[\mathbf Z]_{tt}$ of the port of the target. We take this coupler to be a SQUID of Josephson energy $E_J$, biased away from the point of Sec.~\ref{sec:pump} at which its static energy vanishes, and threaded by the two pump tones, so that its energy reads
\begin{equation}
    \hat H_t=E_J\left[1+p(t)\right]\sin\!\left[\hat\varphi_t+\lambda\hat\varphi_c-\hat\varphi_{B,t}+\delta(t)\right],
    \label{eq:shared-coupler-H}
\end{equation}
centered as in Sec.~\ref{sec:model}. The gate pump modulates the Josephson energy, $p(t)=-(\epsilon_{\rm g}\ee^{\ii\omega_{a,c}t}+{\rm c.c.})$ with the sign of Sec.~\ref{sec:pump}, and the jump pump modulates the phase offset of the junction, $\delta(t)=\epsilon_\beta(t)\ee^{\ii(2\omega_{a,t}-\omega_{a,c})t}+{\rm c.c.}$, and no static offset of the junction phase is considered. The static part of this energy stabilizes the target without a stabilization pump, as in Sec.~\ref{sec:weak}, with its two-photon window at $2\omega_{a,t}$. With the flux pump of Sec.~\ref{sec:pump} on this coupler, the static channels identified below would move to the sidebands of that pump instead. Expanding this energy, together with its memory-only part [Eq.~\eqref{eq:H0-shifted}], to first order in $\hat\varphi_{B,t}$, $p$ and $\delta$ and to third order in the memory phases, as in Sec.~\ref{sec:weak}, sorts its terms by source, $\hat H_t\simeq\hat H_t^{\rm stat}+\hat H_t^{\rm gate}+\hat H_t^{\rm jump}$, with
\begin{equation}
    \begin{aligned}
    \hat H_t^{\rm stat}&=E_J\Big(\hat X_t-\frac{\hat X_t^3}{6}+\frac{\hat X_t^2}{2}\,\hat\varphi_{B,t}\Big),\\
    \hat H_t^{\rm gate}&=p(t)\,\hat H_t^{\rm stat},\\
    \hat H_t^{\rm jump}&=E_J\,\delta(t)\Big(\hat X_t\,\hat\varphi_{B,t}-\frac{\hat X_t^2}{2}\Big),
    \end{aligned}
    \label{eq:shared-coupler-expansion}
\end{equation}
where $\hat X_t=\hat\varphi_t+\lambda\hat\varphi_c$, so that $\hat X_t^2=\hat\varphi_t^2+2\lambda\hat\varphi_t\hat\varphi_c+\lambda^2\hat\varphi_c^2$, and the terms acting on the bath alone (Secs.~\ref{sec:weak} and~\ref{sec:pump}) are dropped. We first recall the terms of Eq.~\eqref{eq:shared-coupler-expansion} that implement the gate, and then turn to the spurious ones, which Table~\ref{tab:multi-processes} lists with their couplings and Fig.~\ref{fig:frequency-plan} places on the frequency axis. Appendix~\ref{app:cnot-coupler} gives the derivations.

The gate itself is obtained as in buffer-based designs~\cite{guillaudRepetitionCatQubits2019, chamberlandBuildingFaulttolerantQuantum2022}. The two-photon term of the target, contained in $\hat H_t^{\rm stat}$ with the coupling $g_2^{(t)}$, and the component in $\hat a_c$ of the bath-coupled part of $\hat H_t^{\rm jump}$, shifted by the jump pump, both radiate into the port of the target at $2\omega_{a,t}$. They merge into the jump operator $\hat a_t^2+\beta\hat a_c$, for the pump amplitude of Eq.~\eqref{eq:jump-pump}. The memory-only part of $\hat H_t^{\rm gate}$ contains the resonant term $\hbar\,\hat n_t(\Omega\hat a_c+\Omega^*\hat a_c^\dagger)$, which is the non-local part of $\hat H_{\rm CNOT}$ for $|\Omega|=\pi/4\alpha T_{\rm g}$, with
\begin{equation}
    \Omega=\epsilon_{\rm g}\varphi_{a,t}\,g_{ct},
    \qquad
    g_{ct}=\frac{\lambda E_J\varphi_{a,c}\varphi_{a,t}}{\hbar}.
    \label{eq:cnot-rate-coupler}
\end{equation}
The same coupling $g_{ct}$ sets the weight-two errors identified below.

Besides these terms, each source also activates unwanted interactions, and each of them is a dissipator set by the resistive response of the port of the target at one frequency (Table~\ref{tab:multi-processes}). The static part $\hat H_t^{\rm stat}$ contains, through $\hat X_t^2\hat\varphi_{B,t}/2$, the cross term $\lambda E_J\hat\varphi_t\hat\varphi_c\hat\varphi_{B,t}$, of coupling $g_{ct}$. At idle as well as during the gate, it opens two kinds of channels whose jump operators are correlated photon jumps, which project onto $\hat Z_c\hat Z_t$. The joint loss $\D[\hat a_c\hat a_t]$ samples the port at $\omega^+_{ct}=\omega_{a,c}+\omega_{a,t}$, a distance $|\Delta_{ct}|$ from its two-photon window, with $\Delta_{ct}=\omega_{a,c}-\omega_{a,t}$. It occurs at the rate
\begin{equation}
    \kappa^+_{ct}
    =\frac{4\pi g_{ct}^2}{\omega^+_{ct}}\frac{\Re[\mathbf Z(\omega^+_{ct})]_{tt}}{\RQ}
    \left[n_{\rm th}(\omega^+_{ct})+1\right],
    \label{eq:sum-frequency-rate}
\end{equation}
which is Eq.~\eqref{eq:kappa2-nopump} with $g_2\to g_{ct}$ and $2\omega_a\to\omega^+_{ct}$. The other rates of Table~\ref{tab:multi-processes} follow in the same way from their coupling and their sampled frequency. The incoherent transfers $\D[\hat a_t^\dagger\hat a_c]$ and $\D[\hat a_c^\dagger\hat a_t]$ sample instead its low-frequency, thermally populated response at $\Delta_{ct}$. These static channels are the black lines of Fig.~\ref{fig:frequency-plan}.

Through $\hat H_t^{\rm gate}=p(t)\hat H_t^{\rm stat}$, the gate pump shifts each bath-coupled term of $\hat H_t^{\rm stat}$ by $\pm\omega_{a,c}$. In particular, it moves the weight-two channels, with the coupling $|\epsilon_{\rm g}|g_{ct}$: the joint loss to $\omega_{a,t}$ and $2\omega_{a,c}+\omega_{a,t}$, and the transfers to $\omega_{a,t}$ and $2\omega_{a,c}-\omega_{a,t}$. The port of the target must therefore be reflective at $\omega_{a,t}$, where a residual offset of the bias also restores the one-photon loss of the target (Sec.~\ref{sec:weak}). The gate pump also brings the longitudinal channel of the target to $\omega_{a,c}$, where it dephases the target (Appendix~\ref{app:cnot-coupler}). The channels of the gate pump are the green lines of Fig.~\ref{fig:frequency-plan}.

The jump pump, finally, has a by-product on the target. Besides its component in $\hat a_c$, the bath-coupled part of $\hat H_t^{\rm jump}$ contains, through the $\hat\varphi_t$ of $\hat X_t$, the term $\hat a_t\hat\varphi_{B,t}$, with a coupling larger than that of $\hat a_c$ by $\varphi_{a,t}/(\lambda\varphi_{a,c})$. Shifted by the same modulation, this component samples the port of the target at $\omega_{a,t}\pm(2\omega_{a,t}-\omega_{a,c})$, that is, at $2\omega_{a,t}-\Delta_{ct}$ and at $\Delta_{ct}$, where it causes a one-photon loss $\D[\hat a_t]$, and thus phase flips of the target, for the duration of the gate. The first frequency is the mirror image, about $2\omega_{a,t}$, of that of the joint loss, and the second is that of the transfers. For equal zero-point phases, $\varphi_{a,t}=\varphi_{a,c}$, a port response symmetric about $2\omega_{a,t}$ with $|\Delta_{ct}|\ll2\omega_{a,t}$, and at the maximum of $|\beta|$, the target then flips about $1/(4\lambda^4)$ times faster than these channels flip both qubits, a factor of about $160$ for $\lambda=0.2$ (Appendix~\ref{app:cnot-coupler}): a small participation, which suppresses the weight-two errors as $\lambda^2$, enhances this single-qubit by-product as $1/\lambda^2$. Both are suppressed together by making the port reflective at these frequencies, with a rejection that must grow as the participation decreases. Likewise, the component in $\hat a_c$ has a second sideband, at $2\Delta_{ct}$, where it causes phase flips of the control. The channels of the jump pump are the purple lines of Fig.~\ref{fig:frequency-plan}. Altogether, the port of the target must be resistive only in the two-photon window $2\omega_{a,t}$ and reflective at all the other frequencies of this figure: as for a single memory, the spurious processes are suppressed by filtering the environment.

\subsection{Coupling the memories through the environment}\label{sec:multi-env}
\begin{figure}[t]
\centering
\includegraphics[width=0.45\textwidth]{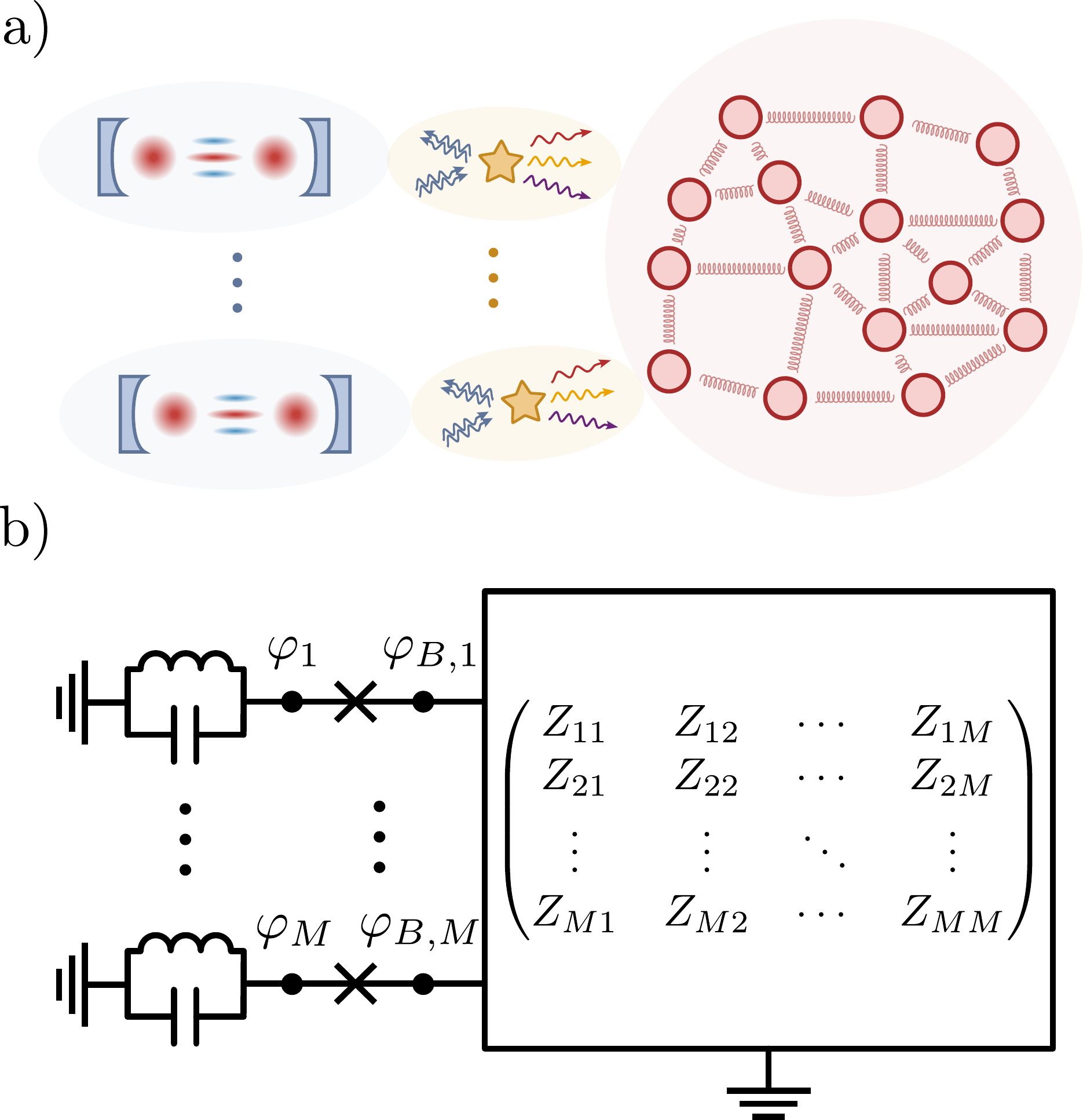}
\caption{a) General principle of the multi-memory extension. Several memories are nonlinearly coupled, each through its own coupler, to a single dissipative environment, so that the same bath mediates the photon-pair exchange of every memory. b) Corresponding circuit representation. $M$ harmonic memory modes of phases $\hat\varphi_i$ are each connected, through their own Josephson coupler, to port $i$ of a common linear multiport network, of phase $\hat{\varphi}_{B,i}$. The network is characterized by its impedance matrix $\mathbf Z(\omega)$, whose diagonal elements play for each memory the role of the single-port impedance $\Zt(\omega)$ of Fig.~\ref{fig:single-circuit}, and whose off-diagonal elements correlate distinct memories.}
\label{fig:multiple-memories-circuit}
\end{figure}

We now let the memories share their environment. Each memory participates in its own coupler only, $\lambda=0$, but the couplers are connected to the ports of a common linear multiport network, as depicted in Fig.~\ref{fig:multiple-memories-circuit}. The impedance matrix $\mathbf Z(\omega)$ of this network is no longer diagonal: its diagonal elements remain the impedances seen from the couplers, and its off-diagonal elements correlate distinct memories. These correlations are detrimental for idle cat qubits, but they lie at the heart of the protocols that entangle them. We first identify the cross terms that the network induces between idle memories, and then show how the pumps of Sec.~\ref{sec:multi-cnot} turn such cross terms into the two non-local interactions of the CNOT gate.

\subsubsection{Multiport environment and idle cross terms}\label{sec:multi-idle}
The fluctuations of the port phases obey the multiport fluctuation--dissipation relation~\cite{parra-rodriguezQuantumFluctuationsElectrical2022a}
\begin{multline}
    \langle \hat{\varphi}_{B,i}(t+\tau)\hat{\varphi}_{B,j}(t)\rangle_B
    =2\int_0^\infty \frac{\dd\omega}{\omega\RQ}\\
    \times\Big\{\left[\mathbf Z_{\mathrm H}(\omega)\right]_{ij}\left(n_{\rm th}(\omega)+1\right)\ee^{-\ii\omega\tau}\\
    +\left[\mathbf Z_{\mathrm H}(\omega)\right]_{ij}^*\,n_{\rm th}(\omega)\,\ee^{\ii\omega\tau}\Big\},
    \label{eq:multiport-fdt}
\end{multline}
where $\mathbf Z_{\mathrm H}=(\mathbf{Z}+\mathbf{Z}^\dagger)/2$ and $\mathbf Z_{\mathrm A}=(\mathbf{Z}-\mathbf{Z}^\dagger)/2\ii$ are the resistive and reactive parts of the impedance matrix, both Hermitian, which reduce to $\Re\mathbf Z$ and $\Im\mathbf Z$ for a reciprocal network. Passivity makes $\mathbf Z_{\mathrm H}$ positive semidefinite, and its diagonal elements are the port resistances used so far, $[\mathbf Z_{\mathrm H}]_{ii}=\Re[\mathbf Z]_{ii}$.

Repeating the expansion of Sec.~\ref{sec:weak} port by port, each memory contributes a copy of Eq.~\eqref{eq:interaction-picture-g1g2} to the interaction Hamiltonian,
\begin{multline}
    \hat H_{\rm int}(t)=\sum_i\hbar\,\hat\varphi_{B,i}(t)\Big[g_2^{(i)}\big(\hat a_i^{\dagger2}\ee^{2\ii\omega_{a,i}t}+{\rm h.c.}+2\hat n_i\big)\\
    +g_1^{(i)}\big(\hat a_i^\dagger\ee^{\ii\omega_{a,i}t}+{\rm h.c.}\big)\Big],
    \label{eq:multi-hint}
\end{multline}
with the couplings of Sec.~\ref{sec:multi-cnot}. Tracing out the network produces, besides the single-memory terms of Sec.~\ref{sec:weak}, cross terms between a channel of memory $i$ and a channel of memory $j$, weighted by $[\mathbf Z(\omega)]_{ij}$. In the interaction picture, each cross term oscillates at the difference between the frequencies of its two channels: at the detuning $\Delta_{ij}=\omega_{a,i}-\omega_{a,j}$ between one-photon channels, at $2\Delta_{ij}$ between two-photon channels, and at zero between longitudinal channels, which carry no memory frequency.

For staggered memory frequencies, the first two oscillations are fast compared with the induced rates, and the secular approximation (Sec.~\ref{sec:disc-secular}) discards the corresponding cross terms. Each memory is then stabilized and damped by the diagonal response $[\mathbf Z]_{ii}$ of its own port, and acquires the Lamb shifts of Sec.~\ref{sec:weak}, exactly as a single memory with $\Zt\to[\mathbf Z]_{ii}$. This holds provided the staggering also avoids coincidences between different channels, such as $\omega_{a,i}\simeq2\omega_{a,j}$ or $\omega_{a,i}+\omega_{a,j}\simeq2\omega_{a,k}$. Only the longitudinal cross terms then survive, and we return to them below.

For degenerate memories, $\omega_{a,i}=\omega_a$, the one- and two-photon cross terms survive as well~\cite{cattaneoLocalVsGlobal2019}. The dissipators then become collective, and the reactive part of the network exchanges single photons and photon pairs between the memories (Appendix~\ref{app:degenerate} and Table~\ref{tab:multi-idle}). In particular, a single dissipative element shared by all ports confines only one collective combination of the operators $\hat a_i^2$, and confining $M$ degenerate memories into $M$ cat manifolds requires $\mathbf Z_{\mathrm H}(2\omega_a)$ to have full rank on their ports. Degeneracies are thus a hazard for a processor of independent cat qubits, although the coherent exchange of single photons, which projects onto a $\hat Z_i\hat Z_j$ interaction, can serve as a resource for a CZ gate~\cite{mirrahimiDynamicallyProtectedCatqubits2014, guillaudRepetitionCatQubits2019}. In what follows, the memory frequencies are staggered.

While the one- and two-photon cross channels are only active for degenerate memories, the longitudinal channels are degenerate at $\omega=0$ by construction, and their cross terms remain secular whatever the $\Delta_{ij}$. They generate a correlated number dephasing,
\begin{equation}
    \D_{\varphi}\hat\rho=\sum_{i,j}\kappa_\varphi^{ij}\left[\hat n_j\hat\rho\,\hat n_i-\frac{1}{2}\left\{\hat n_i\hat n_j,\hat\rho\right\}\right],
    \label{eq:correlated-dephasing}
\end{equation}
whose rates $\kappa_\varphi^{ij}$ follow from Eq.~\eqref{eq:kappaphi-classical} with $g_2^2\to g_2^{(i)}g_2^{(j)}$ and $\Re\Zt\to\Re[\mathbf Z_{\mathrm H}]_{ij}$. The Lamb-shift counterpart of this dissipator is a coherent cross-Kerr coupling $\hbar\chi^{(0)}_{ij}\hat n_i\hat n_j$ for each pair $i<j$, with $\chi^{(0)}_{ij}=-8\pi g_2^{(i)}g_2^{(j)}\Re\Lt^{ij}/\RQ$ set by the mutual dc inductance of the network,
\begin{equation}
    \Lt^{ij}=-\lim_{\omega\to0}\frac{[\mathbf Z_{\mathrm A}(\omega)]_{ij}}{\omega},
    \label{eq:mutual-inductance}
\end{equation}
which reduces for $i=j$ to the dc inductance $\Lt$ of the coupler port. This cross-Kerr coupling is thus the off-diagonal counterpart of the longitudinal shift $\delta_0$ of Eq.~\eqref{eq:polaron-kerr}, the additional factor of two accounting for the two orderings of the pair.

The two terms depend differently on the low-frequency structure of the network. The correlated dephasing requires a dissipative response at zero frequency that is common to the two ports. The cross-Kerr coupling is reactive and requires no dissipation: it survives as long as the loops of the two couplers share a dc inductance. Both terms are diagonal in the memory populations and conserve the photon-number parity of each memory. Their projection onto the cat manifold is a c-number, so that, like their single-memory counterparts $\kappa_\varphi$ and $\delta_0$, they cannot induce phase flips at idle. They do not, however, leave the manifold invariant: the block $(1-\hat P)\hat n_i\hat P$, which maps the manifold onto its complement, is of order $|\alpha_i|$, so that they cause leakage, at a rate of order $|\alpha_i|^2\kappa_\varphi$ for number dephasing. The two-photon dissipation returns this population to the manifold, at the cost of bit flips that are exponentially suppressed in $|\alpha_i|^2$~\cite{mirrahimiDynamicallyProtectedCatqubits2014,guillaudQuantumComputationCat2023}. During gates that rotate the cat states in phase space, such as the CNOT gate~\cite{guillaudRepetitionCatQubits2019}, dephasing can in addition produce phase flips~\cite{chamberlandBuildingFaulttolerantQuantum2022}. The cross-Kerr coupling also shifts the frequency of each memory by an amount that depends on the populations of the others, which may trigger additional frequency collisions and must be accounted for when staggering the memory frequencies. For simplicity, the couplers have been kept static in this subsection. With a flux pump on each coupler, every channel is shifted to its pump sidebands (Sec.~\ref{sec:pump}): the cross terms become secular when sidebands of different memories coincide, and the longitudinal channel of each memory moves from dc to its own pump frequency, which removes this block of degenerate channels.

\begin{table*}[tp]
\renewcommand{\arraystretch}{1.2}
\caption{\label{tab:multi-processes-env}%
Processes of a CNOT gate through the shared environment (Sec.~\ref{sec:multi-gate}), with the conventions of Table~\ref{tab:multi-processes}, except that the amplitude of the jump pump follows $\beta$ through Eq.~\eqref{eq:jump-pump-env}, and that the fifth column gives the element of the impedance matrix that each process samples, with its frequency. Coherent processes are mediated by virtual photons, through the mutual reactance $\mathbf Z_{\mathrm A}$ of the network. Dissipative cross terms require a dissipative element shared by the ports $c$ and $t$, drawn as an open circle, so that the corresponding $2\times2$ block of $\mathbf Z_{\mathrm H}$ has rank one. The induced weight-two processes are those of Table~\ref{tab:multi-processes} with the participation replaced by the effective one, $\lambda_{\rm eff}$ of Eq.~\eqref{eq:lambda-eff}, which is proportional to $[\mathbf Z(\omega_{a,c})]_{tc}$. The dissipative counterpart of the gate has no shared-coupler analogue, and the sidebands of the target have no network analogue.}
\begin{ruledtabular}
\small
\begin{tabular}{lcllll}
\tcell{2.1cm}{Process} & Diagram & Term & \tcell{2.5cm}{Coupling} & \tcell{3.1cm}{Sampled response} & \tcell{2.6cm}{Effect on the qubits} \\
\hline
\tcell{2.1cm}{Gate, $\hat H_{\rm CNOT}$} & \diagNetworkGate & $\hbar\hat n_t(\Omega\hat a_c+{\rm h.c.})$ & \tcell{2.5cm}{$\Omega$, Eq.~\eqref{eq:cnot-rate-bath}} & \tcell{3.1cm}{mutual reactance $[\mathbf Z_{\mathrm A}(\omega_{a,c})]_{tc}$} & \tcell{2.6cm}{CNOT: rotates $t$ if $c$ is in $\lvert-\alpha\rangle$} \\[4pt]
\tcell{2.1cm}{Dissipative counterpart of $\hat H_{\rm CNOT}$} & \diagGateLoss & $\D\big[\sqrt{\kappa_1^{(c)}}\,\hat a_c+\ee^{\ii\vartheta}\sqrt{\kappa_\varphi^{(t)}}\,\hat n_t\big]$ & \tcell{2.5cm}{Eq.~\eqref{eq:correlated-one-photon}} & \tcell{3.1cm}{$\mathbf Z_{\mathrm H}(\omega_{a,c})$ on ports $c,t$, of rank one} & \tcell{2.6cm}{phase flip $\hat Z_c$ of the control} \\[4pt]
\tcell{2.1cm}{Gate, $\hat L_{\rm CNOT}$} & \diagNetworkJump & $\D[\hat a_t^2+\beta\hat a_c]$ & \tcell{2.5cm}{$g_2^{(t)}$, with $\beta$ from Eq.~\eqref{eq:jump-pump-env}} & \tcell{3.1cm}{$\mathbf Z_{\mathrm H}(2\omega_{a,t})$ on ports $c,t$, of rank one} & \tcell{2.6cm}{CNOT: rotates $t$ if $c$ is in $\lvert-\alpha\rangle$} \\[4pt]
\tcell{2.1cm}{Induced joint loss} & \diagEffectiveVertex & $\D[\hat a_c\hat a_t]$ & \tcell{2.5cm}{$g_{ct}$ with $\lambda\to\lambda_{\rm eff}$} & \tcell{3.1cm}{$\Re[\mathbf Z(\omega_{a,c}+\omega_{a,t})]_{tt}$} & \tcell{2.6cm}{correlated phase flip $\hat Z_c\hat Z_t$} \\[4pt]
\tcell{2.1cm}{Induced incoherent transfer} & \diagEffectiveTransfer & $\D[\hat a_t^\dagger\hat a_c]$ & \tcell{2.5cm}{$g_{ct}$ with $\lambda\to\lambda_{\rm eff}$} & \tcell{3.1cm}{$\Re[\mathbf Z(\Delta_{ct})]_{tt}$} & \tcell{2.6cm}{correlated phase flip $\hat Z_c\hat Z_t$} \\[4pt]
\tcell{2.1cm}{Control sideband} & \diagControlSideband & $\D[\hat a_c]$ & \tcell{2.5cm}{as $\beta\hat a_c$ in $\hat L_{\rm CNOT}$} & \tcell{3.1cm}{$\Re[\mathbf Z(2\Delta_{ct})]_{cc}$} & \tcell{2.6cm}{phase flip $\hat Z_c$ of the control} \\
\end{tabular}
\end{ruledtabular}
\end{table*}

\subsubsection{CNOT gate through the environment}\label{sec:multi-gate}
For staggered memories, the one- and two-photon cross terms above are not secular. A pump can nevertheless make a chosen cross term secular, by bringing a channel of each memory to a common meeting frequency. Coherent terms are then mediated by virtual photons of the network, through its mutual reactance, and dissipative ones by real photons that a dissipative element shared by the two ports absorbs. This provides the two non-local terms of the CNOT gate without any shared coupler. The pumps are those of Sec.~\ref{sec:multi-participation}, applied differently: the gate pump at $\omega_{a,c}$ acts on the coupler of the target, and the jump pump at $2\omega_{a,t}-\omega_{a,c}$ now modulates the phase offset of the coupler of the control. A static offset of the same coupler, in addition, restores the one-photon coupling $g_1^{(c)}$ of the control during the gate, and is removed at idle. Table~\ref{tab:multi-processes-env} lists the resulting processes, and Appendix~\ref{app:cnot-env} details their derivation.

The jump operator $\hat L_{\rm CNOT}$ is obtained much as in Sec.~\ref{sec:multi-participation}. The jump pump modulates the one-photon coupling of the control, so that its component in $\hat a_c$ radiates at $2\omega_{a,t}$, in the two-photon window of the target. When a single dissipative element absorbs the photons emitted by both memories at this frequency, their amplitudes add, and $\hat a_c$ and $\hat a_t^2$ merge into the single jump operator $\sqrt{\kappa_2^{(t)}}\,(\hat a_t^2+\beta\hat a_c)$, where $\kappa_2^{(t)}$ is the two-photon rate of the target and
\begin{equation}
    |\beta|=\frac{2|\epsilon_\beta|E_J^{(c)}\varphi_{a,c}}{E_J^{(t)}\varphi_{a,t}^2}\,
    \frac{\left|[\mathbf Z_{\mathrm H}(2\omega_{a,t})]_{tc}\right|}{[\mathbf Z_{\mathrm H}(2\omega_{a,t})]_{tt}},
    \label{eq:jump-pump-env}
\end{equation}
with $\epsilon_\beta$ the amplitude of the modulation. Compared with Eq.~\eqref{eq:jump-pump}, the participation $\lambda$ is replaced by the ratio of the resistance shared by the two ports to that of the port of the target, weighted by the Josephson energies of the two couplers.

The Hamiltonian $\hat H_{\rm CNOT}$, which a shared coupler provides without involving the bath, is here mediated by the environment itself. The gate pump, of amplitude $\epsilon_{\rm g}$, brings the longitudinal channel of the target to $\omega_{a,c}$, where it meets the static one-photon channel of the control. Their cross term yields the Hamiltonian $\hbar\,\hat n_t(\Omega\hat a_c+\Omega^*\hat a_c^\dagger)$, with
\begin{equation}
    \Omega=-2\epsilon_{\rm g} g_2^{(t)}g_1^{(c)}\,\frac{2\pi}{\omega_{a,c}}\frac{[\mathbf Z_{\mathrm A}(\omega_{a,c})]_{tc}}{\RQ}.
    \label{eq:cnot-rate-bath}
\end{equation}
Physically, the pumped target radiates into the network a field at $\omega_{a,c}$ proportional to $\hat n_t$, which the mutual reactance converts into a displacement of the control conditioned on the photon number of the target~\cite{touzardGatedConditionalDisplacement2019}.

The spurious processes are those of Sec.~\ref{sec:multi-participation}, with two differences. First, the weight-two channels no longer require a shared coupler. Through its one-photon channel, the control radiates into the network a field at $\omega_{a,c}$, which reaches the port of the target and adds to the phase across its junction. The junction cannot distinguish this field from a participation of the control in its coupler, of effective value $\lambda_{\rm eff}\propto g_1^{(c)}[\mathbf Z(\omega_{a,c})]_{tc}$ [Eq.~\eqref{eq:lambda-eff}]. It is complex, and the joint loss and the transfers of Sec.~\ref{sec:multi-participation} reappear with $\lambda^2$ replaced by $|\lambda_{\rm eff}|^2$ in their rates. Since the gate uses only the in-phase part of $\lambda_{\rm eff}$, whereas these channels involve its modulus, they are enhanced, at equal gate rate and gate-pump amplitude, by the factor $1+|[\mathbf Z_{\mathrm H}]_{tc}/[\mathbf Z_{\mathrm A}]_{tc}|^2$ at $\omega_{a,c}$, which tends to unity for a network reactive at the meeting frequency. Second, the term $\beta\hat a_c$ now comes from the one-photon term of the coupler of the control, which contains no operator of the target, so that the sidebands of the target, the dominant single-qubit by-product of Sec.~\ref{sec:multi-participation}, are absent, and only the sideband of the control at $2\Delta_{ct}$ remains, now on its own port. 

The route through the environment also has a spurious process of its own. Each interaction mediated by the network comes with a dissipative counterpart, whenever the exchanged photon can be absorbed by the environment instead. For $\hat H_{\rm CNOT}$, it couples the one-photon loss of the control to the dephasing of the target, both sampled at $\omega_{a,c}$. When a single dissipative element is responsible for both, they merge into the dissipative counterpart of the gate,
\begin{equation}
    \D_{\rm m}=\D\!\left[\sqrt{\kappa_1^{(c)}}\,\hat a_c+\ee^{\ii\vartheta}\sqrt{\kappa_\varphi^{(t)}}\,\hat n_t\right],
    \label{eq:correlated-one-photon}
\end{equation}
where $\kappa_1^{(c)}$ and $\kappa_\varphi^{(t)}$ are given by Eqs.~\eqref{eq:kappa1} and~\eqref{eq:kappaphi} at $\omega_{a,c}$, with $\Re\Zt$ replaced by $[\mathbf Z_{\mathrm H}]_{cc}$ and $[\mathbf Z_{\mathrm H}]_{tt}$, respectively, and $\vartheta$ is a phase. This dissipator flips the control but produces no weight-two error. Comparing it with the gate gives the figure of merit
\begin{equation}
    \frac{2|\Omega|}{\sqrt{\kappa_1^{(c)}\kappa_\varphi^{(t)}}}=
    \frac{\left|[\mathbf Z_{\mathrm A}]_{tc}\right|}
    {\sqrt{[\mathbf Z_{\mathrm H}]_{cc}[\mathbf Z_{\mathrm H}]_{tt}}},
    \label{eq:gate-figure-of-merit}
\end{equation}
with all impedances evaluated at $\omega_{a,c}$, a quality factor of the shared environment at the meeting frequency.

Besides removing the sidebands of the target, the route through the network has two advantages over a shared coupler. First, its effective participation exists only while the one-photon coupling of the control is on, and can be switched off at idle by the flux bias of the coupler of the control, whereas a static participation would require an additional tunable element. Second, the gate is carried by the mutual reactance $[\mathbf Z_{\mathrm A}(\omega_{a,c})]_{tc}$ of the network rather than by a junction shared by the two memories. A single multiport network, such as a common multimode bus, can provide a mutual reactance between any two of its ports, and the pumps select the pair that interacts by bringing its channels to a common meeting frequency. The connectivity of the gate is then set by the network and by the choice of the frequencies rather than by the layout of the couplers, and need not be local~\cite{ruizUnfoldedDistillationVery2026} (Sec.~\ref{sec:outlook}). It comes, however, with the idle cross terms of Sec.~\ref{sec:multi-idle} between all the ports of the network, of which the one- and two-photon ones must be kept from becoming secular by the staggering of the memory frequencies.

In both routes, the design rule remains that of Sec.~\ref{sec:single}: each spurious process samples the environment at a frequency of its own, listed in Fig.~\ref{fig:frequency-plan} and in Tables~\ref{tab:multi-processes} and~\ref{tab:multi-processes-env}, and is suppressed by making the environment reflective there. The route through the environment adds two requirements on the off-diagonal response of the network, which must be reactive at the meeting frequency $\omega_{a,c}$, Eq.~\eqref{eq:gate-figure-of-merit}, and purely resistive between the two ports at $2\omega_{a,t}$ (Appendix~\ref{app:cnot-env}). The simplest network that meets both is a single damped mode coupled to the two ports and resonant at $2\omega_{a,t}$, a buffer shared by the two memories: on resonance its response between the ports is resistive and of rank one, and at $\omega_{a,c}$, many linewidths away, it is almost purely reactive.

\section{Approximations and limits of the model}\label{sec:discussion}
The treatment developed above rests on four approximations: the secular approximation, which assigns its own rate to each transition; the Markov approximation, which replaces the time-nonlocal kernel of the environment by its value at that transition frequency; the treatment of the bath as linear, Gaussian, and unaffected by the memory; and the expansion of the coupler to second order in the memory phase. The coupler is moreover modeled as a pure Josephson element, its capacitance being treated separately in Appendix~\ref{app:junction_capacitance}. Each of these approximations restricts the environments and operating points to which the preceding formulas apply, and we delimit their domain of validity in turn.

\subsection{Secular approximation}\label{sec:disc-secular}
The secular approximation requires the frequencies $\omega_s$ sampled by the different channels to be either exactly degenerate or separated by more than the rates they induce, $|\omega_s-\omega_{s'}|\gg\kappa$, and fails only for near-degenerate frequencies, $|\omega_s-\omega_{s'}|\sim\kappa$. Exact degeneracies do not invalidate it, but they change the structure of the master equation: the cross terms between degenerate channels must then be retained as a block, and these are precisely the terms that correlate distinct channels. Section~\ref{sec:multi} and Appendix~\ref{app:degenerate} provide several examples, from the collective dissipators of degenerate memories, Eq.~\eqref{eq:collective-dissipator}, to the resonances that a pump restores deliberately to activate a gate. The longitudinal channels, in particular, lie at $\omega=0$ for every memory when the couplers are static, so that they form a degenerate block whatever the staggering of the memory frequencies, and the correlated number dephasing and cross-Kerr they generate (Sec.~\ref{sec:multi-idle}) survive unless a pump displaces them. Under a flux pump, the criterion also constrains the pump frequency, which must avoid the commensurate values at which sidebands of different channels coincide. At $\omega_p=\omega_a/2$, for instance, the residual one-photon sideband $\omega_a+\omega_p$ falls on the lower two-photon sideband $2\omega_a-\omega_p$, and the longitudinal channel at $\omega_p$ on $\omega_a-\omega_p$, while at $\omega_p=\omega_a$ the second-order one-photon sideband $\omega_a+2\omega_p$ falls on $2\omega_a+\omega_p$. The pumped expressions are, moreover, given to leading order in $\epsilon_p$, so that coincidences involving higher-order sidebands, such as the last one, modify the rates only at higher order in $\epsilon_p$. A degenerate configuration is therefore not excluded, but it must be identified as such and described by the full rate matrix rather than by its diagonal, whereas near-degenerate configurations call for a partial secular treatment, which remains within the Born--Markov approximations~\cite{cattaneoLocalVsGlobal2019}. It would keep the slowly rotating cross terms together with their time dependence, and thus interpolate between the independent dissipators of staggered memories and the collective one of Eq.~\eqref{eq:collective-dissipator}. It would also turn the staggering of the memory frequencies into a quantitative criterion for the correlated errors, which the full secular approximation discards.

\subsection{Markov approximation}\label{sec:disc-markov}
The Markov approximation requires each induced rate to be slow compared with the correlation time of the environment at the frequency it probes, $\kappa\,\tau_{\rm corr}\ll1$, with $\tau_{\rm corr}$ set directly by the variations of the impedance of the environment, Eq.~\eqref{eq:tau-mem}, as detailed in Appendix~\ref{app:markov}. This condition bears directly on the design rules established above, and it discriminates between two ways of buying out-of-band rejection. Narrowing the dissipative band itself lengthens $\tau_{\rm corr}$ and tightens Eq.~\eqref{eq:markov-criterion}, which for a single pole reads $\kappa_2|\alpha|^2\ll\kappa_b$. Adding poles at fixed bandwidth, as the Butterworth filter of Sec.~\ref{sec:buffer-limit} does, instead steepens the band edges while the correlation time at the band center remains set by the width of the band, and even decreases slightly, Eq.~\eqref{eq:butterworth-tau}, so that the criterion is not tightened for transitions near the band center (Appendix~\ref{app:numerics}). The out-of-band rejection that a buffer-free description can capture is therefore not limited by the sharpness of the band edges, but by the requirement that the dissipative band remain broad compared with the rates it generates. Beyond this bound, the modes forming the filter can no longer be eliminated and must be reinstated as explicit degrees of freedom, extracted from $\Zt(\omega)$ by standard circuit-synthesis techniques. In that limit, the buffer emerges from the synthesis of $\Zt(\omega)$ instead of being assumed from the start, and the buffer-based and buffer-free descriptions appear as two complementary limits of the same impedance.

The channels at zero or low frequency are the exception, as shown in Appendix~\ref{app:markov}. The longitudinal block at $\omega=0$ provides no transition frequency to separate the memory dynamics from the correlation time of the bath, and the constant-rate description fails for it at zero temperature. It is instead treated non-perturbatively by the polaron transform of Appendix~\ref{app:polaron}, and at finite temperature the Lindblad rate $\kappa_\varphi$ of Eq.~\eqref{eq:kappaphi-classical} is recovered only once the transient of Eq.~\eqref{eq:polaron-kappaphi-t} has decayed, that is, on times long compared with the low-frequency correlation time of the environment, set by $\hbar/k_BT$ and, for the model of Eq.~\eqref{eq:kappaphi-RL}, by $\Lt/R$. The same restriction applies to the correlated dc block of Sec.~\ref{sec:multi}, whose consistent treatment would require the multi-memory generalization of the polaron transform, and to the difference-frequency channel of Sec.~\ref{sec:multi-participation} when $\Delta_{ct}$ approaches this low-frequency scale.

\subsection{Gaussian, unperturbed bath}\label{sec:disc-bath}
Throughout, the environment is the linear network of impedance $\Zt(\omega)$ in its bare thermal state, so that $\phib$ is a Gaussian variable and every bath correlator follows from $\Zt(\omega)$. This holds for any function of $\phib$ coupled to the memory: the operators $\cos\phib$ and $\sin\phib$ of Sec.~\ref{sec:largeZ}, or the term $-E_J\hat\varphi(\phib^2-\langle\phib^2\rangle_B)/2$ dropped from Eq.~\eqref{eq:pert-hint}, have correlators that follow exactly from Wick's theorem. This last term is the perturbative limit of the $\hat\varphi\centcosb$ channel of Sec.~\ref{sec:largeZ}, and it generates the weight-two errors of the network-mediated gate (Sec.~\ref{sec:multi-gate} and Appendix~\ref{app:cnot-env}). Two effects, by contrast, lie outside this description: the memory acts back on the environment, and the coupler makes the environment itself nonlinear.

The memory, first, acts back on the environment. Away from the symmetry point, when $\Delta\varphi$ is left uncompensated (Sec.~\ref{sec:model}), the coupler contains terms of even total degree in $\hat\varphi$ and $\phib$, proportional to $\Delta\varphi$. The bilinear coupling of Eq.~\eqref{eq:pert-hint} is the lowest of them, and the next, $\propto\hat\varphi^2\phib^2$, is a cross-Kerr-like coupling that shifts the inductive energy of the environment in proportion to $\hat n=\hat a^\dagger\hat a$. The impedance seen by the memory then becomes photon-number dependent, $\Zt(\omega)\to\Zt(\omega,\hat n)$, and so do the rates and shifts derived above. On the cat manifold, $\langle\hat n\rangle\simeq|\alpha|^2$, so these corrections grow precisely in the regime of large $|\alpha|^2$ that bit-flip suppression calls for.

The coupler, finally, acts on the bath alone through the term $-E_J\sin\phib$ of Sec.~\ref{sec:largeZ}. Its linear part only displaces the equilibrium phase across the environment and is absorbed into the flux bias (Sec.~\ref{sec:weak}). Its higher-order parts, starting with $E_J\phib^3/6$, make the environment nonlinear, so that its state is no longer Gaussian, even without memory photons. This is the leading correction to the Gaussianity of the bath, and it is safely neglected in the weak-fluctuation limit, being of higher order in $\phib$. At high impedance, its energy relative to the inductive energy $(\hbar/2e)^2\phib^2/2\Lt$ of the environment is set by the ratio $\Lt/L_J$, with $L_J=(\hbar/2e)^2/E_J$ the Josephson inductance. This is the same ratio that fixes the static phase shift, so that the correction remains small for $\Lt\ll L_J$. Combined with the polaron displacement of Appendix~\ref{app:polaron}, which is proportional to $\hat n$, this nonlinearity also makes the inductance seen at the coupler port depend on $\hat n$, so that the back-action above persists even at the symmetry point. A natural first treatment of both effects is a self-consistent harmonic approximation~\cite{legerObservationQuantumManybody2019a}, in which the Debye--Waller factor of Eq.~\eqref{eq:debye-waller-factor} and the quadratic parameters of the environment are evaluated with the dressed rather than the bare fluctuations and iterated to self-consistency.

\subsection{Expansion in the memory phase}\label{sec:disc-expansion}
The coupler has been expanded to second order in the memory phase, which assumes that the phase excursion across the junction remains small. On the cat manifold this excursion is approximately $2\phizpf|\alpha|$, so that the expansion requires $\phizpf|\alpha|\ll1$, a condition that, like the back-action above, tightens precisely as $|\alpha|^2$ is increased. At the operating point $\phi_{\rm ext}=\pi/2$, the next memory--bath term is proportional to $\hat\varphi^4\phib$. Among its components, $\hat a^\dagger\hat a^3$ oscillates at $2\omega_a$ and interferes with the two-photon channel: it dresses the jump operator $\hat a^2$ with photon-number-dependent corrections of relative order $(\phizpf|\alpha|)^2$, which distort the stabilized states~\cite{rojkovStabilizationCatstateManifolds2026}. Other components open multi-photon channels, such as four-photon loss at $4\omega_a$, which sample $\Re\Zt$ at new frequencies. The cubic term of the mean-field Hamiltonian~\eqref{eq:H0-shifted}, finally, adds a self-Kerr of the memory at second order. All these higher-order terms can be treated within the same formalism, each new channel sampling $\Zt(\omega)$ at its own transition frequency.

\section{Conclusion and outlook}\label{sec:outlook}

A dedicated buffer mode is thus one particular realization of the environment that dissipative cat stabilization requires. What is required in general is a nonlinear coupler together with an electromagnetic environment that is lossy at the two-photon transition and sufficiently reflective at the frequencies associated with unwanted processes. The one- and two-photon loss rates, dephasing, and Lamb shifts are then all determined by the impedance $\Zt(\omega)$ sampled at frequencies set by the memory when the coupling to the environment is static, Eqs.~\eqref{eq:kappa1}--\eqref{eq:polaron-kerr}, and by the memory and the pump otherwise, Eqs.~\eqref{eq:kappa2-pump}--\eqref{eq:delta0-pump}. At high impedance, they remain functionals of the same $\Zt(\omega)$ through the bath correlator $C(\tau)$ of Sec.~\ref{sec:largeZ}. A conventional buffer is simply the single-pole realization of this more general picture, as discussed in Sec.~\ref{sec:buffer-limit}. Multi-pole and broadband environments follow from the same expressions.

The circuit design then becomes an impedance-engineering problem. The desired hierarchy of rates asks for a large $\Re\Zt$ in the frequency window where photons are emitted by the conversion of memory photon pairs, strong rejection near $\omega_a$ and $\omega_p$, and, when the coupling is static, a sufficiently weak low-frequency dissipative response that the dephasing of Eq.~\eqref{eq:kappaphi-classical} remains negligible. In a multi-cat-qubit architecture, the environment must in addition be weakly dissipative at the sum and difference frequencies of the memories, the low-frequency requirement then also controlling the correlated phase flips of Sec.~\ref{sec:multi-participation}. Standard filter-synthesis ideas can be used to shape this response, and the Butterworth filter of Sec.~\ref{sec:buffer-limit} shows how additional poles improve the out-of-band rejection at fixed correlation time. By virtue of the Kramers--Kronig relations, however, $\Re\Zt$ cannot be shaped arbitrarily without consequences on the reactive response $\Im\Zt$, which sets the Lamb shifts induced by virtual photon exchange with the environment. In particular, the sum rule~\eqref{eq:sum-rule} relates the inverse-square-weighted resistive response to the dc inductance of the coupler port, which, for a static coupler, the longitudinal channel samples and converts into the Kerr nonlinearity $\delta_0$ of Eq.~\eqref{eq:polaron-kerr}. If the resistive weight is concentrated in a narrow band of width $W$ centered on a frequency $\omega_c \gg W$, Eqs.~\eqref{eq:kappa2-nopump} and~\eqref{eq:polaron-integral} give approximately
\begin{equation}
    \frac{|\delta_0|}{\kappa_2}\;\gtrsim\;\frac{W}{\omega_c},
    \label{eq:kerr-bound}
\end{equation}
up to a numerical factor of order unity that depends on the line shape. The longitudinal shift $\delta_0$ is, however, not the only contribution to the Kerr nonlinearity, and the contribution $\delta_2$, set by the reactive response at the two-photon transition, can be used to cancel it by a small detuning of that transition (Sec.~\ref{sec:buffer-limit}), so that the bound sets the size of the shift to be compensated rather than a floor on the residual Kerr. Within this bound, broadband environments are unfavorable, since they introduce ``dead weight'' in the integral of Eq.~\eqref{eq:polaron-integral}, and the single-pole buffer is already close to optimal: additional poles improve the Kerr budget only through their bounded in-band gain, whereas they improve the rejection ratio $\kappa_1/\kappa_2$ by orders of magnitude. The gain to be expected from environment engineering thus lies in the latter. With a flux pump, finally, the longitudinal shift is set by the reactance at the pump frequency, Eq.~\eqref{eq:delta0-pump}, rather than by $\Lt$, and the bound does not apply.

Our work leaves several questions open for future investigation. Beyond the ideal comparison of Sec.~\ref{sec:buffer-limit}, a comparison at fixed footprint would determine how much of the improvement in $\kappa_1/\kappa_2$ survives once parasitic paths that bypass the filter and fabrication disorder, which detunes its resonators from one another, are included. The high-impedance regime of Sec.~\ref{sec:largeZ} also calls for a treatment beyond the Gaussian, unperturbed bath assumed here: the self-consistent harmonic approximation outlined in Sec.~\ref{sec:disc-bath} would capture the back-action of the coupler and of the memory on the environment precisely where the Debye--Waller factor becomes significant. In the large-cat regime, both the Markov condition, which requires the dissipative band to be broad compared with $\kappa_2|\alpha|^2$, and the expansion in the memory phase, $\phizpf|\alpha|\ll1$, tighten as $|\alpha|^2$ increases. The corresponding limits have been analyzed for buffer-based designs~\cite{chamberlandBuildingFaulttolerantQuantum2022}, but whether the mechanisms that limit large cats there have counterparts without a buffer remains open. With several memories [Sec.~\ref{sec:multi}], the same impedance matrix that mediates the CNOT interaction also sets the strength and spatial structure of correlated phase-flip noise, making the network design part of the error model. The shared network also offers a route to non-local connectivity: since the network-mediated CNOT gate of Sec.~\ref{sec:multi-gate} is carried by the mutual reactance, it remains to be explored whether network-mediated couplings can be made strong and clean enough to support long-range stabilizers, relaxing the local two-dimensional connectivity to which current LDPC-cat codes are restricted~\cite{ruizLDPCcatCodesLowoverhead2025}. Non-reciprocal networks offer, in principle, a further handle on the correlated errors of this gate: the gate is carried by the reactive part $[\mathbf Z_{\mathrm A}]_{tc}=([\mathbf Z]_{tc}-[\mathbf Z]_{ct}^*)/2\ii$ of the mutual impedance, which survives if one of the two transfer impedances vanishes, whereas the joint loss and the transfer from the control to the target are set by $[\mathbf Z]_{tc}$ alone. A network that transmits only from the target to the control at the meeting frequency would thus still implement the gate without these two channels, an option whose quantitative treatment calls for a cascaded description of the two memories. Finally, the framework can be read backwards: since the measured rates and shifts of a cat qubit sample $\Zt (\omega)$ at a discrete set of frequencies, sweeping the pump frequency turns a stabilized memory into an in-situ spectrometer of its own electromagnetic environment.

\begin{acknowledgments}
We thank Armelle C\'elarier, Anissa Jacob, Zaki Leghtas, Rapha\"el Lescanne, Mazyar Mirrahimi, Ulysse R\'eglade, Mathis Roussel, and Patrick Winkel for fruitful discussions throughout this project. We are especially grateful to Armelle C\'elarier and Rapha\"el Lescanne for their careful reading of the manuscript and their feedback. This work has been funded by the European Research Council (ERC) under the European Union's Horizon 2020 research and innovation program (grant agreement No.~101042304), by the French ANR-22-PETQ-0003 grant and by the ANR-22-PETQ-0006 grant under the `France 2030' plan.
\end{acknowledgments}

\appendix

\section{Impact of the junction capacitance}
\label{app:junction_capacitance}
Throughout the main text the coupler is treated as a purely inductive Josephson element. Restoring its capacitance $C_J$ has two effects: it renormalizes the mode capacitances, and hence the impedance $\Zt(\omega)$ that enters every rate, and it opens a direct capacitive channel between the memory and the bath. Neither alters the structure of the impedance formalism, and we treat them in turn.

\begin{figure}
    \centering
    \includegraphics[width= 0.33\textwidth]{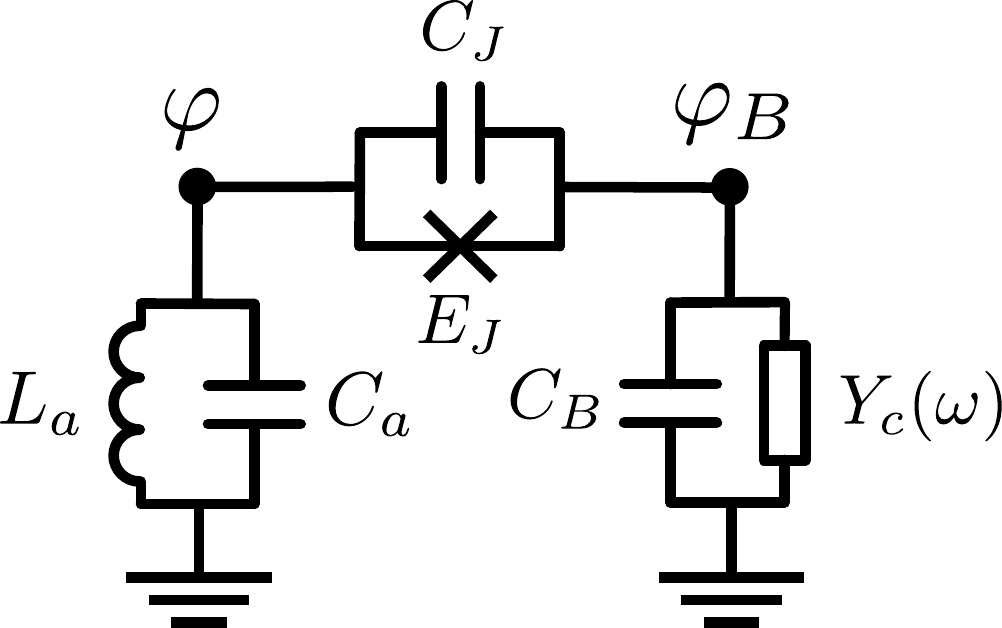}
    \caption{The circuit studied in Appendix~\ref{app:junction_capacitance}, where the junction capacitance $C_J$ and the capacitive shunt $C_B$ of the environment are made explicit. For the sake of conciseness, the external flux $\phi_{\rm ext}$ threading the loop is not represented.}
    \label{fig:capacitive_circuit}
\end{figure}
In practice, the impedance $\Zt$ of the main text always contains a capacitive shunt $C_B = \lim_{\omega\to \infty} \ii/[\omega \Zt(\omega)]$, which must be included to model the junction capacitance. As shown in Fig.~\ref{fig:capacitive_circuit}, we therefore model the environmental impedance as an admittance $Y_c(\omega)$ shunted by this capacitance, such that $1/\Zt(\omega) = -\ii\omega C_B + Y_c(\omega)$. The Lagrangian of this circuit can be written as 
\begin{equation}
    \mathcal{L}=\tfrac12\,\Phi_0^2\,\dot{\vec\varphi}^{\,\top}\mathbf{C}\,\dot{\vec\varphi} - \frac{\Phi_0^2}{2L_a} \varphi^2  - E_J \sin\left(\varphi - \varphi_B\right) + \mathcal{L}_{\rm bath}[\varphi_B]
\end{equation}
with $\Phi_0=\hbar/2e$ the reduced flux quantum, $\vec\varphi=(\varphi,\varphi_B)^\top$, and
\begin{equation}
    \mathbf{C}=\begin{pmatrix} C_a+C_J & -C_J\\[2pt] -C_J & C_B+C_J\end{pmatrix}.
    \label{eq:cap-matrix}
\end{equation}
The term $\mathcal{L}_{\rm bath}[\varphi_B]$ contains the Caldeira--Leggett modes of the bath corresponding to $Y_c$, which can be made to couple only to $\varphi_B$ and not to $\dot{\varphi}_B$~\cite{caldeiraQuantumTunnellingDissipative1983b}. The charging part of the Hamiltonian is $\tfrac12\,\hat{\vec q}^{\,\top}\mathbf{C}^{-1}\hat{\vec q}$ with
\begin{equation}
    \mathbf{C}^{-1}=\frac{1}{\det\mathbf{C}}\begin{pmatrix} C_B+C_J & C_J\\[2pt] C_J & C_a+C_J\end{pmatrix}.
    \label{eq:cap-inverse}
\end{equation}
The diagonal entries renormalize the two capacitances, $C_a\!\to\!\tilde C_a=\det\mathbf{C}/(C_B+C_J)$ and $C_B\!\to\!\tilde C_B=\det\mathbf{C}/(C_a+C_J)$ which can also be written as 
\begin{gather}
    \tilde C_a = C_a + \frac{1}{C_J^{-1} + C_B^{-1}}, \\
    \tilde C_B = C_B + \frac{1}{C_J^{-1} + C_a^{-1}},
\end{gather}
making it clear that the memory sees an extra capacitance shunting it corresponding to $C_J$ and $C_B$ in series. Similarly, the environment is shunted with an additional capacitance corresponding to $C_J$ and $C_a$ in series, so that the impedance seen from the coupler port becomes
\begin{equation}
    \tilde Z(\omega)=\left[-\ii\omega\tilde C_B+Y_c(\omega)\right]^{-1}.
    \label{eq:zt-cap}
\end{equation}
Every result of the main text carries over unchanged with $\tilde Z(\omega)$ in place of the bare $Z(\omega)$. The corrections are negligible when $C_J\ll C_a,C_B$ and matter only for a large junction capacitance.%

The off-diagonal entry of Eq.~\eqref{eq:cap-inverse} yields a charge--charge coupling,
\begin{equation}
    \hat H_C=\frac{C_J}{\det\mathbf{C}}\,\hat q_a \hat q_B .
    \label{eq:HC}
\end{equation}
Writing the memory charge as $\hat q_a=\ii\,(e/\phizpf)(\hat a^\dagger-\hat a)$, this is a linear coupling of the same type as the residual $\Delta\varphi\,E_J\,\hat\varphi\phib$ term of Eq.~\eqref{eq:pert-hint}, so that the argument of Sec.~\ref{sec:weak} applies verbatim and adds to the one-photon loss a contribution
\begin{equation}
\kappa_1^{(C)}=2\,\left(\frac{e C_J}{\hbar\phizpf\det\mathbf{C}}\right)^2\,\Re Q_q(\omega_a),
\end{equation}
where $Q_q$ is the one-sided transform of the bath charge correlator $\langle \hat q_B(\tau)\hat q_B(0)\rangle_B$. Since $\hat q_B=\Phi_0 \tilde C_B\,\dot{\hat{\varphi}}_B$, this correlator is obtained from Eq.~\eqref{eq:bath-correlator-finiteT} by two time derivatives, and its resistive part therefore samples the impedance with two extra powers of frequency,
\begin{equation}
    \Re Q_q(\omega)=\tilde C_B^{\,2}\,\hbar\omega\,\Re\tilde\Zt(\omega)\left[n_{\rm th}(\omega)+1\right],
    \label{eq:ReQq}
\end{equation}
in contrast with the $\Re\tilde\Zt(\omega)/\omega$ weighting of the flux channel in Eq.~\eqref{eq:ReQ}. Collecting the factors, the port capacitance cancels exactly, since $C_J\tilde C_B/\det\mathbf{C}=C_J/(C_a+C_J)$, and
\begin{equation}
    \kappa_1^{(C)}=\omega_a\frac{\pi}{\phizpf^2}\left(\frac{C_J}{C_a+C_J}\right)^2\frac{\Re\tilde\Zt(\omega_a)}{\RQ}\left[n_{\rm th}(\omega_a)+1\right].
    \label{eq:kappa1-cap}
\end{equation}
This capacitive channel is thus suppressed by $[C_J/(C_a+C_J)]^2\simeq(C_J/C_a)^2$ and is further reduced whenever the environment is engineered to be resistive only near the two-photon window $2\omega_a$ like for the inductive case treated in the main text. The design conclusion of reducing $\Re\tilde \Zt$ as much as possible at the memory frequency is therefore the same.

Equation~\eqref{eq:kappa1-cap} holds for the capacitive channel alone. When the residual inductive coupling $g_1$ of Eq.~\eqref{eq:g1g2} is also present, both couplings drive the same transition into the same bath field, since $\hat q_B\propto\dot{\hat\varphi}_B$, so that their amplitudes add rather than their rates. At the transition frequency, the capacitive term acts as a linear coupling $\hbar g_C(\hat a+\hat a^\dagger)\phib$ with
\begin{equation}
    g_C=\frac{\omega_aC_J}{2\phizpf(C_a+C_J)},
    \label{eq:gC}
\end{equation}
which reproduces Eq.~\eqref{eq:kappa1-cap} through Eq.~\eqref{eq:kappa1}, and the total one-photon loss rate reads
\begin{equation}
    \kappa_1=\frac{4\pi}{\omega_a}\frac{\Re\tilde\Zt(\omega_a)}{\RQ}\left[n_{\rm th}(\omega_a)+1\right]\left|g_1+g_C\right|^2.
    \label{eq:kappa1-combined}
\end{equation}
Since the effective displacement that sets $g_1$ can be tuned in sign and magnitude through the flux bias (Sec.~\ref{sec:model}), the two contributions can be made to cancel, $g_1=-g_C$, which turns the junction capacitance from a loss channel into a design knob: the bias then nulls the total one-photon coupling rather than its inductive part alone.%

\section{Limit of the Markov approximation}
\label{app:markov}

The derivations of the main text rest on the Born and Markov approximations. Here we identify the small parameter that controls the Markov step, express it through $\Zt$, and locate the channel where it fails.

To second order in the coupling $\hat H_{\rm int}=\hbar g\,\hat A\,\phib$, with $\hat A$ a memory operator, and before any Markov step, the reduced dynamics is time-nonlocal,
\begin{equation}
    \dot{\hat\rho}(t)=-g^2\!\int_0^t\!\dd\tau\,\Big\{C(\tau)\,\big[\hat A(t),\,\hat A(t-\tau)\,\hat\rho(t-\tau)\big]+{\rm h.c.}\Big\},
    \label{eq:born}
\end{equation}
with $C(\tau)=\langle\phib(\tau)\phib(0)\rangle_B$ the bath correlator of Eq.~\eqref{eq:bath-correlator-finiteT}, all operators being in the interaction picture. Decomposing $\hat A$ into eigenoperators of the free memory, $\hat A(t)=\sum_s \hat A_s\,\ee^{-\ii\omega_s t}$, the free rotation supplies a factor $\ee^{\ii\omega_s\tau}$ inside the time integral, so that every kernel integral is forced onto the one-sided transform of $C$ evaluated at a frequency $\omega_s$, i.e.\ onto $Q(\omega_s)$ of Eq.~\eqref{eq:q-def}. In the present scheme the sampled frequencies are $\omega_a$ (one-photon loss), $2\omega_a$ (two-photon loss and Kerr shift), $\omega=0$ (the longitudinal $\hat a^\dagger \hat a$ channel); under a pump, $\omega_p$, $2\omega_a\pm\omega_p$ and, through the residual one-photon coupling, $\omega_a\pm\omega_p$; and, for several memories, the sum and difference frequencies $\omega_{a,c}+\omega_{a,t}$ and $\Delta_{ct}$ of Sec.~\ref{sec:multi-participation}. Setting $\hat\rho(t-\tau)\to\hat\rho(t)$ and $t\to\infty$ is the Markov step, which yields the Lindblad generator whose coefficients are the $\Re Q$ and $\Im Q$ of the main text.

The leading correction is the next term of the retardation expansion. In the interaction picture the only slow dependence left in $\hat\rho(t-\tau)$ is due to the coupling to the bath, $\hat\rho(t-\tau)=\hat\rho(t)-\tau\,\dot{\hat\rho}(t)+\dots$, with $\dot{\hat\rho}$ itself of order $g^2|Q|$ times the squared matrix elements of $\hat A$ in the states explored by the memory. Using $\tau\,\ee^{\ii\omega\tau}=-\ii\,\partial_\omega\ee^{\ii\omega\tau}$,
\begin{equation}
    \int_0^\infty\!\dd\tau\;\tau\,C(\tau)\,\ee^{\ii\omega\tau}=-\ii\,Q'(\omega),
    \label{eq:first-moment}
\end{equation}
so the correction is generated by the same bilinear form as the leading term, with $Q(\omega_s)$ replaced by $Q'(\omega_s)$. Their ratio, with $g^2$ traded for the induced rate through $\kappa=2g^2\Re Q\simeq2g^2|Q|$, gives the validity condition
\begin{equation}
    2g^2\,|Q'(\omega_s)|\ll1
    \quad\Longleftrightarrow\quad
    \kappa\,\tau_{\rm corr}(\omega_s)\ll1,
    \label{eq:markov-criterion}
\end{equation}
where
\begin{equation}
    \tau_{\rm corr}(\omega)=\left|\frac{Q'(\omega)}{Q(\omega)}\right|=\left|\partial_\omega\ln Q(\omega)\right|
    \label{eq:tau-mem}
\end{equation}
is the mean delay of the part of the kernel that the transition at $\omega$ actually samples. Equation~\eqref{eq:markov-criterion} is simply the requirement that each induced rate be slow compared with the correlation time of the environment at the frequency it probes. When rates and shifts are comparable the scale of $\dot{\hat\rho}$ is set by the full rate-plus-shift budget of the channel, so that a dominant Lamb shift can tighten the bound. The derivation does not rely on the linearity of the bath operator coupled to the memory: in the high-impedance regime of Sec.~\ref{sec:largeZ}, the same criterion holds with $Q$ replaced by the nonlinear correlators $Q_{\rm cos}$ and $Q_{\rm sin}$ of Eqs.~\eqref{eq:Qcos}--\eqref{eq:Qsin}. Only the expression of $Q'$ through $\Zt$, derived below, is specific to the linear coupling.

As a check, an environment composed of a single underdamped buffer mode of frequency $\omega_b$, linewidth $\kappa_b$, and zero-point phase fluctuation $\varphi_{b}$ gives, at $T=0$, $Q(\omega)=\varphi_b^2/[\kappa_b/2-\ii(\omega-\omega_b)]$ and hence $\tau_{\rm corr}(\omega_b)=2/\kappa_b$. With the corresponding on-resonance rate $\kappa=4g^2\varphi_b^2/\kappa_b$, Eq.~\eqref{eq:markov-criterion} yields $g\varphi_b\ll\kappa_b/2\sqrt2$. For the two-photon channel, $\hat A=\hat a^2$, the matrix elements near a cat of amplitude $\alpha$ follow from $\hat a^2-\alpha^2\simeq2\alpha\,\delta\hat a$, which enhances the relevant rate by $|\alpha|^2$ and turns this condition into $\kappa_2|\alpha|^2\ll\kappa_b$, up to a numerical factor. This is the expected adiabatic-elimination condition $|g_2^{\rm buf}\alpha|\ll\kappa_b$ of the buffer~\cite{chamberlandBuildingFaulttolerantQuantum2022}. The Markov approximation of the present formulation is thus the buffer-free statement of buffer adiabaticity. Its failure signals a buffer that cannot be eliminated and must be reinstated explicitly.

The correlation time can be read directly off the impedance, without ever constructing the kernel. At zero temperature the correlator yields the exact decomposition
\begin{equation}
    Q(\omega)=\frac{2\pi}{\RQ}\frac{\Zt(\omega)}{\omega}+\ii\,\xi(\omega),
    \label{eq:Q-Zt}
\end{equation}
whose first term is the causal response of the environment and whose residual $\xi(\omega)>0$ collects the counter-rotating part of the spectrum,
\begin{equation}
    \xi(\omega) = 2\int_0^{+\infty} \frac{\Re \Zt(\nu)}{\RQ} \frac{\dd \nu}{\nu(\nu+\omega)}
\end{equation}
is a smooth, slowly varying function of $\omega$. Its derivative is negligible against that of the resonant term, so that
\begin{equation}
    Q'(\omega)\simeq\frac{2\pi}{\RQ}\,\partial_\omega\!\left[\frac{\Zt(\omega)}{\omega}\right]
    \label{eq:Qprime-Zt}
\end{equation}
and $\tau_{\rm corr}$ of Eq.~\eqref{eq:tau-mem} follows from the frequency dependence of the measured $\Zt$.

The neglected $\xi'(\omega)$ becomes comparable to the retained term only where $\Zt$ is smooth, i.e.\ broadband. There, however, $\tau_{\rm corr}\to0$ and Eq.~\eqref{eq:markov-criterion} holds in most cases, whereas wherever $\kappa\tau_{\rm corr}$ approaches unity the environment has a sharp spectral feature and the approximation in Eq.~\eqref{eq:Qprime-Zt} is more accurate.

The one channel that escapes this analysis is the longitudinal block at $\omega=0$. Its frequency vanishes, so there is no finite transition frequency to provide a scale separation, and although the induced shift is finite---$\Im Q(0)=-\pi\Lt/\RQ$ by the sum rule~\eqref{eq:sum-rule}---the slope $\xi'(0)$ of the counter-rotating residual of Eq.~\eqref{eq:Q-Zt} is infrared divergent at $T=0$, even with the inductive suppression $\Re\Zt\simeq\omega^2\Lt^2/R$. The constant-rate Markov expansion therefore fails for the $\hat a^\dagger \hat a\,\phib$ channel at zero temperature. This is the formal reason it is treated by the polaron transform of Appendix~\ref{app:polaron}, whose number-conditioned displacement resums the full kernel of the environment. At finite temperature the infrared behavior is regularized: for $\Re\Zt\propto\omega^2$, the thermal factor produces the linear long-time growth of $\Gamma(t)$ derived below Eq.~\eqref{eq:polaron-kappaphi}, and the exact time-dependent rate~\eqref{eq:polaron-kappaphi-t} approaches the constant $\kappa_\varphi$ of Eq.~\eqref{eq:kappaphi-classical}. A Markovian Lindblad description is then justified when this transient is short compared with the induced memory dynamics, rather than merely by the fact that $T$ is nonzero.

Finally, Eq.~\eqref{eq:markov-criterion} is independent of, and complementary to, the secular approximation, which instead requires every sampled pair to be either exactly degenerate or separated by $|\omega_s-\omega_{s'}|\gg\kappa$. The two fail in different places: the retardation criterion at sharp spectral features, secularity at near-degenerate frequencies. The $\omega=0$ block and the degenerate multi-memory configurations of Sec.~\ref{sec:multi} are exactly degenerate, and are therefore compatible with a secular treatment provided the full degenerate block is retained, as in the collective jump operators of Appendix~\ref{app:degenerate}. What fails for the $\omega=0$ block is the Markov step, which is why it calls for the non-perturbative polaron treatment rather than a refinement of the Lindblad coefficients.

\section{Polaron transform for the zero-frequency coupling}
\label{app:polaron}

Taken alone, the zero-frequency channel of Sec.~\ref{sec:weak} can be solved exactly. Keeping only the longitudinal term of Eq.~\eqref{eq:interaction-picture-g1g2},
\begin{equation}
    \hat H_z=2\hbar g_2\,\hat n\,\phib,
    \qquad \hat n\equiv \hat a^\dagger \hat a,
    \label{eq:longitudinal}
\end{equation}
we have $[\hat H_0+\hat H_z,\hat n]=0$. The photon number is therefore conserved by this channel: the environment cannot induce transitions between number states, but it evolves differently depending on the value of the conserved photon number. This is the origin of pure dephasing. Represent the environment by its normal modes,
\begin{equation}
    \hat H_B=\sum_k\hbar\omega_k\,\hat b_k^\dagger \hat b_k,
    \qquad
    \phib=\sum_k\lambda_k\left(\hat b_k+\hat b_k^\dagger\right),
    \label{eq:bath-modes}
\end{equation}
with couplings fixed by the correlator~\eqref{eq:bath-correlator-finiteT}. At $T=0$,
$\langle\phib(\tau)\phib(0)\rangle_B=\sum_k\lambda_k^2\ee^{-\ii\omega_k\tau}$, so that on a frequency grid of spacing $\Delta\omega$,
\begin{equation}
    \lambda_k^2=\frac{2\,\Re\Zt(\omega_k)}{\RQ\,\omega_k}\,\Delta\omega.
    \label{eq:lambda-k}
\end{equation}

Because $\hat n$ is conserved, the longitudinal Hamiltonian is diagonalized by a photon-number-conditioned displacement~\cite{mahanManyParticlePhysics1990},
\begin{equation}
    \hat U=\exp\!\left[-\,\hat n\sum_k\frac{2g_2\lambda_k}{\omega_k}
    \left(\hat b_k^\dagger-\hat b_k\right)\right].
    \label{eq:polaron-U}
\end{equation}
It shifts each bath mode to the equilibrium position appropriate to the photon number,
$\hat U^\dagger \hat b_k \hat U=\hat b_k-2g_2\lambda_k\hat n/\omega_k$, and cancels the linear coupling exactly. The transformed Hamiltonian is
\begin{equation}
    \hat U^\dagger\!\left(\hat H_0+\hat H_B+\hat H_z\right)\hat U
    =\hat H_0+\hat H_B-4\hbar g_2^2
    \left(\sum_k\frac{\lambda_k^2}{\omega_k}\right)\hat n^2.
    \label{eq:polaron-diag}
\end{equation}
Thus the longitudinal coupling produces the reorganization shift
$\hbar\delta_0\hat n^2$, with
$\delta_0=-4g_2^2\sum_k\lambda_k^2/\omega_k$. Taking the continuum limit with Eq.~\eqref{eq:lambda-k} gives
\begin{equation}
    \delta_0=-\frac{8g_2^2}{\RQ}\int_0^\infty
    \frac{\dd\omega}{\omega^2}\,\Re\Zt(\omega),
    \label{eq:polaron-app-integral}
\end{equation}
which is Eq.~\eqref{eq:polaron-integral}. The sum rule~\eqref{eq:sum-rule} then gives the closed form
$\delta_0=-4\pi g_2^2\Lt/\RQ$ of Eq.~\eqref{eq:polaron-kerr}.

The same construction gives the dephasing without a Markov approximation. Let $|n\rangle$ denote a photon-number memory eigenstate. Since the total Hamiltonian does not mix different values of $n$, its evolution is block diagonal in the number basis,
\begin{equation}
    \ee^{-\ii(\hat H_0+\hat H_B+\hat H_z)t/\hbar}
    =\sum_n \ee^{-\ii E_n t/\hbar}|n\rangle\langle n|\otimes \hat V_n(t),
    \label{eq:conditional-total-evolution}
\end{equation}
where $\hat V_n(t)=\prod_k \hat V_{n,k}(t)$ is the bath evolution conditioned on finding $n$ photons in the memory. For a given bath mode $k$ this conditional evolution is generated by the forced-oscillator Hamiltonian
\begin{equation}
    \hat H_{n,k}=\hbar\omega_k \hat b_k^\dagger \hat b_k
    +2\hbar g_2 n\lambda_k\left(\hat b_k+\hat b_k^\dagger\right).
    \label{eq:conditional-bath-hamiltonian}
\end{equation}
Defining
\begin{equation}
    \eta_k=\frac{2g_2\lambda_k}{\omega_k},
\end{equation}
we may complete the square as
\begin{equation}
    \hat H_{n,k}=\hbar\omega_k
    \left(\hat b_k^\dagger+n\eta_k\right)
    \left(\hat b_k+n\eta_k\right)
    -\hbar\omega_k n^2\eta_k^2.
    \label{eq:conditional-complete-square}
\end{equation}
The first term describes free rotation around an equilibrium point displaced by $-n\eta_k$ in phase space, while the second is the number-dependent reorganization energy already found above. Using standard displacement-operator identities, the corresponding evolution can be written
\begin{equation}
    \hat V_{n,k}(t)=
    \ee^{\ii n^2\eta_k^2(\omega_k t-\sin\omega_k t)}
    \hat D_k\!\left[n\eta_k(\ee^{-\ii\omega_k t}-1)\right]
    \ee^{-\ii\omega_k t \hat b_k^\dagger \hat b_k},
    \label{eq:conditional-bath-evolution}
\end{equation}
where $\hat D_k(\alpha)=\exp(\alpha \hat b_k^\dagger-\alpha^*\hat b_k)$. Equation~\eqref{eq:conditional-bath-evolution} makes the dephasing mechanism explicit. A component $|n\rangle$ of the memory drives each bath mode along an $n$-dependent trajectory in phase space. Therefore an off-diagonal memory element $|n\rangle\langle m|$ is accompanied by two different bath histories, and its magnitude is reduced by the overlap between the corresponding bath states. Their relative phase gives the time-dependent coherent shift~\cite{dollConundrumDerivingExact2008}.

For an initially factorized state $\hat\rho(0)=\hat\rho_S(0)\otimes\hat\rho_B$, with the bath in thermal equilibrium, the reduced coherence is consequently
\begin{multline}
    \rho_{nm}(t)=\rho_{nm}(0)\,
    \ee^{-\ii(E_n-E_m)t/\hbar}\\
    \times\prod_k \Tr_B\!\left[\hat V_{n,k}(t)\hat\rho_{B,k}\hat V_{m,k}^\dagger(t)\right].
    \label{eq:conditional-coherence-trace}
\end{multline}
The thermal average of a displacement is
\begin{equation}
    \Tr\!\left[\hat\rho_{B,k}\hat D_k(\alpha)\right]
    =\exp\!\left[-\frac{|\alpha|^2}{2}
    \coth\!\left(\frac{\hbar\omega_k}{2k_BT}\right)\right].
    \label{eq:thermal-displacement-average}
\end{equation}
Applying this to Eq.~\eqref{eq:conditional-coherence-trace} gives
\begin{equation}
    \rho_{nm}(t)=\rho_{nm}(0)\,
    \ee^{-\ii(E_n-E_m)t/\hbar}
    \ee^{\ii(n^2-m^2)\Theta(t)}
    \ee^{-(n-m)^2\Gamma(t)},
    \label{eq:polaron-coherence}
\end{equation}
with
\begin{align}
    \Gamma(t)&=4g_2^2\sum_k\frac{\lambda_k^2}{\omega_k^2}
    \left(1-\cos\omega_k t\right)
    \coth\!\left(\frac{\hbar\omega_k}{2k_BT}\right),
    \label{eq:polaron-Gamma-sum}\\
    \Theta(t)&=4g_2^2\sum_k\frac{\lambda_k^2}{\omega_k^2}
    \left(\omega_k t-\sin\omega_k t\right).
    \label{eq:polaron-Theta-sum}
\end{align}
In the continuum limit,
\begin{align}
    \Gamma(t)&=8g_2^2\int_0^\infty \frac{\dd\omega}{\omega^3}\,
    \frac{\Re\Zt(\omega)}{\RQ}
    \left(1-\cos\omega t\right)
    \coth\!\left(\frac{\hbar\omega}{2k_BT}\right),
    \label{eq:polaron-Gamma}\\
    \Theta(t)&=8g_2^2\int_0^\infty \frac{\dd\omega}{\omega^3}\,
    \frac{\Re\Zt(\omega)}{\RQ}
    \left(\omega t-\sin\omega t\right).
    \label{eq:polaron-Theta}
\end{align}
Equation~\eqref{eq:polaron-Gamma} is the exact dephasing function of the longitudinal channel. When a long-time constant-rate limit exists, it may be matched to the Lindblad term $\kappa_\varphi\D[\hat n]\hat\rho$ with
$\kappa_\varphi=\lim_{t\to\infty}2\dot\Gamma(t)$, namely
\begin{equation}
    \kappa_\varphi=
    \frac{16g_2^2}{\RQ}\lim_{t\to\infty}
    \int_0^\infty\dd\omega\,
    \frac{\Re\Zt(\omega)}{\omega^2}
    \sin(\omega t)
    \coth\!\left(\frac{\hbar\omega}{2k_BT}\right).
    \label{eq:polaron-kappaphi-longtime}
\end{equation}
Writing the integrand as $F(\omega)\sin(\omega t)/\omega$,  the Dirichlet integral gives
$\lim_{t\to\infty}\int_0^\infty F(\omega)\sin(\omega t)\dd\omega/\omega=\pi F(0)/2$ whenever $F$ is regular at the origin. Therefore
\begin{equation}
    \kappa_\varphi=
    \frac{8\pi g_2^2}{\RQ}
    \lim_{\omega\to0}\frac{\Re\Zt(\omega)}{\omega}
    \coth\!\left(\frac{\hbar\omega}{2k_BT}\right),
    \label{eq:polaron-kappaphi}
\end{equation}
which reproduces Eq.~\eqref{eq:kappaphi-nopump}. For $\Re\Zt(\omega)\simeq A\omega^2$ and $T>0$,
\begin{equation}
    \Gamma(t)\simeq
    \frac{16g_2^2Ak_BT}{\hbar\RQ}
    \int_0^\infty\dd\omega\,\frac{1-\cos\omega t}{\omega^2}
    =\frac{8\pi g_2^2Ak_BT}{\hbar\RQ}\,t,
\end{equation}
so that $\kappa_\varphi=16\pi g_2^2Ak_BT/(\hbar\RQ)$, as in Eq.~\eqref{eq:kappaphi-classical}. At $T=0$, instead, $\Gamma(t)\propto\ln t$ for the same low-frequency impedance, so the coherence decays algebraically and no nonzero constant dephasing rate captures the exact asymptotic dynamics.

Finally, the exact result can be rewritten as a time-local master equation~\cite{dollConundrumDerivingExact2008}. Differentiating Eq.~\eqref{eq:polaron-coherence} and using
\begin{equation}
    [\hat n^2,\hat\rho]_{nm}=(n^2-m^2)\rho_{nm},
\end{equation}
and 
\begin{equation}
    \D[\hat n]\rho_{nm}=-\frac{(n-m)^2}{2}\rho_{nm},
\end{equation}
one obtains
\begin{equation}
    \dot{\hat\rho}=-\frac{\ii}{\hbar}
    [\hat H_0+\hbar\delta_0(t)\hat n^2,\hat\rho]
    +\kappa_\varphi(t)\D[\hat n]\hat\rho,
    \label{eq:polaron-time-local}
\end{equation}
where $\delta_0(t)=-\dot\Theta(t)$ and $\kappa_\varphi(t)=2\dot\Gamma(t)$, meaning
\begin{align}
    \delta_0(t)&=-\frac{8g_2^2}{\RQ}\int_0^\infty\dd\omega\,
    \frac{\Re\Zt(\omega)}{\omega^2}
    \left[1-\cos(\omega t)\right],
    \label{eq:polaron-delta-t}\\[5pt]
    \kappa_\varphi(t)&=\frac{16g_2^2}{\RQ}\int_0^\infty\dd\omega\,
    \frac{\Re\Zt(\omega)}{\omega^2}
    \sin(\omega t)
    \coth\!\left(\frac{\hbar\omega}{2k_BT}\right).
    \label{eq:polaron-kappaphi-t}
\end{align}
No Markov approximation is involved in Eq.~\eqref{eq:polaron-time-local}: the time dependence of $\delta_0(t)$ and $\kappa_\varphi(t)$ retains the full correlation history of the bath. When their transient variation is fast compared with the induced memory dynamics, $\delta_0(t)\to\delta_0$ of Eq.~\eqref{eq:polaron-app-integral} and, at finite temperature, $\kappa_\varphi(t)\to\kappa_\varphi$ of Eq.~\eqref{eq:polaron-kappaphi}, recovering the constant-coefficient Lindblad description used in the main text.

The solution is exact in a precise sense: for the longitudinal channel taken alone, linear in a Gaussian bath that starts in thermal equilibrium and uncorrelated with the memory, it holds to all orders in $g_2$ and without Born or Markov approximation. It does not extend to the transverse channels of Eq.~\eqref{eq:interaction-picture-g1g2}, which do not commute with $\hat n$. The displacement of Eq.~\eqref{eq:polaron-U} dresses them, $\hat U^\dagger\hat a\hat U=\hat a\,\ee^{-\hat A}$ with $\hat A=\sum_k(2g_2\lambda_k/\omega_k)(\hat b_k^\dagger-\hat b_k)$, and treating them in the Born--Markov approximation alongside the exact longitudinal solution, as in the main text, neglects this dressing, which is of higher order in $g_2$. Nor does the solution extend to the high-impedance regime of Sec.~\ref{sec:largeZ}, where the longitudinal coupling involves $\sin\phib$ rather than $\phib$ and is no longer linear in the bath.

\section{Numerical checks}
\label{app:numerics}
The results of the main text rest on the elimination of the environment within the Born--Markov and secular approximations. We test this elimination on models in which the environment is kept explicitly, as a few modes, so that the full dynamics of the memory and of these modes can be computed and compared with the predictions of the master equation~\eqref{eq:master-no-pump}. We test three of its ingredients: the two-photon rate and its Kerr shift, the confinement of a cat up to the onset of non-Markovian behavior, and the Lamb shifts including the counter-rotating terms.

\begin{figure*}[t]
    \centering
    \includegraphics[width=0.9\textwidth]{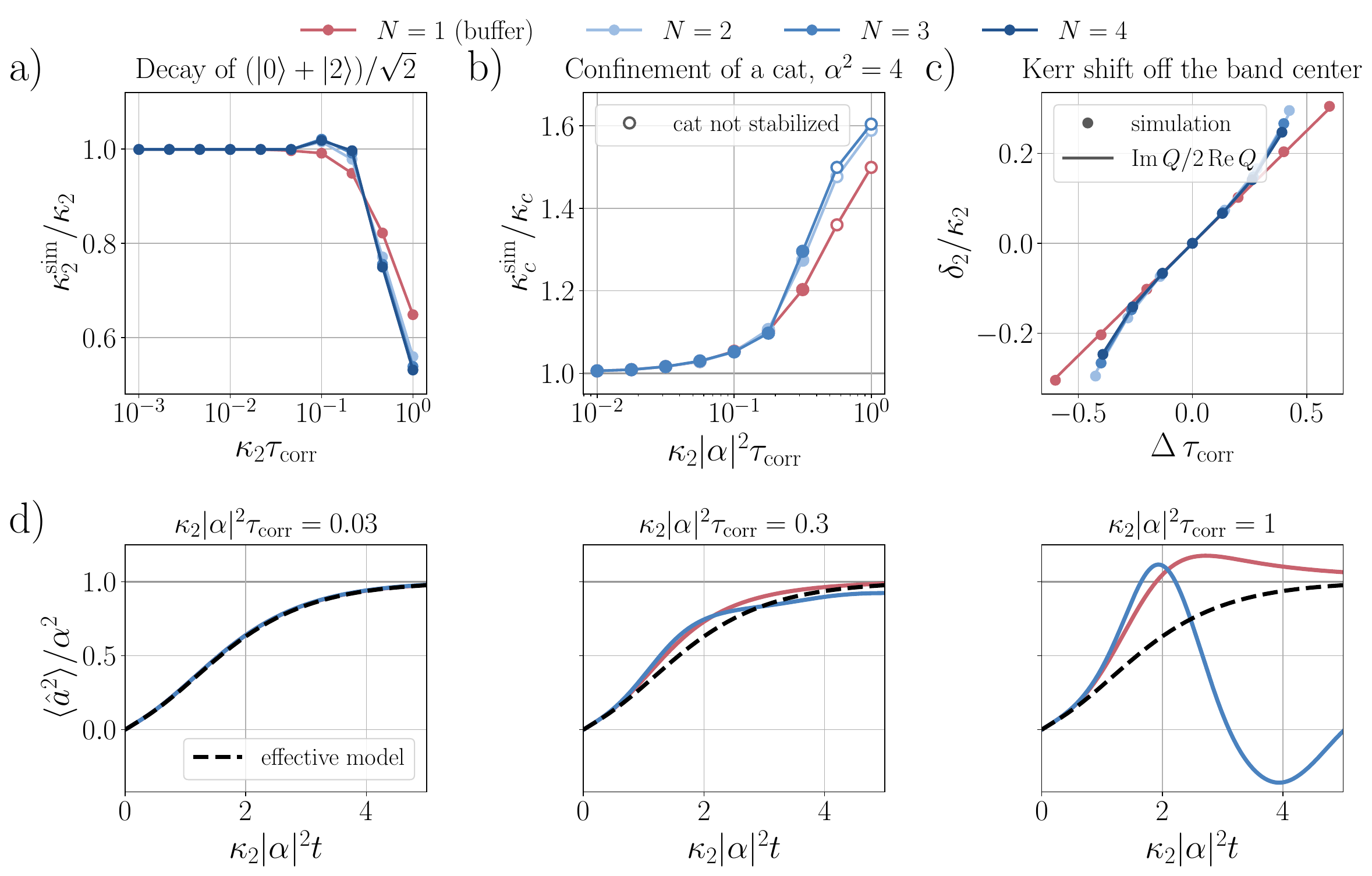}
    \caption{Explicit-mode simulations, for the buffer ($N=1$) and Butterworth filters ($N\geq2$) with the same correlation time $\tau_{\rm corr}=2/\kappa_b$ and the same $\langle\phib^2\rangle_B$, with $\varphi_b=0.1$. a) Decay of the coherence $\rho_{20}$ of $(\lvert0\rangle+\lvert2\rangle)/\sqrt2$: simulated rate $\kappa_2^{\rm sim}=1/t_{1/e}$, with $t_{1/e}$ the time over which $|\rho_{20}|$ falls by a factor $\ee$, relative to the prediction $\kappa_2=2g_2^2\Re Q(2\omega_a)$ of Eq.~\eqref{eq:kappa2-nopump} at the band center, against $\kappa_2\tau_{\rm corr}$. b) Confinement of a cat of $\alpha^2=4$ from the vacuum: confinement rate $1/t_c$, with $t_c$ the time at which $|\langle\hat a^2\rangle-\alpha^2|$ falls to $\alpha^2/\ee$, in the simulation ($\kappa_c^{\rm sim}$) relative to that of the effective dissipator $\kappa_2\D[\hat a^2-\alpha^2]$ of Eq.~\eqref{eq:app-effective} ($\kappa_c$), against $\kappa_2|\alpha|^2\tau_{\rm corr}$. The cat is counted as not stabilized when $\langle\hat a^2\rangle$ at $t=3.5/\kappa_2|\alpha|^2$ departs from that of the effective model by more than $10\%$. In a) and b), a ratio above $1$ means a faster dynamics than predicted. c) Kerr shift per unit rate against the detuning $\Delta=2\omega_a-\omega_b$ of the transition from the band center, at $\kappa_2\tau_{\rm corr}=0.01$. d) $\langle\hat a^2\rangle/\alpha^2$ during the confinement of b), for the buffer and the three-pole filter, at three values of $\kappa_2|\alpha|^2\tau_{\rm corr}$. In units of $1/\kappa_2|\alpha|^2$, the effective model (dashed) gives the same curve at every value.}
    \label{fig:validation}
\end{figure*}

\subsection{Explicit-mode model}
The environment is either the buffer ($N=1$) or the $N$-pole Butterworth filter of Sec.~\ref{sec:buffer-limit}, written as a chain of $N$ resonators $\hat b_1,\dots,\hat b_N$ tuned to $\omega_b$. The coupler is attached to the first resonator, whose phase $\phib=\varphi_b(\hat b_1+\hat b_1^\dagger)$ it probes, and the transmission line damps the last one. In the frame rotating at $\omega_a$ for the memory and at $2\omega_a=\omega_b+\Delta$ for the resonators, we keep the resonant part of the two-photon coupling of Eq.~\eqref{eq:interaction-picture-g1g2} and add a two-photon drive, which gives the Hamiltonian
\begin{multline}
    \hat H/\hbar=\frac{\epsilon_2}{\hbar}\hat a^2+\frac{\epsilon_2^*}{\hbar}\hat a^{\dagger2}+g_2\varphi_b\left(\hat a^2\hat b_1^\dagger+\hat a^{\dagger2}\hat b_1\right)\\
    -\Delta\sum_{k=1}^{N}\hat b_k^\dagger\hat b_k+\sum_{k=1}^{N-1}J_k\left(\hat b_k^\dagger\hat b_{k+1}+\hat b_{k+1}^\dagger\hat b_k\right)
    \label{eq:app-explicit-H}
\end{multline}
and the master equation of the memory and the resonators,
\begin{equation}
    \dot{\hat\rho}=-\frac{\ii}{\hbar}\left[\hat H,\hat\rho\right]+\kappa_N\D[\hat b_N]\hat\rho.
    \label{eq:app-explicit-me}
\end{equation}
The couplings $J_k=W/(2\sqrt{\gamma_k\gamma_{k+1}})$ and the damping $\kappa_N=W/(\gamma_N\gamma_{N+1})$ follow from the element values $\gamma_1,\dots,\gamma_{N+1}$ of the singly terminated Butterworth prototype (the $g$ values of filter tables, renamed here to avoid confusion with the couplings $g_1$ and $g_2$), obtained by expanding the impedance of the low-pass prototype in continued fraction, for instance $(\gamma_1,\gamma_2,\gamma_3)=(\sqrt2,1/\sqrt2,1)$ for $N=2$. Since the chain is linear, its port correlator follows from its response. In the frame rotating at $\omega_b$, the Heisenberg equations of the chain alone read $\ii\dot{\hat b}_k=\sum_lM_{kl}\hat b_l$ up to noise terms, with $\mathbf M$ the tridiagonal matrix whose off-diagonal elements are the couplings $J_k$ and whose only nonzero diagonal element is the damping $-\ii\kappa_N/2$ of the last resonator. The response of $\hat b_1$ to a drive detuned by $\Delta$ from $\omega_b$ is $[(\Delta-\mathbf M)^{-1}]_{11}$, and the fluctuation--dissipation relation gives the port correlator $Q(\omega_b+\Delta)=\ii\varphi_b^2[(\Delta-\mathbf M)^{-1}]_{11}$, which reproduces the line shape of Eq.~\eqref{eq:butterworth} to numerical precision. With the zero-point phase $\varphi_b$ of the buffer on the first resonator, it also reproduces the gain of Eq.~\eqref{eq:butterworth-gain}: at equal correlation time and equal phase fluctuations, the first resonator of the filter is the buffer itself. For $N=1$, the model reduces to the usual buffer, with $\kappa_N=\kappa_b$. The two-photon drive is that of Eq.~\eqref{eq:eps2}: a drive of the environment at $2\omega_a$ displaces the linear chain, and absorbing this displacement leaves the term $\epsilon_2\hat a^2+{\rm h.c.}$ on the memory. We use units where $\kappa_b=1$, take $\varphi_b=0.1$, and design every filter for the correlation time $\tau_{\rm corr}=2/\kappa_b$ of the buffer, Eq.~\eqref{eq:band-width}.

Within the Born--Markov approximation, Sec.~\ref{sec:weak} reduces Eq.~\eqref{eq:app-explicit-me} to the master equation of the memory alone,
\begin{equation}
    \dot{\hat\rho}=-\frac{\ii}{\hbar}\left[\epsilon_2\hat a^2+\epsilon_2^*\hat a^{\dagger2}+\hbar\delta_2\hat a^{\dagger2}\hat a^2,\hat\rho\right]+\kappa_2\D[\hat a^2]\hat\rho,
    \label{eq:app-effective}
\end{equation}
with $\kappa_2=2g_2^2\Re Q(2\omega_a)$ and $\delta_2=g_2^2\Im Q(2\omega_a)$, the resonant part of Eq.~\eqref{eq:delta2}. The two checks below integrate Eqs.~\eqref{eq:app-explicit-me} and~\eqref{eq:app-effective} numerically from the same initial state and compare the resulting dynamics of the memory.

\subsection{Two-photon rate and Kerr shift}
Without drive, $\epsilon_2=0$, the memory starts in $(\lvert0\rangle+\lvert2\rangle)/\sqrt2$ and the resonators in their vacuum. The state $\lvert2\rangle$ decays into $\lvert0\rangle$ by emitting a photon into the chain, while $\lvert0\rangle$ is stationary. Equation~\eqref{eq:app-effective} then predicts that the coherence between them decays and rotates as
\begin{equation}
    \rho_{20}(t)=\rho_{20}(0)\,\ee^{-(\kappa_2+2\ii\delta_2)t},
    \label{eq:app-coherence}
\end{equation}
since $\lvert2\rangle$ decays at the rate $2\kappa_2$ and is shifted by $2\delta_2$. Its decay thus measures the two-photon rate, and its rotation the Kerr shift. In the explicit model, the coupling only connects $\lvert2\rangle\otimes\lvert{\rm vac}\rangle$ to the states $\lvert0\rangle\otimes\hat b_k^\dagger\lvert{\rm vac}\rangle$ with one photon in the chain, so that three Fock states of the memory and two levels per resonator describe Eq.~\eqref{eq:app-explicit-me} exactly. The counter-rotating part of $\delta_2$, absent from this rotating-wave model, is tested in Appendix~\ref{app:numerics-lamb}.

At the band center [Fig.~\ref{fig:validation}(a)], the decay follows the Markov rate as long as $\kappa_2\tau_{\rm corr}\lesssim0.1$, identically for the buffer and the filters, its asymptotic rate exceeding $\kappa_2$ by a relative amount close to $\kappa_2\tau_{\rm corr}$, as estimated in Appendix~\ref{app:markov}. Beyond, the decay becomes non-exponential and slower than predicted, slightly more so for the filters: at $\kappa_2\tau_{\rm corr}=1$, the coherence takes $1.5/\kappa_2$ to decay by a factor $\ee$ for the buffer, and $1.9/\kappa_2$ for $N=4$. Off the band center [Fig.~\ref{fig:validation}(c)], the simulated Kerr shift follows $\Im Q/2\Re Q$ to within $0.007\,\kappa_2$, and thus $\delta_2\simeq\kappa_2\Delta\tau_{\rm corr}/2$ near the center, as stated in Sec.~\ref{sec:buffer-limit}.

\subsection{Cat confinement}
With the drive $\epsilon_2=-\ii\hbar\kappa_2\alpha^2/2$ and at the band center, $\Delta=0$, Eq.~\eqref{eq:app-effective} reduces to $\dot{\hat\rho}=\kappa_2\D[\hat a^2-\alpha^2]\hat\rho$, whose steady states are the cats of amplitude $\pm\alpha$. We take $\alpha^2=4$ and start from the vacuum, which evolves into the even cat, $\langle\hat a^2\rangle$ approaching $\alpha^2$ within a time of order $1/\kappa_2|\alpha|^2$. Near the cat manifold, $\hat a^2-\alpha^2\simeq2\alpha\,\delta\hat a$, so that the rate that the Markov condition compares with the correlation time is enhanced by $|\alpha|^2$ (Appendix~\ref{app:markov}), and the relevant parameter is $\kappa_2|\alpha|^2\tau_{\rm corr}$. We integrate Eq.~\eqref{eq:app-explicit-me} from the vacuum, with the memory truncated at $20$ to $24$ photons and five or six levels per resonator for $N\leq2$. For $N=3$, to keep the computation tractable, we keep only the even states of the memory, which it never leaves since every term of Eq.~\eqref{eq:app-explicit-H} changes its photon number by $0$ or $2$, and truncate the chain at $5$, $4$, and $3$ levels ($6$, $5$, and $4$ at strong coupling), the results changing by less than $0.3\%$ when these truncations are raised. We compare the confinement rate $\kappa_c^{\rm sim}=1/t_c$ of the simulation, with $t_c$ the time at which $|\langle\hat a^2\rangle-\alpha^2|$ falls to $\alpha^2/\ee$, with the rate $\kappa_c$ given in the same way by Eq.~\eqref{eq:app-effective} [Fig.~\ref{fig:validation}(b)].

The effective description holds as long as $\kappa_2|\alpha|^2\tau_{\rm corr}\lesssim0.1$, $\kappa_c^{\rm sim}$ exceeding $\kappa_c$ by a relative amount of about $\kappa_2|\alpha|^2\tau_{\rm corr}/2$, identically for the buffer and the two- and three-pole filters. Beyond, the filters depart from it first, slightly more so with three poles than with two, and for $\kappa_2|\alpha|^2\tau_{\rm corr}\gtrsim0.5$ the state reached by either environment departs from that of the effective model, the memory holding more photons. At $\kappa_2|\alpha|^2\tau_{\rm corr}=1$, $\langle\hat a^2\rangle$ overshoots $\alpha^2$ with the buffer and oscillates with the three-pole filter [Fig.~\ref{fig:validation}(d)].

\subsection{Lamb shifts}
\label{app:numerics-lamb}
The Lamb shifts of Eq.~\eqref{eq:H-LS} include counter-rotating contributions, such as $\delta_K$, which the rotating-wave model above leaves out. To test them, we couple the memory to lossless modes of frequencies $\omega_k$ through the interaction of Eq.~\eqref{eq:interaction-picture-g1g2}, kept with all its counter-rotating terms,
\begin{multline}
    \hat H=\hbar\omega_a\hat a^\dagger\hat a+\sum_k\hbar\omega_k\hat b_k^\dagger\hat b_k\\
    +\hbar g_2\left(\hat a^{\dagger2}+\hat a^2+2\hat a^\dagger\hat a\right)\phib+\hbar g_1\left(\hat a+\hat a^\dagger\right)\phib,
    \label{eq:app-ed}
\end{multline}
and diagonalize this Hamiltonian numerically in the laboratory frame. Without losses, the Lamb shifts are the only effect of the environment on the memory, and they show up as shifts of its energy levels. We follow the dressed levels $E_n$ of the states that connect to $\lvert n\rangle\otimes\lvert{\rm vac}\rangle$ at zero coupling, identified as the eigenstates of largest overlap with them, for $n\leq3$. For these levels, Eq.~\eqref{eq:H-LS} predicts
\begin{equation}
    E_n-E_0-n\hbar\omega_a=\hbar(\delta_1+\delta_0)\,n+\hbar(\delta_2+\delta_0)\,n(n-1),
    \label{eq:app-ed-fit}
\end{equation}
since $\hat n^2=\hat a^{\dagger2}\hat a^2+\hat n$. The levels thus give access to two combinations of the Lamb shifts only, the frequency shift $\delta_1+\delta_0$ and the Kerr coefficient $\delta_2+\delta_0$, which we extract from the levels $n=1$, $2$, and $3$ by a least-squares fit, the residual of the level $n=3$ checking that terms beyond Eq.~\eqref{eq:H-LS} are negligible. On the analytical side, lossless modes give $Q(\omega)=\sum_k\varphi_k^2\,\ii/(\omega-\omega_k+\ii0^+)$, with $\varphi_k$ the participation of mode $k$ in $\phib$, so that Eqs.~\eqref{eq:delta2}--\eqref{eq:deltaK} and $\delta_0=4g_2^2\Im Q(0)$ are evaluated in closed form. We take either a single mode at $\omega_b=1.7\,\omega_a$ or $2.3\,\omega_a$, or two modes at $2.3\,\omega_a$ coupled by $J=0.1\,\omega_a$, with $\varphi_b=0.1$ on the first mode, $g_2=0.05\,\omega_a$, and $g_1=0$ or $0.02\,\omega_a$. The two single-mode frequencies place the two-photon transition $0.3\,\omega_a$ above and below the mode, so that $\Im Q(2\omega_a)$, and with it $\delta_2$, changes sign between them, whereas $\delta_K$ and $\delta_0$, which sample $Q$ at $-2\omega_a$ and at $0$, do not. The two coupled modes test the sum over modes in $Q$. The couplings are small enough for the perturbative expressions to hold, $g_2\varphi_b=5\times10^{-3}\,\omega_a$ against detunings of $0.3\,\omega_a$, while the shifts remain well resolved in the numerical spectrum, and $g_1$ is switched on to check the direct part of $\delta_1$ separately from $\delta_K$. In every case, the two combinations obtained from the levels agree with the formulas to within $0.3\%$. The agreement on the Kerr coefficient checks that the Kerr shift $\delta_2$ is set by the symmetric combination $\Im Q(2\omega_a)+\Im Q(-2\omega_a)$, that is, by $\Im\Zt(2\omega_a)$ alone [Eq.~\eqref{eq:ImQ}], and the agreement on the frequency shift checks the factor $4$ in $\delta_K=4g_2^2\Im Q(-2\omega_a)$, which comes from the counter-rotating term $\hat a^2\hat a^{\dagger2}$.

\section{Multiple memories: derivations and details}
\label{app:multi}
This appendix gathers the derivations and details of Sec.~\ref{sec:multi}, in the order of the main text: the CNOT gate through a shared coupler (Sec.~\ref{sec:multi-participation}), the idle cross terms between degenerate memories (Sec.~\ref{sec:multi-idle}), and the CNOT gate through the environment (Sec.~\ref{sec:multi-gate}).

\subsection{CNOT gate through a shared coupler}
\label{app:cnot-coupler}
This subsection derives the terms of Eq.~\eqref{eq:shared-coupler-expansion} that implement the gate of Sec.~\ref{sec:multi-participation}, and details the spurious processes of Table~\ref{tab:multi-processes}.

\emph{Jump operator.} The static part $\hat H_t^{\rm stat}$ contains, through $\hat X_t^2\hat\varphi_{B,t}/2$, the term $E_J\hat\varphi_t^2\hat\varphi_{B,t}/2$, the two-photon channel of the target, with the coupling $g_2^{(t)}$ of Sec.~\ref{sec:multi-cnot}. Together with the two-photon drive that supplies $\gamma(t)$, it stabilizes the target as in Sec.~\ref{sec:weak} and provides the term $\hat a_t^2$ of $\hat L_{\rm CNOT}$. The bath-coupled part of $\hat H_t^{\rm jump}$, $E_J\delta(t)\hat X_t\hat\varphi_{B,t}$, is the one-photon term that a phase offset restores (Sec.~\ref{sec:weak}), here modulated. Its component in $\hat a_c$, shifted by $2\omega_{a,t}-\omega_{a,c}$, radiates at $2\omega_{a,t}$ into the same channel as $\hat a_t^2$ and yields the jump operator $\hat a_t^2+\beta\hat a_c$, the buffer-free counterpart of the proposal of Ref.~\cite{guillaudRepetitionCatQubits2019}, for a jump-pump amplitude
\begin{equation}
    |\epsilon_\beta(t)|=\frac{|\beta(t)|\,\varphi_{a,t}^2}{2\lambda\varphi_{a,c}}.
    \label{eq:jump-pump}
\end{equation}
The memory-only part of $\hat H_t^{\rm jump}$, $-E_J\delta(t)\hat X_t^2/2$, only modulates the frequency of the target, provided $2\omega_{a,t}-\omega_{a,c}$ differs from the detuning $\Delta_{ct}=\omega_{a,c}-\omega_{a,t}$, at which its term in $\lambda\hat\varphi_t\hat\varphi_c$ would exchange photons between the two memories resonantly.

\emph{Gate Hamiltonian.} The gate pump enters through the memory-only part of $\hat H_t^{\rm gate}$, $E_Jp(t)(\hat X_t-\hat X_t^3/6)$, whose terms in $\lambda\hat\varphi_c$, $\lambda E_Jp(t)\hat\varphi_c(1-\hat\varphi_t^2/2)$, are resonant as $\hbar(\hat n_t+1/2-\varphi_{a,t}^{-2})(\Omega\hat a_c+\Omega^*\hat a_c^\dagger)$, with $\Omega$ given by Eq.~\eqref{eq:cnot-rate-coupler}, the Debye--Waller factor being set to unity. The constant $1/2$ comes from the normal ordering of $\hat\varphi_t^2=\varphi_{a,t}^2(\hat a_t+\hat a_t^\dagger)^2$, and the term $-\varphi_{a,t}^{-2}$ from the linear part $\lambda E_Jp(t)\hat\varphi_c$. The part proportional to $\hat n_t$ is the non-local part of $\hat H_{\rm CNOT}$, while the unconditional part, larger by $\varphi_{a,t}^{-2}/|\alpha|^2$, is compensated by a direct drive of the control, as in buffer-based designs~\cite{chamberlandBuildingFaulttolerantQuantum2022}.

\emph{Static channels.} The cross term $\lambda E_J\hat\varphi_t\hat\varphi_c\hat\varphi_{B,t}$ of $\hat H_t^{\rm stat}$ reads, in the interaction picture,
\begin{multline}
    \hat H_{ct}(t)=\hbar g_{ct}\Big(\hat a_c\hat a_t\ee^{-\ii\omega^+_{ct}t}\\
    +\hat a_c^\dagger\hat a_t\ee^{\ii\Delta_{ct}t}+{\rm h.c.}\Big)\hat{\varphi}_{B,t}(t),
    \label{eq:shared-coupler-hint}
\end{multline}
with $\omega^+_{ct}=\omega_{a,c}+\omega_{a,t}$. Its first term couples $\hat a_c\hat a_t$ to the port of the target with the coupling $g_{ct}$, at the frequency $\omega^+_{ct}$, so that the joint loss $\D[\hat a_c\hat a_t]$ occurs at the rate $2g_{ct}^2\Re Q_{tt}(\omega^+_{ct})$, with $\Re Q_{tt}$ as in Table~\ref{tab:multi-processes}, which is Eq.~\eqref{eq:sum-frequency-rate}. The incoherent transfers $\D[\hat a_t^\dagger\hat a_c]$ and $\D[\hat a_c^\dagger\hat a_t]$ sample the response of the port at $\Delta_{ct}$. For $k_BT\gg\hbar\Delta_{ct}$ and identical couplers, and as long as the port is still in its inductive low-frequency regime at $\Delta_{ct}$, $\Re[\mathbf Z]_{tt}\propto\omega^2$, they occur at a total rate $2\lambda^2\kappa_\varphi$, with $\kappa_\varphi$ the dephasing rate of Eq.~\eqref{eq:kappaphi-RL}. The reactive counterparts of these channels add a static cross-Kerr coupling. $\hat H_t^{\rm stat}$ also couples $\lambda^2\hat\varphi_c^2/2$ to $\hat\varphi_{B,t}$. This term, of order $\lambda^2$, only adds to the dephasing of the control and to its two-photon dissipation without offset, which slightly reduces its stabilized amplitude.

\emph{Channels of the gate pump.} Besides moving the weight-two channels (Sec.~\ref{sec:multi-participation}), the gate pump probes the dephasing of the target at $\omega_{a,c}$, at the rate of Eq.~\eqref{eq:kappaphi} with $\omega_p\to\omega_{a,c}$. It also shifts the two-photon channel of the target itself to $2\omega_{a,t}\pm\omega_{a,c}$, where, with the coupling $|\epsilon_{\rm g}|g_2^{(t)}$, it adds a two-photon loss without offset, which, like the term in $\lambda^2\hat\varphi_c^2$ above, only reduces the stabilized amplitude slightly.

\emph{Channels of the jump pump.} The ratio quoted in Sec.~\ref{sec:multi-participation} follows from the couplings of Table~\ref{tab:multi-processes}. The sidebands of the target have the coupling $|\beta|g_2^{(t)}\varphi_{a,t}/\lambda\varphi_{a,c}$, which exceeds the coupling $g_{ct}$ of the weight-two channels by the factor $|\beta|\varphi_{a,t}^2/(2\lambda^2\varphi_{a,c}^2)$. A one-photon loss of the target at a rate $\kappa$ flips it at the rate $\kappa|\alpha|^2$, whereas a joint loss or a transfer at a rate $\kappa'$ flips both qubits at the rate $\kappa'|\alpha|^4$, Eq.~\eqref{eq:cat-projection}. For equal zero-point phases, a port response symmetric about $2\omega_{a,t}$ with $|\Delta_{ct}|\ll2\omega_{a,t}$, and $|\beta|=\alpha$, its maximum, the ratio of the two flip rates is therefore about $1/(4\lambda^4)$.

\subsection{Idle cross terms between degenerate memories}
\label{app:degenerate}
This subsection gives the cross terms of Sec.~\ref{sec:multi-idle} for degenerate memories, $\omega_{a,i}=\omega_a$, and Table~\ref{tab:multi-idle} summarizes the action of all the idle cross terms on cat qubits. The one- and two-photon cross terms are then secular~\cite{cattaneoLocalVsGlobal2019}, and both dissipators become collective,
\begin{equation}
    \D_k\hat\rho=\sum_{i,j}\Gamma^{(k)}_{ij}\left[\hat L^{(k)}_j\hat\rho\,\hat L^{(k)\dagger}_i-\frac{1}{2}\left\{\hat L^{(k)\dagger}_i\hat L^{(k)}_j,\hat\rho\right\}\right],
    \label{eq:collective-dissipator}
\end{equation}
with $\hat L^{(1)}_i=\hat a_i$ for the one-photon channels and $\hat L^{(2)}_i=\hat a_i^2$ for the two-photon ones. The rate matrices
\begin{equation}
    \begin{aligned}
    \Gamma^{(1)}_{ij}&=\frac{4\pi g_1^{(i)}g_1^{(j)}}{\omega_a}\frac{[\mathbf Z_{\mathrm H}(\omega_a)]_{ij}}{\RQ}\left[n_{\rm th}(\omega_a)+1\right],\\
    \Gamma^{(2)}_{ij}&=\frac{2\pi g_2^{(i)}g_2^{(j)}}{\omega_a}\frac{[\mathbf Z_{\mathrm H}(2\omega_a)]_{ij}}{\RQ}\left[n_{\rm th}(2\omega_a)+1\right],
    \end{aligned}
    \label{eq:multi-rate-matrix}
\end{equation}
generalize Eqs.~\eqref{eq:kappa1} and~\eqref{eq:kappa2-nopump} and are positive semidefinite, like $\mathbf Z_{\mathrm H}$. In terms of the eigenvalues $\mu^{(k)}_l$ and orthonormal eigenvectors $\mathbf v^{(k)}_l$ of $\Gamma^{(k)}$, $\D_k$ is a sum of Lindblad-type dissipators, $\D_k=\sum_l\mu^{(k)}_l\D[\mathbf v^{(k)*}_l\cdot\hat{\mathbf L}^{(k)}]$ with $\hat{\mathbf L}^{(k)}=(\hat L^{(k)}_1,\dots,\hat L^{(k)}_M)$, one per collective mode. The modes with $\mu^{(k)}_l>0$ are bright and damped by channel $k$, whereas those in the null space of $\Gamma^{(k)}$ are dark and escape it. A single dissipative element shared by all ports makes $\Gamma^{(k)}$ of rank one, with a single bright mode. The two-photon channel then confines a single collective mode, and confining $M$ degenerate memories into $M$ cat manifolds requires a full-rank $\Gamma^{(2)}$. The two dissipators come with Lamb shifts of the same structure,
\begin{equation}
    \hat H_{\rm LS}^{\rm cross}=\hbar\sum_{i\neq j}\left(J^{(1)}_{ij}\hat a_i^\dagger\hat a_j+J^{(2)}_{ij}\hat a_i^{\dagger2}\hat a_j^2\right),
    \label{eq:multi-lamb}
\end{equation}
with couplings of the form of Eq.~\eqref{eq:multi-rate-matrix}, in which the reactive part $\mathbf Z_{\mathrm A}$ of the impedance matrix replaces its resistive part $\mathbf Z_{\mathrm H}$,
\begin{equation}
    \begin{aligned}
    J^{(1)}_{ij}&=\frac{2\pi g_1^{(i)}g_1^{(j)}}{\omega_a}\frac{[\mathbf Z_{\mathrm A}(\omega_a)]_{ij}}{\RQ},\\
    J^{(2)}_{ij}&=\frac{\pi g_2^{(i)}g_2^{(j)}}{\omega_a}\frac{[\mathbf Z_{\mathrm A}(2\omega_a)]_{ij}}{\RQ}.
    \end{aligned}
    \label{eq:multi-lamb-couplings}
\end{equation}
Their diagonal counterparts are the direct part of the frequency shift $\delta_1$, Eq.~\eqref{eq:delta1}, and the Kerr shift $\delta_2$, Eq.~\eqref{eq:delta2}, up to counter-rotating contributions of the type of Eq.~\eqref{eq:deltaK}. They describe the coherent exchange of single photons and of photon pairs between memories, through virtual photons of the network.

\begin{table}[t]
\renewcommand{\arraystretch}{1.45}
\caption{\label{tab:multi-idle}%
Cross terms between memories that share a network through static couplers (Sec.~\ref{sec:multi-idle}), with the element of the impedance matrix that sets them and their projection onto the cat manifold, Eq.~\eqref{eq:cat-projection}. The dissipative cross terms (top), labeled by their jump term in the master equation, are followed by their Lamb-shift counterparts (bottom), in the same order. The collective losses and the exchanges require degenerate memories, whereas the correlated dephasing and the cross-Kerr coupling are present whatever the staggering of the memory frequencies.}
\begin{ruledtabular}
\small
\begin{tabular}{lll}
\tcell[t]{2.45cm}{Cross term} & \tcell[t]{2.35cm}{Set by} & \tcell[t]{2.7cm}{On the code space} \\
\hline
\tcell[t]{2.45cm}{Collective two-photon loss $\hat a_j^2\hat\rho\,\hat a_i^{\dagger2}$, Eq.~\eqref{eq:collective-dissipator}} & \tcell[t]{2.35cm}{$[\mathbf Z_{\mathrm H}(2\omega_a)]_{ij}$} & \tcell[t]{2.7cm}{confines the bright modes, with two-photon drives} \\ \rowrule
\tcell[t]{2.45cm}{Collective one-photon loss $\hat a_j\hat\rho\,\hat a_i^\dagger$, Eq.~\eqref{eq:collective-dissipator}} & \tcell[t]{2.35cm}{$[\mathbf Z_{\mathrm H}(\omega_a)]_{ij}$} & \tcell[t]{2.7cm}{superposition $\sum_iv_i\alpha_i\hat Z_i$ of single phase flips} \\ \rowrule
\tcell[t]{2.45cm}{Correlated dephasing $\hat n_j\hat\rho\,\hat n_i$, Eq.~\eqref{eq:correlated-dephasing}} & \tcell[t]{2.35cm}{$[\mathbf Z_{\mathrm H}(\omega)]_{ij}/\omega^2$ at $\omega\to0$} & \tcell[t]{2.7cm}{c-number, leakage only} \\
\hline\hline
\tcell[t]{2.45cm}{Pair exchange $\hat a_i^{\dagger2}\hat a_j^2$} & \tcell[t]{2.35cm}{$[\mathbf Z_{\mathrm A}(2\omega_a)]_{ij}$} & \tcell[t]{2.7cm}{c-number, leakage only} \\ \rowrule
\tcell[t]{2.45cm}{Photon exchange $\hat a_i^\dagger\hat a_j$} & \tcell[t]{2.35cm}{$[\mathbf Z_{\mathrm A}(\omega_a)]_{ij}$} & \tcell[t]{2.7cm}{coherent $\hat Z_i\hat Z_j$ interaction} \\ \rowrule
\tcell[t]{2.45cm}{Cross-Kerr $\hat n_i\hat n_j$} & \tcell[t]{2.35cm}{$[\mathbf Z_{\mathrm A}(\omega)]_{ij}/\omega$ at $\omega\to0$} & \tcell[t]{2.7cm}{c-number, leakage only} \\
\end{tabular}
\end{ruledtabular}
\end{table}

Table~\ref{tab:multi-idle} applies the projection rules of Eq.~\eqref{eq:cat-projection} to these cross terms, together with the longitudinal ones of Sec.~\ref{sec:multi-idle}. The collective two-photon dissipator, completed by two-photon drives, confines the memories when $\Gamma^{(2)}$ has full rank, and the pair exchange projects onto the c-number $\alpha_i^{*2}\alpha_j^2$. Like the longitudinal terms, it therefore acts on the code space only through leakage. The collective single-photon losses project onto superpositions $\sum_iv_i\alpha_i\hat Z_i$ of single phase flips rather than onto $\hat Z_i\hat Z_j$, whereas the photon exchange projects onto the coherent interaction $2\hbar\Re(J^{(1)}_{ij}\alpha_i^*\alpha_j)\hat Z_i\hat Z_j$, which can serve as a resource for a CZ gate~\cite{mirrahimiDynamicallyProtectedCatqubits2014, guillaudRepetitionCatQubits2019}. Both one-photon terms scale as $g_1^{(i)}g_1^{(j)}$ and vanish when the bias cancels the one-photon coupling of each memory (Sec.~\ref{sec:weak}).

\subsection{CNOT gate through the environment}
\label{app:cnot-env}
This subsection details the processes of Sec.~\ref{sec:multi-gate}, listed in Table~\ref{tab:multi-processes-env}.

\emph{Jump operator.} The component in $\hat a_c$ of the one-photon coupling of the control, modulated by the jump pump, radiates at $2\omega_{a,t}$ with a coupling of modulus $|\epsilon_\beta|E_J^{(c)}\varphi_{a,c}/\hbar$, to be compared with the coupling $g_2^{(t)}=E_J^{(t)}\varphi_{a,t}^2/2\hbar$ of $\hat a_t^2$. When a single dissipative element absorbs the photons emitted by both memories at $2\omega_{a,t}$, the block of $\mathbf Z_{\mathrm H}(2\omega_{a,t})$ on their ports has rank one, $[\mathbf Z_{\mathrm H}]_{ij}=z_iz_j^*$, and the collective dissipator of Eq.~\eqref{eq:collective-dissipator} reduces to a single jump operator in which the coupling of port $i$ is weighted by $z_i^*$. This operator is $\sqrt{\kappa_2^{(t)}}\,(\hat a_t^2+\beta\hat a_c)$, with $|\beta|$ given by Eq.~\eqref{eq:jump-pump-env}, since $|z_c/z_t|=|[\mathbf Z_{\mathrm H}]_{tc}|/[\mathbf Z_{\mathrm H}]_{tt}$. As in Sec.~\ref{sec:multi-participation}, the jump pump also produces a sideband of the control at $2\Delta_{ct}$, now on the port of the control. A mutual reactance at $2\omega_{a,t}$ would add the coherent counterpart of this cross term, a coupling between $\hat a_c$ and $\hat a_t^2$ that rotates the control, so that the network should be purely resistive between the two ports at this frequency.

\emph{Gate Hamiltonian.} The one-photon channel of the control, $\hbar g_1^{(c)}\hat a_c\hat\varphi_{B,c}$, is static and thus fixes the meeting frequency at $\omega_{a,c}$. The gate pump, of amplitude $\epsilon_{\rm g}$, adds to the longitudinal channel of the target, $2\hbar g_2^{(t)}\hat n_t\hat\varphi_{B,t}$, sidebands at $\pm\omega_{a,c}$, as in Sec.~\ref{sec:pump}. The rate $\Omega$ of Eq.~\eqref{eq:cnot-rate-bath} is the reactive cross term between these two channels, and follows from the multiport counterpart of Eq.~\eqref{eq:ImQ}. Through $[\mathbf Z_{\mathrm A}]_{tc}=([\mathbf Z]_{tc}-[\mathbf Z]_{ct}^*)/2\ii$, $\Omega$ contains both transfer impedances, and hence both paths of the virtual photon, from the target to the control and from the control to the target. As in Sec.~\ref{sec:multi-participation}, an unconditional drive of the control accompanies the gate and must be compensated. One could instead leave the target static and modulate the one-photon coupling of the control at $\omega_{a,c}$, so that the two channels meet at zero frequency, at the cost of sampling the thermally populated dc response of the network.

\emph{Dissipative counterpart and figure of merit.} The resonance that activates the gate also makes the dissipative cross term between the one-photon loss of the control and the dephasing of the target secular. When a single dissipative element is responsible for both, $|[\mathbf Z_{\mathrm H}]_{tc}|^2=[\mathbf Z_{\mathrm H}]_{cc}[\mathbf Z_{\mathrm H}]_{tt}$ at $\omega_{a,c}$, and they merge into the single dissipator of Eq.~\eqref{eq:correlated-one-photon}. Equation~\eqref{eq:gate-figure-of-merit} follows from Eqs.~\eqref{eq:cnot-rate-bath}, \eqref{eq:kappa1} and~\eqref{eq:kappaphi}, taken at $\omega_{a,c}$ and at low temperature, $k_BT\ll\hbar\omega_{a,c}$. The couplings $g_1^{(c)}$ and $g_2^{(t)}$ and the pump amplitude $\epsilon_{\rm g}$ cancel in the ratio $2|\Omega|/\sqrt{\kappa_1^{(c)}\kappa_\varphi^{(t)}}$, which leaves the impedances only.

\emph{Effective participation and weight-two errors.} In Sec.~\ref{sec:multi-participation}, the weight-two channels arose, like the gate, from the participation $\lambda$, at first order in $\hat\varphi_{B,t}$. Through the environment, they are absent at the order of Eq.~\eqref{eq:pert-hint}, which is linear in $\phib$. Since the gate itself is of second order in the coupling to the network, however, the expansion must be pushed to the same order, and the weight-two errors reappear there, through the term $-E_J\hat\varphi(\phib^2-\langle\phib^2\rangle_B)/2$ neglected in Eq.~\eqref{eq:pert-hint}. Because the network is linear, the one-photon channel of the control adds to the phase across the target port the component $-\varphi_{a,c}(\lambda_{\rm eff}\hat a_c\ee^{-\ii\omega_{a,c}t}+{\rm h.c.})$, with the complex effective participation
\begin{equation}
    \lambda_{\rm eff}\,\varphi_{a,c}=\ii\,\frac{2\pi g_1^{(c)}}{\omega_{a,c}}\frac{[\mathbf Z(\omega_{a,c})]_{tc}}{\RQ},
    \label{eq:lambda-eff}
\end{equation}
which the junction of the target cannot distinguish from a participation of the control in its coupler. For a reciprocal network, the in-phase part of $\lambda_{\rm eff}$ reproduces the gate of Sec.~\ref{sec:multi-participation}, Eq.~\eqref{eq:cnot-rate-coupler} with $\lambda=\Re\lambda_{\rm eff}$ returning Eq.~\eqref{eq:cnot-rate-bath}, and its quadrature part yields the dissipator of Eq.~\eqref{eq:correlated-one-photon}. In the second-order term $-E_J\hat\varphi(\phib^2-\langle\phib^2\rangle_B)/2$, by contrast, both parts enter alike, and the joint loss and the transfers of Sec.~\ref{sec:multi-participation} reappear, with $\lambda^2$ replaced by $|\lambda_{\rm eff}|^2$ in their rates. This gives the enhancement factor quoted in Sec.~\ref{sec:multi-gate}.

\bibliographystyle{apsrev4-2}
\bibliography{bibli}

\end{document}